\documentclass[a4paper,11pt]{article}
\usepackage{jheppub} 
\usepackage{graphicx}
\usepackage{amsthm}
\usepackage{mathrsfs}
\newtheorem{proposition}{Proposition}[section]
\usepackage{lineno}
\usepackage{tikz-cd}
\usepackage{tikz}
\usetikzlibrary{arrows.meta, positioning, calc}

\definecolor{dynteal}{RGB}{48,145,145}
\definecolor{dynblue}{RGB}{80,115,175}
\definecolor{dyngray}{RGB}{180,185,190}

\newcommand{\E}{{\rm e}}

\title{Emergent Non-relativistic QFT from Cosmological Backgrounds}

\author{Lorenzo Iacobacci}
\affiliation{INFN, Galileo Galilei Institute for Theoretical Physics\\
Largo E. Fermi 2,
I-50125, Firenze, Italy.}

\emailAdd{lorenzoiacobacci@gmail.com}

\abstract{In flat-space scattering, particles are assumed to behave as free at asymptotic times. In gravitational backgrounds, the characterization of the asymptotic dynamics is a problem to address, rather than an assumption to be imposed. We investigate this problem for a conformally coupled massive scalar field in spatially flat FLRW spacetimes with a power-law conformal factor. 
We show that, for a subclass of backgrounds, a non-relativistic quantum field theory emerges asymptotically, governed by the Schr\"odinger equation. We establish a dictionary between bulk and asymptotic
theories. Choosing the standard Minkowski vacuum as
the IN state, we use this dictionary to reconstruct
free bulk IN-IN correlators from asymptotic two-point
Wightman functions. The dependence on the IN state is fully encoded
in the occupation number $N$ and the anomalous
correlator $K$, which we extract from spatial Fourier
transforms of these functions. 
We study first-order corrections to late-time correlators induced by small perturbations of the FLRW metric. The Wigner transform of the corrections to asymptotic two-point Wightman 
functions 
reveals a phase-space description with two distinct types of dynamics,  respectively,  collisionless transport dynamics and free two-body Schr\"odinger evolution. Explicit analytical results are provided for the radiation-dominated era in four spacetime dimensions.}

\begin{document}
\maketitle
\flushbottom
\section{Introduction}
\label{sec:introduction}

The standard formulation of scattering theory in Minkowski
spacetime relies on the assumption that IN and OUT states
can be described by free-particle dynamics sufficiently far
from the interaction region. The correspondence between
physical and asymptotic states is established through the
Møller operators \cite{Gell-Mann:1953dcn}. At the one-particle level, the
asymptotic Hilbert space carries a unitary irreducible
representation (UIR) of the Poincaré group, while the
corresponding local quantum fields are obtained through
Weinberg's construction \cite{Weinberg:1995mt}. The asymptotic theory is thus
characterised both in terms of its space of states and the
dynamics of its local fields.

However, the assumption behind this construction breaks down when we consider in flat space an interaction described by a \textit{long-range potential}. Already in non-relativistic quantum mechanics, the Coulomb potential requires a modification of the conventional 
definition of the M{\o}ller operator, as shown in \cite{Dollard:1964cok}. The reason is that the Coulomb potential does not decay sufficiently rapidly at asymptotic times. Although the interaction becomes progressively weaker, its cumulative effect over time gives rise to a logarithmically 
divergent phase. In \cite{Dollard:1964cok}, the conventional prescription of free asymptotic dynamics is therefore modified by incorporating a time-dependent phase factor into the 
asymptotic evolution operator, thereby accounting for the cumulative effect of the interaction; see also \cite{Morchio:2014zga}
for a systematic discussion of the associated asymptotic
dynamics and fields. A related problem arises in QED, where the long-range nature
of the electromagnetic interaction gives rise to infrared
divergences in conventional scattering amplitudes \cite{Bloch:1937pw}.
While the cancellation of infrared divergences between
virtual and real soft photons renders suitable inclusive
observables finite \cite{Yennie:1961ad}, the definition of the asymptotic
states themselves remains a separate issue \cite{Chung:1965zza, Kibble:1968npb, Kulish:1970ut, Kapec:2017tkm}. Following
Dollard's approach, Kulish and Faddeev \cite{Kulish:1970ut} proposed to
incorporate the long-range interaction into the asymptotic
dynamics, simultaneously modifying the space of asymptotic
states through the introduction of dressed states. The challenge encountered in QED is, in fact, an
instance of a more general problem in QFT, highlighting the importance of characterizing
the appropriate asymptotic dynamics in a given quantum theory. Identifying the appropriate
asymptotic dynamics and the corresponding space of states
is therefore an essential part of the formulation of the
theory.

In gravitational backgrounds, this problem arises already
at the level of free quantum fields. In Minkowski spacetime,
time-translation symmetry provides a preferred decomposition
of the space of solutions into positive- and negative-frequency
sectors, and hence a preferred notion of particle and vacuum.
In a generic gravitational background, the absence of such
a symmetry precludes an analogous prescription \cite{Hollands:2009bke}. The question then arises as to whether an appropriate
asymptotic dynamics can be identified directly from the
evolution of the bulk fields.

This question is relevant independently of the existence
of an $S$-matrix. In cosmology, one is typically interested
in computing expectation values of observables at a given
time, starting from a state specified at some earlier time, called IN state.
In an interacting theory, these quantities are computed by
evolving along a closed time contour, as prescribed by the
IN-IN formalism \cite{Schwinger:1960qe, Keldysh:1964ud, Weinberg:2005vy}. This formalism is widely used in the study of the cosmological
correlators \cite{Weinberg:2005vy, Weinberg:2006ac}.
When the initial and final times
belong to different asymptotic regions of the spacetime,
the characterisation of the corresponding asymptotic
theories becomes particularly relevant.

Whenever the background admits a suitable notion of
asymptotic positive frequency, one can select a preferred
basis of modes and construct the associated Fock space.
This is the case, for instance, in asymptotically flat
spacetimes or whenever the evolution of the background
admits an asymptotically adiabatic approximation
\cite{Kolb:2023ydq}. In all these situations, the possibility of defining a local prescription for positive/negative frequencies can be elevated to a selection rule for selecting a specific set of oscillators, which in turn define a specific vacuum. Prescriptions selected in different temporal regions, like asymptotic regions, however, 
need not determine the same vacuum, and, more broadly, the same splitting of the space of solutions into positive/negative-frequency solution space. The reason is that the corresponding physical notion of positive/negative frequency holds only locally. 


In this work, we investigate the asymptotic dynamics of a
conformally coupled massive scalar field propagating on a
spatially flat FLRW spacetime with a power-law scale factor
$a(\tau)\sim |\tau|^\alpha,$ with $\alpha>0$ and where $\tau$ denotes the conformal time. Our main objective is
to determine the quantum field theory governing the
asymptotic degrees of freedom and to exploit the resulting
description to compute late-time IN-IN correlators. An extensive literature is devoted to cosmological
correlation functions, particularly during inflation
\cite{Maldacena:2002vr,Weinberg:2005vy,Weinberg:2006ac, Seery:2005wm, Chen:2010xka}.
In de Sitter and quasi de Sitter backgrounds,
the enlarged spacetime symmetry provides powerful
constraints on these correlators and underlies
symmetry-based approaches such as the cosmological
bootstrap  \cite{Arkani-Hamed:2015bza, Arkani-Hamed:2018kmz, Baumann:2022jpr}.
Here, we focus instead on the less symmetric power-law
FLRW backgrounds with $\alpha>0$, determining the
asymptotic dynamics directly from the bulk field equations.
Using a rescaling, we are able to map our cosmological problem from FLRW to an analogous problem in flat space with an external time-dependent potential, showing how these two apparently different scenarios are in some cases strictly connected.
We show that, for $\alpha>1/3$, the asymptotic dynamics 
becomes non-relativistic and is governed by the 
Schr\"odinger equation with respect to an emergent time 
coordinate $u$, determined by the scale factor $a(\tau)$ of the 
underlying cosmological background.  By analysing the 
asymptotic behaviour of the solutions of the full bulk equation of motion, we identify a dressing factor, in analogy with the Kulish--Faddeev construction 
\cite{Kulish:1970ut}. The dressing factor encodes the cumulative effects on the massive scalar field over time of the cosmological background. Upon stripping off this factor, we extract a set of well-defined asymptotic fields, which we refer to as \textit{reduced fields}.

We establish a \textit{dictionary} between the bulk and asymptotic theory 
that we employ to compute bulk correlators in terms of corresponding reduced ones. Upon specifying the IN vacuum as the standard Minkowski vacuum, we show that all IN-IN free bulk correlators can be determined by knowing two momentum-dependent functions, that we recognize to be precisely the occupation number $N$ and the anomalous correlator $K$ \cite{Kolb:2023ydq}. Remarkably, 
in our approach these data are directly extracted from the spatial Fourier transforms of the reduced two-point Wightman functions. The reduced theory thus provides all information required to reconstruct free bulk correlators.

As an application of our construction, we investigate the response of two-point functions to perturbations of the underlying FLRW metric. Particle production induced by metric inhomogeneities
has recently been investigated for conformally coupled
massless fields in \cite{Garani:2025qnm, Redi:2026nzi}.
Here, we consider a \textit{massive} conformally coupled scalar
field and analyze how metric perturbations affect
both the occupation numbers and the anomalous
correlations of the asymptotic theory. At first order in perturbation theory, the corrections $(\delta N, \delta K)$ are determined by the 
free-state data $(N,K)$ together with \textit{transfer kernels} (see \eqref{transfer kernel}), encoding the information about the perturbation accumulated over time. 
Their determination requires knowledge of the bulk
temporal modes throughout the evolution.
In this sense, the interaction probes the bulk dynamics.

Finally, we notice that $\delta N$ and $\delta K$ are extracted by the Wigner transform of the corrections to the asymptotic two-point Wightman functions. The Wigner transform highlights a phase-space dynamics for $(\delta N, \delta K)$ in terms of a center-of-mass coordinate and a phase-space conjugate momentum. We uncover two qualitatively distinct types of phase-space dynamics. While $\delta N$ obeys a collisionless transport equation, the response $\delta K$ describes the evolution of two-particle coherence, governed by Schr\"odinger dispersion in the centre-of-mass coordinate of the two-particle system.

The paper is organized as follows. In Section \ref{sec:FLRW spacetime and cosmo era}, we 
introduce the cosmological problem under consideration, map it into a problem in Minkowski plus a time-dependent potential 
and analyze the asymptotic behavior of the scalar fields. In Section \ref{sec:IN-IN}, we construct the asymptotic non-relativistic theory, 
establish the bulk-asymptotic dictionary and characterize 
the free IN-IN correlators in terms of observables in the reduced theory. 
In Section \ref{sec:metric-perturbations}, we develop IN-IN perturbation theory in the 
presence of a perturbation of the FLRW metric and investigate the responses of reduced Wightman functions
induced by metric perturbations. Then, we derive $(\delta N, \delta K)$ from the Wigner transform of reduced Wightman functions and analyze their phase-space dynamics. In Section~\ref{sec:radiation-example}, we specialize
our construction to the radiation-dominated era in four
spacetime dimensions, where explicit analytical results
can be obtained.
Appendix~\ref{sec:Asymptotic Symm Group} is devoted to
the systematic construction of reduced operators and
the characterization of the emergent asymptotic
symmetry group.

In Appendix~\ref{sec:negative-power-laws}, we extend
our analysis to negative values of $\alpha$ and explore
the connection between our framework and de Sitter
holography. 
Finally, Appendix~\ref{app:temporal-kernels-appell}
provides technical details on the analytical evaluation
of the transfer kernels in the radiation-dominated era
in four spacetime dimensions.

\section{FLRW Spacetime and Cosmological Eras}
\label{sec:FLRW spacetime and cosmo era}
Let $D=d+1$ be the spacetime dimension, where $d$ denotes the
number of spatial dimensions. We make the standard assumption that, during a given cosmological
era:
\begin{enumerate}
    \item the Universe is spatially homogeneous and isotropic;
    \item the spatial curvature can be neglected ($k=0$);
    \item the energy density is dominated by a single perfect fluid;
    \item we put ourselves in a frame that is comoving with the fluid, where the stress-energy tensor can be represented as 
    \begin{equation}
        T^\mu{}_\nu={\rm diag}(-\rho, P,\dots, P),
    \end{equation}
    with $\rho$ and $P$ respectively the proper energy density and pressure;
    \item the fluid satisfies the equation of state
    \begin{equation}
    P=w\rho,
    \end{equation}
    where $w$ is constant during the cosmological era under
    consideration.
\end{enumerate}
Under these assumptions, the spacetime endowed with the metric 
\begin{equation}
ds^2
=
-dt^2+a^2(t)\delta_{ij}dx^i dx^j,
\qquad
i,j=1,\ldots,d.
\label{FLRW metric}
\end{equation}
provides a good setup for describing the evolution of the universe content over the cosmological era. We consider, therefore, a spatially flat, homogeneous and isotropic FLRW spacetime. Equivalently, introducing conformal time through
\begin{equation}
d\tau=\frac{dt}{a(t)},
\end{equation}
the metric takes the form
\begin{equation}
ds^2
=
a^2(\tau)
\left(
-d\tau^2+\delta_{ij}dx^i dx^j
\right).
\label{conf FLRW metric}
\end{equation}
 In conformal coordinates, the scale factor $a(\tau)$ can be determined from
energy-momentum conservation and the Friedmann equation \cite{Weinberg:2008zzc}. Generically, its dependence on conformal time is
\begin{equation}
a(\tau)
=
a_\star
\left|
\frac{\tau-\tau_0}{\tau_\star}
\right|^\alpha,
\qquad
\alpha
=
\frac{2}{d(1+w)-2},\qquad w\neq \frac{2-d}{d}.
\label{power law of conf time}
\end{equation}
Here $\tau_0$ fixes the origin of the conformal time, $\tau_\star>0$ is
a reference conformal-time scale, and $a_\star$ is the value of the
scale factor at
$|\tau-\tau_0|=\tau_\star.$
The exceptional case $w=-1+\frac{2}{d},$ corresponds to a scale factor that is exponential in conformal time:
\begin{equation}
a(\tau)
=
a_\star
\exp\left[
\mathcal{H}_\star(\tau-\tau_\star)
\right].
\end{equation}
Here $\mathcal{H}_\star$ is the conformal Hubble parameter \begin{equation}
    \mathcal H=\frac{a'(\tau)}{a(\tau)},
\end{equation}
evaluated at reference time. 
The more general case \eqref{power law of conf time}, where the expression of $a(\tau)$ is given by power-laws of the conformal time, for $d=3$ includes several cases of physical interest. The inflationary era, for example, is approximately
described by setting $\alpha=-1$,
\begin{equation}
\label{H ds}
a(\tau)
=
\frac{a_\star}
{\mathcal{H}_\star^{\mathrm{dS}}|(\tau-\tau_0)|},
\qquad
\mathcal{H}_\star^{\mathrm{dS}}=|\mathcal H_\star|
=\frac{1}{\tau_\star},
\end{equation}
where $\mathcal{H}_\star^{\mathrm{dS}}$ is the magnitude
of the conformal Hubble parameter evaluated at the
reference time in dS. Plugging this expression in \eqref{conf FLRW metric}, we recover the metric of de Sitter spacetime in conformal coordinates. For $\alpha=0$, instead, we recover Minkowski spacetime. 

In our analysis we will focus on spacetimes whose metric is given by \eqref{conf FLRW metric}, with conformal factor $a(\tau)$ of the form \eqref{power law of conf time} restricted to $\alpha>0$. The absolute value allows the same expression to be used on either side of $\tau=\tau_0$, once a definite conformal-time interval has been selected. Having in mind mostly decelerating expansion eras, such as radiation and matter
domination, we set $\tau_0=0$ and
choose $\tau>0$. The scale factor then becomes
\begin{equation}
a(\tau)
=
a_\star
\left(
\frac{\tau}{\tau_\star}
\right)^\alpha, \qquad \alpha>0,\qquad \tau>0.
\label{power-law}
\end{equation}
We normalize the scale factor by imposing $a_\star\equiv a(\tau_\star)=1$,
and introduce the reference conformal momentum scale
\begin{equation}
k_\star\equiv\frac{1}{\tau_\star}.
\end{equation}
The power-law scale factor can then be written as
\begin{equation}
a(\tau)=(k_\star\tau)^\alpha.
\label{main power-law}
\end{equation}
At the reference time, $k_\star$ is related to the physical
Hubble parameter $H_\star$ by
\begin{equation}
k_\star=\frac{H_\star}{\alpha}, \qquad \text{with}\quad H_\star=\frac{\mathcal{H}_\star}{a_\star}.
\end{equation}
With the condition $a_\star=1$, the two Hubble
parameters coincide at the reference time. In our analysis, we will hold the expression \eqref{main power-law} for $a(\tau)$ throughout the whole paper.
\begin{table}[t]
\centering
\renewcommand{\arraystretch}{2.2}
\setlength{\tabcolsep}{8pt}
\resizebox{0.98\textwidth}{!}{%
\begin{tabular}{|c|c|c|c|}
\hline\hline
\textbf{Cosmological regime}
&
\textbf{Equation-of-state parameter}
&
\textbf{Generic $d$}
&
$\boldsymbol{d=3}$
\\
\hline

Inflation (de Sitter)
&
$w=-1$
&
$\displaystyle a(\tau)\propto-\tau^{-1}$
&
$\displaystyle a(\tau)\propto-\tau^{-1}$
\\
\hline

Exceptional case
&
$\displaystyle w=-1+\frac{2}{d}$
&
$\displaystyle a(\tau)\propto e^{\mathcal H_\star\tau}$
&
$\displaystyle a(\tau)\propto e^{\mathcal H_\star\tau}$
\\
\hline

Matter domination
&
$w=0$
&
$\displaystyle a(\tau)\propto\tau^{\frac{2}{d-2}}$
&
$\displaystyle a(\tau)\propto\tau^2$
\\
\hline

Radiation domination
&
$\displaystyle w=\frac{1}{d}$
&
$\displaystyle a(\tau)\propto\tau^{\frac{2}{d-1}}$
&
$\displaystyle a(\tau)\propto\tau$
\\
\hline

Stiff-fluid domination
&
$w=1$
&
$\displaystyle a(\tau)\propto\tau^{\frac{1}{d-1}}$
&
$\displaystyle a(\tau)\propto\tau^{1/2}$
\\
\hline\hline
\end{tabular}%
}
\caption{
Scale factor for different cosmological regimes in
$D=d+1$ spacetime dimensions ($d>2$) and its specialization
to $d=3$.
We assume a spatially flat, expanding FLRW spacetime
dominated by a single perfect fluid satisfying $P=w\rho$,
with constant $w$.
We set $\tau_0=0$.
For decelerating regimes we choose $\tau>0$, whereas
for accelerating regimes we choose $\tau<0$.
In the exceptional case, $\tau\in\mathbb{R}$ and
$\mathcal H_\star>0$.
}
\label{tab:cosmological-eras}
\end{table}
\subsection{Conformally coupled scalar field in FLRW spacetime}

We consider a massive conformally coupled scalar field in a $D$-dimensional 
FLRW spacetime:
\begin{equation}
S
= -\frac12
\int d^D x \, \sqrt{-g}
\left[
g^{\mu\nu}\nabla_\mu\phi\,\nabla_\nu\phi
+
\left(M^2-\xi_D R\right)\phi^2
\right],
\qquad
\xi_D=\frac{D-2}{4(D-1)}.
\end{equation}
By conformal coupling, we mean that in the massless limit $M\to 0$ we recover a Weyl-invariant action. As is well known, the mass term breaks Weyl invariance. It is precisely this term that gives rise to a time-dependent potential in the equation of motion upon rescaling the field $\phi$ to map the problem to Minkowski spacetime. Ultimately, it is this breaking of Weyl invariance that is responsible for particle production.  In conformal coordinates,
\begin{equation}
g_{\mu\nu}=a^2(\tau)\eta_{\mu\nu},
\qquad
\sqrt{-g}=a^D(\tau),
\qquad
g^{\mu\nu}=a^{-2}(\tau)\eta^{\mu\nu},
\end{equation}
where $\tau>0$ denotes conformal time and $\eta_{\mu\nu}={\rm diag}(-1,1,\dots,1)$. With our curvature conventions, the Ricci scalar is
\begin{equation}
R
=
-\frac{D-1}{a^2}
\left[
2\frac{a''}{a}
+
(D-4)\left(\frac{a'}{a}\right)^2
\right],
\qquad
a'\equiv\frac{d a}{d\tau}.
\end{equation}
Notice that, for $\alpha=1$ and $D=4$, the Ricci scalar vanishes and hence the action does not distinguish between the conformal and the minimal coupling. We now perform the conformal rescaling
\begin{equation}
\phi(\tau,\mathbf{x})
=
a^{-\frac{D-2}{2}}(\tau)\,
\varphi(\tau,\mathbf{x}).
\end{equation}
Plugging into the action gives
\begin{equation}
S=\frac{1}{2}\int d^Dx\left[
(\varphi')^2
-(\vec{\nabla}\varphi)^2
-a^2(\tau)M^2\varphi^2
-\Delta_\varphi\partial_\tau
\left(\mathcal{H}\varphi^2\right)
\right],
\label{action full}
\end{equation}
where
\begin{equation}
\Delta_\varphi=\frac{D-2}{2},
\qquad
\mathcal{H}(\tau)=\frac{a'(\tau)}{a(\tau)}.
\end{equation}
Note that the boundary term 
\begin{equation}
S_{\mathrm{bdy}}
=-\frac{\Delta_\varphi}{2}\int d^Dx\,\partial_\tau
\left(\mathcal{H}\varphi^2\right)
=-\frac{\Delta_\varphi}2
\int_\partial d^{D-1}\mathbf{x}\,
\left[
\mathcal{H}\varphi^2
\right]_{\tau_i}^{\tau_f},
\end{equation}
generically diverges for $\tau_i\to 0$.
We therefore retain it in its time-derivative form in \eqref{action full}.
Varying with respect to $\varphi$, assuming suitable
fall-off conditions at infinity and requiring
\begin{equation}
\delta\varphi(\tau,\mathbf{x})=o(\tau),
\qquad \tau\to0^+,
\end{equation}
the boundary contributions to the variation of the
action vanish, yielding the equation of motion
\begin{equation}
\left(\Box+a^2(\tau)M^2\right)\varphi=0,\qquad\Box=\partial_\tau^2-{\nabla}^2,
\label{Eoms}
\end{equation}
which is the Klein--Gordon equation in the presence of a time-dependent potential
\begin{equation} V(\tau)=a^2(\tau)M^2,\qquad M>0,
\end{equation}
in Minkowski space-time.
Solving our problem for $\phi$ in FLRW is therefore equivalent to solving a corresponding problem for $\varphi$ in Minkowski spacetime.

\subsection{Initial data and the IN vacuum}
\label{sec:regular-initial-data}

For $\alpha>0$, the potential $V(\tau)=M^2a^2(\tau)$ vanishes
continuously as $\tau\to0$. The rescaled equation therefore
admits a well-posed initial-value problem at $\tau=0$,
with data
\begin{equation}
Q(\vec x)=\varphi(0,\vec x),
\qquad
\Pi(\vec x)=\partial_\tau\varphi(0,\vec x).
\end{equation}
Upon quantization, the initial data satisfy
\begin{equation}
[Q(\vec x),\Pi(\vec y)]
=i\delta^d(\vec x-\vec y),
\qquad
[Q(\vec x),Q(\vec y)]
=
[\Pi(\vec x),\Pi(\vec y)]=0.
\label{initial-data-CCR}
\end{equation}
Since the rescaled dynamics is regular in the limit $\tau\to0$, we select the
standard massless positive/negative-frequency decomposition to define the
IN oscillators through\footnote{The regularity of the rescaled mode equation at $\tau=0$
motivates our choice of conformal coupling. For minimal coupling,
the corresponding equation is
\[
    f_p''+\left(p^2+M^2a^2-\frac{z''}{z}\right)f_p=0,
    \qquad z=a^{(D-2)/2}.
\]
For a power-law scale factor, the extra term is generically
proportional to $\tau^{-2}$ and makes $\tau=0$ a singular endpoint
of the rescaled equation. The Minkowski prescription used here for
the IN modes would then have to be replaced by a different prescription
for selecting positive and negative frequencies. Conformal coupling
allows us to focus on the late-time asymptotic dynamics while fixing
the IN state by the standard massless Minkowski construction at $\tau=0$.}
\begin{align}
Q(\vec x)
&=
\int\frac{d^dp}{(2\pi)^d}
\frac{1}{\sqrt{2p}}
\left[
a_{\mathrm{in}}(\vec p)\,\E^{i\vec p\cdot\vec x}
+
a_{\mathrm{in}}^\dagger(\vec p)\,\E^{-i\vec p\cdot\vec x}
\right],
\label{initial-data-mode-decomposition-1}
\\
\Pi(\vec x)
&=
-i\int\frac{d^dp}{(2\pi)^d}
\sqrt{\frac p2}
\left[
a_{\mathrm{in}}(\vec p)\,\E^{i\vec p\cdot\vec x}
-
a_{\mathrm{in}}^\dagger(\vec p)\,\E^{-i\vec p\cdot\vec x}
\right],
\qquad p=|\vec p|>0.
\label{initial-data-mode-decomposition-2}
\end{align}
The oscillators therefore satisfy
\begin{equation}
[a_{\mathrm{in}}(\vec p),
 a_{\mathrm{in}}^\dagger(\vec q)]
=
(2\pi)^d\delta^d(\vec p-\vec q).
\end{equation}
The IN vacuum is defined by
\begin{equation}
a_{\mathrm{in}}(\vec p)|0\rangle_{\mathrm{in}}=0.
\end{equation}
The state $|0\rangle_{\rm in}$ is the ground state of the
massless Hamiltonian at $\tau=0$. The corresponding
one-particle Hilbert space carries the massless scalar
UIR of the Poincar\'e group.

The asymptotic theory as $\tau\to0^+$ is identified with that of a free massless scalar field in Minkowski 
spacetime, both at the level of the field representation and at the level of the corresponding one-particle 
Hilbert space.
\subsection{Global solutions of the temporal differential equation}

For $\tau\geq0$, we now discuss the space of solutions of
the Klein--Gordon equation
\begin{equation}
\left[
\partial_\tau^2-\nabla^2
+M^2(k_\star\tau)^{2\alpha}
\right]
\varphi(\tau,\vec x)=0,
\qquad \alpha>0,
\label{KG-equation}
\end{equation}
i.e., of the rescaled theory. Taking the spatial Fourier transform of
\eqref{KG-equation}, we find that, for each
$p=|\vec p|$, the temporal functions $f_p(\tau)$ have to satisfy
\begin{equation}
f_p''(\tau)
+
\left[
p^2+M^2(k_\star\tau)^{2\alpha}
\right]f_p(\tau)=0.
\label{mode-function-equation}
\end{equation}
The general solution of \eqref{mode-function-equation}
can be written as
\begin{equation}
f_p(\tau)
=
A_p f_p^{(1)}(\tau)
+
B_p f_p^{(2)}(\tau),
\label{general-mode-solution}
\end{equation}
where $f_p^{(1)}$ and $f_p^{(2)}$ are two linearly
independent solutions and $A_p,B_p\in\mathbb C$.
Since the coefficients of \eqref{mode-function-equation}
are real, $f_p^*$ is also a solution. For the purpose
of canonical quantization, we restrict ourselves to
solutions satisfying the Wronskian normalization
\begin{equation}
f_p f_p^{*\prime}-f_p'f_p^*=i.
\label{mode-wronskian}
\end{equation}
This condition guarantees that $(f_p,f_p^*)$ form
a normalized basis of the complexified solution space for each $p$.
For each such choice of normalized basis, the Hermitian quantum field $\varphi$ admits the expansion
\begin{equation}
\varphi(\tau,\vec x)
=
\int_{\mathbb R^d}
\frac{d^dp}{(2\pi)^d}
\left[
a_{(A,B)}(\vec p)
f_p(\tau)e^{i\vec p\cdot\vec x}
+
a_{(A,B)}^\dagger(\vec p)
f_p^*(\tau)e^{-i\vec p\cdot\vec x}
\right].
\label{quantum-mode-expansion-general}
\end{equation}
With the Wronskian normalization \eqref{mode-wronskian},
canonical quantization yields the standard Heisenberg
algebra for the oscillators $a_{(A,B)}$ and
$a_{(A,B)}^\dagger$.
The freedom in choosing $A_p$ and $B_p$ can be fixed
by imposing suitable initial or asymptotic conditions.
In particular, imposing the initial conditions
\begin{equation}
f_p^{\mathrm{in}}(0)=\frac{1}{\sqrt{2p}},
\qquad
f_p^{\mathrm{in}\,\prime}(0)=-i\sqrt{\frac p2},
\qquad p>0,
\label{IN conditions}
\end{equation}
at $\tau=0$, we recover, upon time evolution, the IN-basis representation of the solution space of \eqref{KG-equation}. The corresponding oscillators are precisely $a_{\mathrm{in}}(\vec p)$ and
$a_{\mathrm{in}}^\dagger(\vec p)$, introduced in Sec.~\ref{sec:regular-initial-data}.

A first step towards characterizing the OUT dynamics is to identify a decomposition of the field at late times. Once the outgoing modes have been selected, the associated oscillators $(a_{\mathrm{out}},
a^\dagger_{\mathrm{out}})$ allow us to construct
the corresponding one-particle Hilbert space
$\mathcal H_{\mathrm{out}}^{(1)}$. 
Our choice will be guided by the physical notion of
adiabaticity, which provides a natural prescription
for identifying positive- and negative-frequency modes
in a regime where the frequency varies sufficiently
slowly. We shall denote the corresponding
positive-frequency outgoing modes by $f_p^{\rm out}(\tau)$.

For generic $\alpha$, closed-form expressions for
$f_p^{\rm out}(\tau)$ are not known in general.
Nevertheless, an adiabatic expansion of the mode
functions can be systematically constructed using
the JWKB method~\cite[App.~E]{Kolb:2023ydq}.
For our purposes, it will suffice to retain the leading term in the adiabatic expansion.

We shall therefore leave the general bulk solutions
implicit and, in the next subsection, select the outgoing
modes by imposing the asymptotic conditions dictated by
the standard zeroth-order adiabatic prescription
as $\tau\to+\infty$~\cite{Kolb:2023ydq}.
In Section \ref{sec:radiation-example}, we shall consider the specific case
of a radiation-dominated universe in $D=4$, for which
the temporal equation can be solved exactly.

\subsection{Asymptotic behaviour of outgoing modes}

In a generic FLRW spacetime, the absence of global time-translation makes the notion of positive- and negative-frequency intrinsically
ambiguous. An adiabatic notion can nevertheless be introduced whenever the coefficient of $f_p$ in \eqref{mode-function-equation} varies slowly in a sense that will be made precise in what follows \cite{Kolb:2023ydq}.
Define the instantaneous frequency
\begin{equation}
\omega_p(\tau)
=
\sqrt{
p^2+M^2(k_\star\tau)^{2\alpha}
},\qquad p=|\vec p|,
\end{equation}
and the dimensionless adiabaticity parameter
\begin{equation}
 A_{ p}(\tau)
:=
\frac{\omega_p'(\tau)}
{\omega_p^2(\tau)}
=
\frac{
\alpha M^2k_\star^{2\alpha}\tau^{2\alpha-1}
}{
\left[
p^2+M^2(k_\star\tau)^{2\alpha}
\right]^{3/2}
}.
\label{adiabaticity-parameter}
\end{equation}
We can rewrite the differential equation \eqref{mode-function-equation} in the following form
\begin{equation}   f''_p(\tau)+\omega^2_p(\tau)\,f_p(\tau)=0.
\label{mode diff eq}
\end{equation}
For constant $\omega_p$, the solutions are simply planewaves. Approximate solutions for slowly varying frequencies can be constructed through a series expansion using the JWKB method \cite[App.~E]{Kolb:2023ydq}.
In our case, the frequency $\omega_p(\tau)$ varies
adiabatically at late times, as can be seen from the
asymptotic behaviour of the adiabaticity parameter
for every $\alpha>0$:
\begin{equation}
 A_{p}(\tau)
\sim
\frac{\alpha}
{M k_\star^\alpha\tau^{\alpha+1}}
\longrightarrow 0,
\qquad
\tau\to+\infty.
\label{late-time-adiabaticity}
\end{equation}
We say that the FLRW backgrounds under consideration are asymptotically adiabatic in the far future. For the purposes of our asymptotic analysis, it suffices
to retain the zeroth order of the adiabatic expansion. The adiabatic positive- and negative-frequency outgoing modes are then asymptotically given by \cite{Kolb:2023ydq}
\begin{equation}
f_p^{\,\pm}(\tau)
\underset{\tau\to\infty}{\sim}
\frac{1}{\sqrt{2\omega_p(\tau)}}
\E^{\mp i S_{p}(\tau)},
\qquad
S_{p}(\tau)
:=
\int_{\tau_{\mathrm{ref}}}^{\tau}
ds\,\omega_p(s),
\label{adiabatic-modes}
\end{equation}
where $S_{p}(\tau)$ is the JWKB adiabatic phase and $\tau_{\mathrm{ref}}>0$ is an arbitrary reference time. We identify the
positive-frequency solution $f_p^{\,+}$ with the outgoing mode,
\begin{equation}
f_p^{\mathrm{out}}(\tau)
:=
f_p^{\,+}(\tau),
\end{equation}
while
the corresponding negative-frequency mode is
$f_p^{\,-}=(f_p^{\,+})^*$. The overall normalization in \eqref{adiabatic-modes} is
fixed by imposing the canonical Wronskian condition \eqref{mode-wronskian}.
We denote the oscillators associated with this outgoing
basis simply by $a(\vec p)$ and $a^\dagger(\vec p)$.
They satisfy
\begin{equation}
[a(\vec p),a^\dagger(\vec q)]
=
(2\pi)^d\delta^d(\vec p-\vec q),
\qquad
[a(\vec p),a(\vec q)]=0.
\label{standard-oscillator-CCR}
\end{equation}
The field expansion in the outgoing basis therefore reads
\begin{equation}
\varphi(\tau,\vec x)
=
\int_{\mathbb R^d}
\frac{d^dp}{(2\pi)^d}
\left[
a(\vec p)f_p^+(\tau)e^{i\vec p\cdot\vec x}
+
a^\dagger(\vec p)f_p^-(\tau)e^{-i\vec p\cdot\vec x}
\right].
\label{quantum-mode-expansion}
\end{equation}

At large \(\tau\), the instantaneous frequency admits the following expansion:
\begin{align}
\omega_p(\tau)=
M(k_\star\tau)^\alpha
+
 e_{p}\,(k_\star\tau)^{-\alpha}
- 
\frac{e^2_{p}}{2M}(k_\star\tau)^{-3\alpha}
+
O\!\left(\tau^{-5\alpha}\right),
\qquad {\rm for}\quad
\tau\to+\infty,
\label{frequency-expansion}
\end{align}
where we introduced
\begin{equation}
   e_{p}=\frac{p^2}{2M},
\end{equation}
which will acquire the interpretation of an emergent non-relativistic energy in the asymptotic theory. Up to a constant depending on $\tau_{\rm ref}$, the JWKB phase can be decomposed as
\begin{equation}
S_{p}(\tau)
=
S_M(\tau)+S_{p}^{red}(\tau),
\qquad
S_M(\tau)
:=
M\int^\tau ds\,a(s)
=
\frac{M k_\star^\alpha}{\alpha+1}\tau^{\alpha+1}+Const.
\label{WKB-phase-decomposition}
\end{equation}
The term $S_M$ is independent of $p$ and can therefore be
factored out of all modes in the decomposition \eqref{quantum-mode-expansion} through the dressing factor
\begin{equation}
\mathcal D_{\alpha}(\tau)
:=
\frac{\E^{-iS_M(\tau)}}{\sqrt{2M(k_\star \tau)^\alpha}}.
\label{mass-dressing-factor}
\end{equation}
The reduced phase $S_{p}^{\rm red}(\tau)$ contains the nontrivial
momentum dependence, and its asymptotic behavior is determined by the
value of $\alpha$. We distinguish the following cases:

\paragraph{Case $\alpha>1$.}
The reduced phase approaches a constant as $\tau\to+\infty$. After
absorbing this constant into an overall phase, its least
suppressed time-dependent contribution is the leading
non-relativistic term,
\begin{equation}
S_{p}^{\rm red}(\tau)
\sim
-\frac{e_{p}}
{(\alpha-1)k_\star^\alpha}\tau^{1-\alpha}
+
O\left(\tau^{1-3\alpha}\right).
\label{reduced-phase-alpha-greater-one}
\end{equation}
All relativistic corrections are further suppressed by increasingly
large inverse powers of $\tau$.

\paragraph{Case $\alpha=1$.}
The leading non-relativistic contribution grows logarithmically,
\begin{equation}
S_{p}^{\rm red}(\tau)
\sim
\frac{e_{p}}{k_\star}
\log\left(\frac{\tau}{\tau_{\rm ref}}\right)
+
O\left(\tau^{-2}\right),
\label{reduced-phase-alpha-one}
\end{equation}
whereas all relativistic corrections remain suppressed as inverse powers of $\tau$.

\paragraph{Case $\frac{1}{3}<\alpha<1$.}
The leading non-relativistic contribution now grows as a power law,
whereas all relativistic corrections remain suppressed. In particular,
\begin{equation}
S_{p}^{\rm red}(\tau)
\sim
\frac{e_{p}}
{(1-\alpha)k_\star^\alpha}\tau^{1-\alpha}
+
\frac{e_{p}^{\,2}}
{2M(3\alpha-1)k_\star^{3\alpha}}
\tau^{1-3\alpha}
+
O\left(\tau^{1-5\alpha}\right),
\label{reduced-phase-alpha-less-one}
\end{equation}
where the second term is the leading relativistic correction.
\paragraph{Case $0<\alpha<1/3$.}
As $\alpha$ decreases, starting from $1/3$, an increasing number of relativistic corrections produce divergent contributions to the accumulated phase. More generally, the term of order
$e_{p}^{\,n}\sim|\vec p|^{2n}$ is power-law growing or suppressed
according as
\begin{equation}
(2n-1)\alpha<1
\qquad\text{or}\qquad
(2n-1)\alpha>1,
\end{equation}
respectively. At the special values
\begin{equation}
\alpha=\frac{1}{2n-1},
\end{equation}
the corresponding contribution grows logarithmically.

In $D=4$, the equation of state for the cosmological perfect fluid under consideration is the following:
\begin{equation}
\alpha=\frac{2}{1+3w}.
\label{alpha-w-D4}
\end{equation}
The non-relativistic regime $\alpha>1/3$ therefore corresponds to
\begin{equation}
-\frac13<w<\frac53.
\label{non-relativistic-w-range}
\end{equation} 
This interval contains the
matter-, radiation- and stiff-fluid-dominated eras. Within this interval, all relativistic corrections to the
late-time phase are suppressed, while the term proportional to the
non-relativistic energy $e_p=|\vec p|^2/(2M)$ grows as a power law in the conformal time for $w>1/3$.  Radiation domination, $w=1/3$ and $\alpha=1$, is a distinguished case:
the leading non-relativistic phase grows logarithmically. For
$w<1/3$, corresponding to $\alpha>1$, this term is power-law
suppressed, although it remains the least suppressed
momentum-dependent contribution. Finally, at
$w=5/3$, the leading relativistic correction becomes logarithmic,
marking the boundary of the purely non-relativistic asymptotic regime.
The most representative cases are summarized in
Table~\ref{tab:D4-asymptotic-regimes}.

\begin{table}[t]
\centering
\renewcommand{\arraystretch}{2.2}
\setlength{\tabcolsep}{8pt}
\resizebox{0.98\textwidth}{!}{%
\begin{tabular}{|c|c|c|c|c|}
\hline\hline
\textbf{Cosmological regime}
&
$\boldsymbol{w}$
&
$\boldsymbol{\alpha}$
&
\textbf{NR contribution}
&
\textbf{First relativistic correction}
\\
\hline

Matter domination
&
$0$
&
$2$
&
$\displaystyle S_{\rm NR}\sim e_p\tau^{-1}$
&
$\displaystyle S_{\rm rel}^{(1)}\sim e_p^2\tau^{-5}$
\\
\hline

Radiation domination
&
$\displaystyle\frac{1}{3}$
&
$1$
&
$\displaystyle S_{\rm NR}\sim e_p\log\tau$
&
$\displaystyle S_{\rm rel}^{(1)}\sim e_p^2\tau^{-2}$
\\
\hline

Stiff-fluid domination
&
$1$
&
$\displaystyle\frac{1}{2}$
&
$\displaystyle S_{\rm NR}\sim e_p\tau^{1/2}$
&
$\displaystyle S_{\rm rel}^{(1)}\sim e_p^2\tau^{-1/2}$
\\
\hline\hline

NR threshold
&
$\displaystyle\frac{5}{3}$
&
$\displaystyle\frac{1}{3}$
&
$\displaystyle S_{\rm NR}\sim e_p\tau^{2/3}$
&
$\displaystyle S_{\rm rel}^{(1)}\sim e_p^2\log\tau$
\\
\hline

Beyond NR threshold
&
$\displaystyle w>\frac{5}{3}$
&
$\displaystyle 0<\alpha<\frac{1}{3}$
&
$\displaystyle S_{\rm NR}\sim e_p\tau^{1-\alpha}$
&
$\displaystyle S_{\rm rel}^{(1)}\sim e_p^2\tau^{1-3\alpha}$
\\
\hline\hline
\end{tabular}%
}
\caption{
Late-time behavior of the momentum-dependent contributions
to the reduced JWKB phase $S_{\vec p}^{\rm red}(\tau)$
for different $\alpha$ in $D=4$.
We distinguish the non-relativistic contribution
$S_{\rm NR}$, linear in $e_p=p^2/(2M)$, from the first
relativistic correction $S_{\rm rel}^{(1)}$, quadratic
in $e_p$. The double horizontal line marks the threshold beyond which relativistic
corrections can no longer be neglected.
}
\label{tab:D4-asymptotic-regimes}
\end{table}

\section{The Free Asymptotic Theory and IN-IN Correlators}
\label{sec:IN-IN}

Consider the regime $\alpha>1/3$. In this section, we show how a non-relativistic quantum field theory emerges as a description of the late-time dynamics. By a non-relativistic quantum field theory we mean
a second-quantized theory in which the one-particle states furnish
UIRs of a global non-relativistic symmetry group and the corresponding field representation obeys a non-relativistic equation of motion. In the present case, these are the Bargmann group and
the free Schr\"odinger equation, respectively. The Bargmann group can then be further extended to the Schr\"odinger group. We refer to Appendix \ref{sec:Asymptotic Symm Group} for further details on the construction of the asymptotic symmetry group.
\subsection{Reduced fields and asymptotic dynamics}
\label{subsec:reduced fields}
Restricting to $\alpha>1/3$, the decomposition
\eqref{WKB-phase-decomposition}, together with
Eqs.~\eqref{reduced-phase-alpha-greater-one},
\eqref{reduced-phase-alpha-one} and
\eqref{reduced-phase-alpha-less-one}, determines the leading
late-time behavior of the adiabatic modes
\eqref{adiabatic-modes}. Let us introduce the time variable
\begin{equation}
u_\alpha(\tau)
:=
\begin{cases}
\displaystyle
\frac{\tau^{1-\alpha}}
{(1-\alpha)k_\star^\alpha},
& \alpha\neq1,
\\[3mm]
\displaystyle
\frac{1}{k_\star}
\log\left(\frac{\tau}{\tau_{\rm ref}}\right),
& \alpha=1,
\end{cases}
\label{asymptotic-time}
\end{equation}
which satisfies
\begin{equation}
\frac{du_\alpha}{d\tau}
=
\frac{1}{a(\tau)}
=
\frac{1}{(k_\star\tau)^\alpha}.
\label{asymptotic-time-derivative}
\end{equation}
Plugging everything into Eq.~\eqref{quantum-mode-expansion}, the bulk
scalar field satisfying the Klein--Gordon equation \eqref{Eoms} admits
the late-time asymptotic expansion
\begin{equation}
\varphi(\tau,\vec x)
\underset{\tau\to+\infty}{\sim}
\mathcal D_\alpha(\tau)
\int\frac{d^d p}{(2\pi)^d}\,
a(\vec p)\,
\E^{i\vec p\cdot\vec x-i e_pu_\alpha(\tau)}
+\text{h.c.},
\qquad
e_p=\frac{|\vec p|^2}{2M},
\label{bulk field asympt behaviour}
\end{equation}
where the dressing factor $\mathcal D_\alpha(\tau)$ has been defined in \eqref{mass-dressing-factor}. Note that the limit is understood to act on the individual
temporal modes, leaving the associated oscillators unchanged.
We assume that the asymptotic expansion can be performed
under the momentum integral. For $\alpha>1$, given that $u_\alpha(\tau)\to0$ at late times,
we explicitly retain the first momentum-dependent contribution
to the JWKB phase. This expression holds up to a $\tau$-independent phase depending on $\tau_{\rm ref}$ and $\vec p$, 
which can always be absorbed into the definition of the associated oscillators without affecting their 
canonical commutation relations. The dressing factor, $\mathcal D_\alpha(\tau)$ has been completely factorized, since it carries
no momentum dependence. The latter enters exclusively through the
non-relativistic energy $e_{p}$, which, as we shall see, can be regarded as conjugate variable to the asymptotic time $u_\alpha$.  We write
\begin{equation}
\Psi^+(u_\alpha,\vec x)\equiv\Psi(u_\alpha,\vec x)
=
\int\frac{d^d p}{(2\pi)^d}\,
a(\vec p)\,
\E^{i\vec p\cdot\vec x-i e_p u_\alpha},
\qquad
e_p=\frac{|\vec p|^2}{2M}.
\label{reduced modes positive frequency}
\end{equation}
Its Hermitian conjugate is
\begin{equation}
\Psi^-(u_\alpha,\vec x)\equiv\Psi^\dagger(u_\alpha,\vec x)
=
\int\frac{d^d p}{(2\pi)^d}\,
a^\dagger(\vec p)\,
\E^{-i\vec p\cdot\vec x+i e_p u_\alpha}.
\label{reduced modes negative frequency}
\end{equation}
These fields satisfy
\begin{equation}
i\partial_{u_\alpha}\Psi^\pm(u_{\alpha},\vec x)
=
\mp\frac{1}{2M}\nabla^2\Psi^\pm(u_{\alpha},\vec x).
\label{reduced Schrodinger equations}
\end{equation}
Thus, from the real bulk scalar field $\varphi$ emerges asymptotically a complex field $\Psi$, governed by the free Schr\"odinger equation. This motivates the following definition for the reduced field $\Psi$. Let us rename
\begin{equation}
    \mathcal D^+_\alpha:=\mathcal D_\alpha,\qquad \mathcal D^-_\alpha:=\mathcal D^*_\alpha \implies  (\mathcal D^\pm_\alpha)^{-1}= \sqrt{2M(k_\star\tau)^\alpha}\, \E^{\pm iS_M(\tau)}
\end{equation}
We define the reduced annihilation and creation fields
$\Psi^\pm$ as solutions of the free Schr\"odinger equations satisfying
\begin{equation}
\lim_{\tau\to+\infty}
\left[
\,
(\mathcal D_\alpha^{\pm})^{-1}\,
\varphi^\pm(\tau,\vec x)
-
\Psi^\pm\bigl(u_\alpha(\tau),\vec x\bigr)
\right]=0,
\label{Reduced field def.}
\end{equation}
where $\varphi^+$ and $\varphi^-$ denote, respectively,
the annihilation and creation fields in the bulk. Note that the limit is understood to act on the individual temporal modes, leaving the associated oscillators unchanged. The equation \eqref{Reduced field def.} defines the bulk-to-asymptotic correspondence
\begin{equation}
\mathcal B_{\rm asym}:
\varphi^\pm
\longmapsto
\Psi^\pm.
\label{bta}
\end{equation}
From now on, we shall drop the subscript $\alpha$ 
and simply write $u$ instead of $u_\alpha$. In Appendix~\ref{sec:Asymptotic Symm Group},
we show a more systematic way of recovering the Schr\"odinger equation from a corresponding operator in the bulk. Specifically, in the space of outgoing solutions, we start by dressing the
Klein--Gordon operator with the dressing factor $\mathcal D_\alpha$ and then we fetch the Schr\"odinger operator in the asymptotic theory by taking the asymptotic limit $\tau\to+\infty$.

The oscillator algebra implies the standard bosonic equal-time relations
\begin{equation}
[\Psi(u,\vec x),\Psi^\dagger(u,\vec y)]
=\delta^d(\vec x-\vec y),
\qquad
[\Psi(u,\vec x),\Psi(u,\vec y)]=0.
\label{reduced-equal-time-CCR}
\end{equation}
In this sense, the relativistic bulk theory admits an emergent
non-relativistic asymptotic field theory.

The bulk scalar field can then be reconstructed from
the reduced asymptotic fields by inverting their relationships \eqref{reduced modes positive frequency} and \eqref{reduced modes negative frequency} with oscillators. We obtain
\begin{equation}
\varphi(\tau,\vec x)
=
\int_{\mathbb R}du\,
\left[
\widetilde f^+(\tau;u)\,\Psi(u,\vec x)
+
\widetilde f^{\,-}(\tau;u)\,
\Psi^\dagger(u,\vec x)
\right],
\label{Mode decomposition 3}
\end{equation}
where
\begin{equation}
\widetilde f^\pm(\tau;u)
:=
\int_{0}^{+\infty}\frac{de}{2\pi}\,
f^\pm_e(\tau)\,\E^{\pm ieu}
\label{temporal-intertwining-kernel}
\end{equation}
is a temporal intertwining kernel, which we assume is at least distributionally well-defined, and implements the asymptotic-to-bulk map:
\begin{equation}
    \mathcal{A}_{\rm bulk}: \Psi^\pm\to\varphi^\pm,
\end{equation}
defined through the convolution
\begin{equation}
\label{reconstruction map}
    \varphi^\pm(\tau, \vec x)=\int_{\mathbb R}du\,\widetilde f^\pm(\tau; u)\Psi^\pm (u, \vec x),\qquad\varphi=\varphi^++\varphi^-.
\end{equation}
For any \(\alpha>0\) and fixed \(\tau>0\), the large-energy behaviour of the temporal modes is \(|f_e^\pm(\tau)|=O(e^{-1/4})\), as follows from their JWKB approximation in the large-energy regime. The temporal intertwining kernels \eqref{temporal-intertwining-kernel} are therefore well-defined in the sense of tempered distributions.
For each $e>0$, $f^+_e(\tau)$ denotes the solution of
\begin{equation}
f_e''(\tau)
+
\left[
M^2(k_\star\tau)^{2\alpha}+2Me
\right]f_e(\tau)
=0,
\label{spectral-mode-equation}
\end{equation}
selected by the asymptotic condition
\begin{equation}
f^+_e(\tau)
\underset{\tau\to+\infty}{\sim}
\frac{1}{\sqrt{2\omega_e(\tau)}}
\exp\left[
-i\int^\tau ds\,\omega_e(s)
\right],
\qquad
\omega_e(\tau)
=
\sqrt{
M^2(k_\star\tau)^{2\alpha}+2Me
}.
\label{spectral-outgoing-condition}
\end{equation}
Here $e>0$ is treated
as an independent spectral variable conjugate to $u$. The temporal modes in \eqref{quantum-mode-expansion} are recovered by restricting,
\begin{equation}
f^\pm_e(\tau)\big|_{e=e_p}=f^\pm_{p}(\tau)
, \qquad e_p:=\frac{|\vec p|^2}{2M}.
\end{equation}

\subsection{Asymptotic IN-IN correlators of reduced fields}
\label{sec:asymptotic-in-in}

Having characterized the asymptotic theory in the two limiting cases,
we now proceed with the study of late-time observables in the reference
state $|0\rangle_{\mathrm{in}}$. Throughout this section,
\begin{equation}
\langle\mathcal O\rangle_{\mathrm{in}}
:=
{}_{\mathrm{in}}\langle0|
\mathcal O
|0\rangle_{\mathrm{in}}.
\end{equation}
The reconstruction formula \eqref{Mode decomposition 3}
expresses the rescaled bulk field in terms of
$\Psi^+=\Psi$ and $\Psi^-=\Psi^\dagger$. Consequently,
\begin{equation}
\left\langle
\varphi(x_1)\cdots\varphi(x_n)
\right\rangle_{\mathrm{in}}
=
\sum_{\sigma_1,\ldots,\sigma_n=\pm}
\int_{\mathbb R^n}\prod_{i=1}^n dv_i\,
\prod_{i=1}^n
\widetilde f^{\sigma_i}(\tau_i;v_i)
\left\langle
\Psi^{\sigma_1}(v_1,\vec x_1)\cdots
\Psi^{\sigma_n}(v_n,\vec x_n)
\right\rangle_{\mathrm{in}},
\label{bulk-correlator-reconstruction}
\end{equation}
where $x_i=(\tau_i,\vec x_i)$ and
$\widetilde f^-=(\widetilde f^+)^*$, with the temporal intertwining kernel $\widetilde f^+$ defined in \eqref{temporal-intertwining-kernel}.
The reduced correlators therefore provide the building blocks for the bulk observables, encoding the whole dependence with respect to the IN state.


For the original FLRW field
$\phi=a^{-(D-2)/2}\varphi$, asymptotically we obtain
\begin{equation}
\phi(\tau,\vec x)
\underset{\tau\to+\infty}{\sim}
\frac{a^{-d/2}(\tau)}{\sqrt{2M}}
\left[
e^{-iS_M(\tau)}\Psi(u(\tau),\vec x)
+
e^{iS_M(\tau)}\Psi^\dagger(u(\tau),\vec x)
\right].
\label{physical-field-reduced-asymptotics}
\end{equation}
Writing $x_i=(\tau_i, \vec x_i)$ and $u_i=u(\tau_i)$, as all $\tau_i\to+\infty$, the FLRW
correlators asymptotically factorize as follows:
\begin{equation}
\left\langle
\phi(x_1)\cdots\phi(x_n)
\right\rangle_{\mathrm{in}}
\sim
\frac{\prod_{i=1}^n a^{-d/2}(\tau_i)}
{(2M)^{n/2}}
\sum_{\sigma_1,\ldots,\sigma_n=\pm}
e^{-i\sum_i\sigma_i S_M(\tau_i)}
\left\langle
\Psi^{\sigma_1}(u_1,\vec x_1)\cdots
\Psi^{\sigma_n}(u_n,\vec x_n)
\right\rangle_{\mathrm{in}},
\label{physical-correlator-factorization}
\end{equation}
where all the dependence on the $a$ and $a^\dagger$ resides in the reduced fields $\Psi$.

\subsection{Wightman functions and their bootstrap}
\label{sec:reduced-wightman}

The Wightman bulk two-point function asymptotically splits into four contributions. Here we define the reduced Wightman functions
\begin{equation}
G_{\sigma\sigma'}(1,2)
:=
\left\langle
\Psi^\sigma(u_1,\vec x_1)
\Psi^{\sigma'}(u_2,\vec x_2)
\right\rangle_{\mathrm{in}}.
\label{reduced-wightman-definition}
\end{equation}
The signs $\sigma,\sigma'=\pm$ label field components, $\Psi^+=\Psi$ and $\Psi^-=\Psi^\dagger$. These correlators
can be assembled into the covariance matrix
\begin{equation}
\mathcal C(1,2)
:=
\left\langle
\Xi(1)\Xi^\dagger(2)
\right\rangle_{\mathrm{in}}
=
\begin{pmatrix}
G_{+-}(1,2) & G_{++}(1,2)\\
G_{--}(1,2) & G_{-+}(1,2)
\end{pmatrix},
\qquad
\Xi=
\begin{pmatrix}
\Psi\\
\Psi^\dagger
\end{pmatrix}.
\end{equation}

The IN vacuum is invariant under spatial translations
and rotations, as follows from its initial massless
prescription. Hence the reduced correlators depend on
$\vec r=\vec x_1-\vec x_2$, and their spatial Fourier
coefficients depend only on $p=|\vec p|$.
Consider first
\begin{equation}
G_{-+}(1,2)
=
\int\frac{d^dp}{(2\pi)^d}\,
g_{-+}(u_1,u_2;p)\,\E^{-i\vec p\cdot\vec r}\,
.
\end{equation}
The free Schr\"odinger equations in the two arguments imply
\begin{equation}
\partial_{u_1}g_{-+}=ie_p g_{-+},
\qquad
\partial_{u_2}g_{-+}=-ie_p g_{-+}.
\end{equation}
Therefore,
\begin{equation}
g_{-+}(u_1,u_2;p)
=
N_p\, \E^{ie_p(u_1-u_2)},
\label{normal-wightman-bootstrap}
\end{equation}
where $N_p\equiv N(p)$ is an unfixed time-independent function. The standard commutation relations \eqref{standard-oscillator-CCR} yield
\begin{equation}
\begin{split}
G_{+-}(1,2)-G_{-+}(2,1)
&=
\left\langle[\Psi(1),\Psi^\dagger(2)]\right\rangle_{\rm in}
=
\int\frac{d^dp}{(2\pi)^d}\,
e^{i\vec p\cdot\vec r-ie_p(u_1-u_2)}.
\end{split}
\label{reduced-wightman-commutator}
\end{equation}
Thus 
\begin{equation}
 G_{+-}(1, 2)=\int\frac{d^dp}{(2\pi)^d}\,
(1+N_p)\,
e^{i\vec p\cdot\vec r-ie_p(u_1-u_2)},  
\end{equation}
Similar considerations can be applied to the anomalous correlators $G_{++}$ and $G_{--}$. Collecting the results,
\begin{align}
G_{-+}(1,2)
&=
\int\frac{d^dp}{(2\pi)^d}\,
N_p\,
e^{-i\vec p\cdot\vec r+ie_p(u_1-u_2)},
\\
G_{+-}(1,2)
&=
\int\frac{d^dp}{(2\pi)^d}\,
(1+N_p)\,
e^{i\vec p\cdot\vec r-ie_p(u_1-u_2)},
\\
G_{++}(1,2)
&=
\int\frac{d^dp}{(2\pi)^d}\,
K_p\,
e^{i\vec p\cdot\vec r-ie_p(u_1+u_2)},
\\
G_{--}(1,2)
&=
\int\frac{d^dp}{(2\pi)^d}\,
K_p^*\,
e^{-i\vec p\cdot\vec r+ie_p(u_1+u_2)}.
\label{reduced-wightman-functions}
\end{align}
We shall call $(N_p,K_p)$ the \textit{free-state data}. These data are directly related to the spatial Fourier transforms of reduced Wightman functions evaluated, respectively, at equal and opposite $u$-time:
\begin{align}
N_p
&=
\int d^dr\,e^{i\vec p\cdot\vec r}
\left\langle
\Psi^\dagger(u,\vec r)\Psi(u,\vec0)
\right\rangle_{\mathrm{in}},
\\
K_p
&=
\int d^dr\,e^{-i\vec p\cdot\vec r}
\left\langle
\Psi(u,\vec r)\Psi(-u,\vec0)
\right\rangle_{\mathrm{in}}.
\label{NK-from-wightman}
\end{align}
Plugging in these expressions the decomposition
\begin{equation}
\Psi(u,\vec x)
=
\int\frac{d^dp}{(2\pi)^d}\,
a(\vec p)e^{i\vec p\cdot\vec x-ie_pu}
\end{equation}
gives
\begin{align}
\left\langle
a^\dagger(\vec p)a(\vec q)
\right\rangle_{\mathrm{in}}
&=
(2\pi)^d\delta^d(\vec p-\vec q)\,N_p,
\\
\left\langle
a(\vec p)a(\vec q)
\right\rangle_{\mathrm{in}}
&=
(2\pi)^d\delta^d(\vec p+\vec q)\,K_p.
\label{NK-oscillator-interpretation}
\end{align}
This last result identifies $N_p$ as the occupation number of the outgoing modes, while $K_p$ is the anomalous correlator encoding the \textit{squeezing} of the IN
state relative to the OUT oscillators, and captures the coherence associated with pairs of quanta carrying opposite momenta \cite{Grishchuk:1990bj, Hu:1993gm}. In our approach, these quantities can be directly extracted 
from the spatial Fourier transforms of the asymptotic Wightman functions. For comparison with the standard Bogoliubov description
of cosmological particle production, we write \cite[Sec.~III.B]{Kolb:2023ydq}
\begin{equation}
a(\vec p)
=
\alpha_p a_{\mathrm{in}}(\vec p)
+
\beta_p^* a_{\mathrm{in}}^\dagger(-\vec p),
\qquad
|\alpha_p|^2-|\beta_p|^2=1.
\label{in-out-bogoliubov}
\end{equation}
Using
$a_{\mathrm{in}}(\vec p)|0\rangle_{\mathrm{in}}=0$,
one recovers
\begin{equation}
N_p=|\beta_p|^2,
\qquad
K_p=\alpha_p\beta_p^*,
\label{NK-bogoliubov}
\end{equation}
which are the standard expressions for the occupation number and the anomalous correlator in terms of the Bogoliubov coefficients.

For $u_1=u_2=u$, these data determine the equal-time Fourier matrix
\begin{equation}
n_{\sigma\sigma'}^{(0)}(\vec p;u)
:=
\int d^dr\,e^{-i\vec p\cdot\vec r}\,
G_{\sigma\sigma'}
\left(
u, \vec r\,
\right)
=
\begin{pmatrix}
K_p e^{-2ie_pu} & 1+N_p\\
N_p & K_p^* e^{2ie_pu}
\end{pmatrix}.
\label{free-fourier-correlation-matrix}
\end{equation}
For the chosen IN vacuum, the data $(N_p, K_p)$ determine all free correlation functions of the reduced theory. Indeed, the Bogoliubov transformation \cite{Bogolyubov:1947zz} can be used to express the OUT oscillators $(a, a^\dagger)$ as linear combinations of $(a_{\rm in}, a_{\rm in}^\dagger)$, so Wick's theorem applies: odd-point functions vanish, while even-point functions decompose into products of two-point Wightman functions. For example,
\begin{align}
\left\langle
\Psi^{\sigma_1}_1\Psi^{\sigma_2}_2
\Psi^{\sigma_3}_3\Psi^{\sigma_4}_4
\right\rangle_{\mathrm{in}}
={}&
G_{\sigma_1\sigma_2}(1,2)
G_{\sigma_3\sigma_4}(3,4)+
G_{\sigma_1\sigma_3}(1,3)
G_{\sigma_2\sigma_4}(2,4)
\nonumber\\
&+
G_{\sigma_1\sigma_4}(1,4)
G_{\sigma_2\sigma_3}(2,3),
\end{align}
with analogous pairings at higher even order. The reconstruction formula \eqref{bulk-correlator-reconstruction} then shows
that $N_p$ and $K_p$ determine all free bulk correlators in the specified IN-state.
Let us illustrate the reconstruction formula
\eqref{bulk-correlator-reconstruction} in the case
of the two-point function,
\begin{align}
\langle\varphi(x_1)\varphi(x_2)\rangle_{\mathrm{in}}
&=
\sum_{\sigma,\sigma'=\pm}
\int_{\mathbb R^2}dv_1\,dv_2\,
\widetilde f^\sigma(\tau_1;v_1)
\widetilde f^{\sigma'}(\tau_2;v_2)
\,G_{\sigma\sigma'}(v_1,\vec x_1;v_2,\vec x_2).
\end{align}
Inserting the expressions of $G_{\sigma\sigma'}$ and using
\begin{equation}
\int_{\mathbb R}dv\,
\widetilde f^\pm(\tau;v)\,
\E^{\mp ie_pv}
=
f^\pm_p(\tau),
\qquad e_p>0,
\end{equation}
which follows directly from
\eqref{temporal-intertwining-kernel}, we obtain,
exploiting spatial isotropy,
\begin{align}
&\langle\varphi(x_1)\varphi(x_2)\rangle_{\mathrm{in}}
=
\langle\varphi(x_1)\varphi(x_2)\rangle_{\mathrm{out}}
+
2\,\mathrm{Re}
\int\frac{d^dp}{(2\pi)^d}\,
\E^{i\vec p\cdot\vec r}
f_p^{\mathrm{out}}(\tau_1)
\left[
N_p f_p^{\mathrm{out}*}(\tau_2)
+
K_p f_p^{\mathrm{out}}(\tau_2)
\right].
\label{bulk-two-point-reconstruction}
\end{align}
At equal times, $\tau_1=\tau_2=\tau$, the above
expression reduces to
\begin{align}
&\langle\varphi(\tau,\vec x_1)
\varphi(\tau,\vec x_2)\rangle_{\mathrm{in}}
=
\int\frac{d^dp}{(2\pi)^d}\,
\E^{i\vec p\cdot\vec r}
\left\{
(1+2N_p)\left|f_p^{\mathrm{out}}(\tau)\right|^2
+
2\,\mathrm{Re}\left[
K_p\left(f_p^{\mathrm{out}}(\tau)\right)^2
\right]
\right\}.
\label{bulk-equal-time-two-point}
\end{align}
At late times, we recover the equal-time two-point function implied
by the asymptotic factorization
\eqref{physical-correlator-factorization},
\begin{align}
&\langle\phi(\tau,\vec x_1)
\phi(\tau,\vec x_2)\rangle_{\mathrm{in}}\sim
\frac{a^{-d}(\tau)}{2M}
\int\frac{d^dp}{(2\pi)^d}\,
\E^{i\vec p\cdot\vec r}
\left\{
1+2N_p
+
2\,\mathrm{Re}\left[
K_p\,\E^{-2iS_M(\tau)-2ie_pu(\tau)}
\right]
\right\}.
\end{align}

\section{IN-IN Perturbation Theory}
\label{sec:metric-perturbations}

We now consider a small perturbation to the
FLRW metric,
\begin{equation}
g_{\mu\nu}
=
a^2(\tau)\bigl(\eta_{\mu\nu}+h_{\mu\nu}\bigr),
\qquad
|h_{\mu\nu}|\ll1.
\label{perturbed-FLRW-metric}
\end{equation}
The perturbation $h_{\mu\nu}$ is treated as an external
classical field. Using the Schwinger-Keldysh or IN-IN formalism \cite{Schwinger:1960qe, Keldysh:1964ud, Weinberg:2005vy}, we analyze the response of the reduced 
two-point Wightman functions into which the bulk two-point correlators decompose at late times. The small perturbation $h_{\mu\nu}$ breaks spatial homogeneity. As a response, the first-order correction $\delta n_{\sigma\sigma'}$ to the entries of the covariance matrix in momentum space \eqref{free-fourier-correlation-matrix} acquires a dependence with respect to a center-of-mass coordinate $\vec X$.  We will show that, in addition to the free-theory data $(N_p, K_p)$, the first-order responses $\delta n_{\sigma\sigma'}$ are characterized by computing \textit{transfer kernels}, which contain all dependence on the metric perturbation. These kernels transfer bulk interactions to the asymptotic theory, by convoluting the metric perturbation with the bulk temporal modes $f_p$. To compute these kernels, we therefore need the
full expressions of the bulk temporal modes. Ultimately, in the phase space parametrized by $\vec X$ and 
its phase-space conjugate variable, we identify two distinct types of dynamics. The off-diagonal corrections $\delta n_{-+}$ 
and $\delta n_{+-}$, corresponding to occupation-number-like corrections, exhibit collisionless transport behaviour. Instead, the anomalous-correlator-like corrections $\delta n_{++}$ and $\delta n_{--}$ describe the dispersive evolution of two-particle coherence, governed by the Schr\"odinger equation.

\subsection{Interaction Hamiltonian and IN-IN expansion}
\label{sec:metric-in-in-setup}

Consider the perturbed FLRW metric given by \eqref{perturbed-FLRW-metric}. After the rescaling of the FLRW field $\phi=a^{-(D-2)/2}\varphi$, the perturbed action takes the form
\begin{equation}
S=S_0+S_{\mathrm{int}}^{(1)}+O(h^2),
\qquad
S_{\mathrm{int}}^{(1)}
=
\frac12\int d\tau\,d^dx\,
h_{\mu\nu}T^{\mu\nu}.
\label{linear-metric-interaction}
\end{equation}
Indices are raised with $\eta_{\mu\nu}$, and the improved
energy-momentum tensor \cite{Callan:1970ze} is
\begin{equation}
T^{\mu\nu}
=
\partial^\mu\varphi\,\partial^\nu\varphi
-\frac12\eta^{\mu\nu}
\left[
\partial_\lambda\varphi\,\partial^\lambda\varphi
+M^2a^2(\tau)\varphi^2
\right]
+\xi_D
\left(
\eta^{\mu\nu}\Box_\eta
-\partial^\mu\partial^\nu
\right)\varphi^2,
\label{rescaled-improved-stress-tensor}
\end{equation}
where
$\Box_\eta:=\eta^{\mu\nu}\partial_\mu\partial_\nu$
and $\xi_D=(D-2)/[4(D-1)]$.

After integrating by parts to remove second derivatives
of the scalar field, the interaction Hamiltonian at
linear order is
\begin{equation}
H_{\mathrm{int}}^{(1)}(\tau)
=
-\int d^dx\,
\left.
\mathcal L_{\mathrm{int}}^{(1)}
\right|_{\partial_\tau\varphi=\pi},
\label{linear-interaction-Hamiltonian}
\end{equation}
where fields and the interaction Hamiltonian are understood in the interaction picture. 
For an observable evaluated at $\tau_*$, the IN-IN
expectation value is \cite{Weinberg:2005vy}
\begin{equation}
\langle\mathcal O(\tau_*)\rangle_h
=
\left\langle
\overline T
\exp\left[
i\int_{\tau_{\mathrm{in}}}^{\tau_*}
d\tau\,H_{\mathrm{int}}(\tau)
\right]
\mathcal O(\tau_*)
T
\exp\left[
-i\int_{\tau_{\mathrm{in}}}^{\tau_*}
d\tau\,H_{\mathrm{int}}(\tau)
\right]
\right\rangle_{\mathrm{in}},
\label{metric-in-in-expectation}
\end{equation}
with $\tau_{\mathrm{in}}=0$ for the initial prescription
adopted here. To first order,
\begin{equation}
\delta\langle\mathcal O(\tau_*)\rangle^{(1)}
=
-i\int_{\tau_{\mathrm{in}}}^{\tau_*}d\tau\,
\left\langle
\left[
\mathcal O(\tau_*),
H_{\mathrm{int}}^{(1)}(\tau)
\right]
\right\rangle_{\mathrm{in}}.
\label{first-order-in-in-response}
\end{equation}
Assuming convergence of the interaction integrals, we ultimately take $\tau_*\to+\infty$, extract the asymptotic dressing and compute the first-order perturbation of reduced correlators. 

\subsection{Asymptotic corrections to the Wightman
two-point function}
\label{sec:asymptotic-wightman-response}

For our analysis, we work in the transverse-traceless (TT) gauge, where only the physical degrees of freedom of the metric perturbation are non-vanishing. Specifically,
\begin{equation}
h^{\mathrm{TT}}_{0\mu}=0,
\qquad
h^{\mathrm{TT}}_{ij}=h^{\mathrm{TT}}_{ji},
\qquad
\partial_i h^{\mathrm{TT}}_{ij}=0,
\qquad
\delta^{ij}h^{\mathrm{TT}}_{ij}=0.
\end{equation}
This gauge choice yields
\begin{equation}
H_{\mathrm{int}}^{\mathrm{TT}}(\tau)
=
-\frac12\int d^dx\,
h^{\mathrm{TT}}_{ij}(\tau,\vec x)\,
\partial_i\varphi(\tau,\vec x)
\partial_j\varphi(\tau,\vec x).
\label{TT-interaction-Hamiltonian}
\end{equation}
The derivatives of the bulk fields in the interaction picture are reconstructed exactly via
\begin{equation}
\partial_i\varphi(\tau,\vec x)
=
\sum_{\sigma=\pm}\int_{\mathbb R}dv\,
\widetilde f^\sigma(\tau;v)
\partial_i\Psi^\sigma(v,\vec x).
\end{equation}
Taking $\tau_*\to+\infty$, first-order corrections to two-point bulk correlators factorize as follows:
\begin{equation}
\delta\langle\varphi(x_1)\varphi(x_2)\rangle
\sim
\sum_{\sigma_1,\sigma_2=\pm}
\mathcal D_\alpha^{\sigma_1}(\tau_1)
\mathcal D_\alpha^{\sigma_2}(\tau_2)
\delta G_{\sigma_1\sigma_2}(1,2),
\end{equation}
where $x_i=(\tau_i, \vec x_i)$, $1=(u(\tau_1),\vec x_1)$,
$2=(u(\tau_2),\vec x_2)$,
$\mathcal D_\alpha^+=\mathcal D_\alpha$, and
$\mathcal D_\alpha^-=\mathcal D_\alpha^*$.
We assume that the integrals converge, and that we can commute the $\tau$ integral with the others. The first-order perturbation to the reduced two-point Wightman function $G_{\sigma_1\sigma_2}$, defined in \eqref{reduced-wightman-definition}, is therefore given by
\begin{equation}
\delta G_{\sigma_1\sigma_2}(1,2)
=
-i\left\langle
\left[
\Psi^{\sigma_1}(1)\Psi^{\sigma_2}(2),
\mathcal V
\right]
\right\rangle_{\mathrm{in}},
\label{reduced-first-order-response}
\end{equation}
where
\begin{equation}
\mathcal V
:=
\int_0^\infty d\tau\,
H_{\mathrm{int}}^{\mathrm{TT}}(\tau)
=
-\frac12
\sum_{\sigma,\sigma'=\pm}
\int d^dx\,dv\,dv'\,
\mathbb H_{ij}^{\sigma\sigma'}(v,v';\vec x)
\partial_i\Psi^\sigma(v,\vec x)
\partial_j\Psi^{\sigma'}(v',\vec x).
\label{integrated-reduced-interaction}
\end{equation}
and we defined
\begin{equation}
\mathbb H_{ij}^{\sigma\sigma'}(v,v';\vec x)
:=
\int_0^\infty d\tau\,
h^{\mathrm{TT}}_{ij}(\tau,\vec x)\,
\widetilde f^\sigma(\tau;v)
\widetilde f^{\sigma'}(\tau;v'),
\label{integrated-geometric-kernel}
\end{equation}
where $v$ and $v'$ are two reduced-time internal variables.
The kernels inherit transversality, tracelessness, and
the exchange symmetry
\begin{equation}
\mathbb H_{ij}^{\sigma\sigma'}(v,v';\vec x)
=
\mathbb H_{ji}^{\sigma'\sigma}(v',v;\vec x).
\label{geometric-kernel-symmetry}
\end{equation}
Introduce the commutator and the Hadamard two-point function, respectively,
\begin{align}
C_{\sigma\sigma'}(1,2)
&:=
[\Psi^\sigma(1),\Psi^{\sigma'}(2)],
\\
F_{\sigma\sigma'}(1,2)
&:=
\frac12
\left\langle
\left\{\Psi^\sigma(1),\Psi^{\sigma'}(2)\right\}
\right\rangle_{\mathrm{in}}=
\frac12\left[
G_{\sigma\sigma'}(1,2)
+
G_{\sigma'\sigma}(2,1)
\right].
\label{commutator-symmetric-correlator}
\end{align}
The commutators $C_{\sigma \sigma'}$ are c-numbers, so they do not depend on the particular IN state into consideration. Expanding
Eq.~\eqref{reduced-first-order-response} and using
Eq.~\eqref{geometric-kernel-symmetry}, one obtains
\begin{equation}
\begin{aligned}
\delta G_{\sigma_1\sigma_2}(1,2)
={}&
i\sum_{\sigma,\sigma'=\pm}
\int d^dx\,dv\,dv'\,
\mathbb H_{ij}^{\sigma\sigma'}(v,v';\vec x)
\\
&\times
\partial_i C_{\sigma_1\sigma}(1;v,\vec x)\,
\partial_j F_{\sigma_2\sigma'}(2;v',\vec x)
+(1\leftrightarrow2).
\end{aligned}
\label{TT-reduced-response}
\end{equation}
The derivatives act on the internal spatial arguments. The exchange includes both external field labels and
their spacetime arguments.
The commutator vanishes unless $\sigma=-\sigma_1$ in the first term and $\sigma=-\sigma_2$ in the second one. Fourier transforming, we find
\begin{equation}
C_{\sigma,-\sigma}(1;v,\vec x)
=
\sigma\int\frac{d^dk}{(2\pi)^d}\,
\E^{i\sigma\vec k\cdot(\vec x_1-\vec x)
-i\sigma e_k(u_1-v)}.
\label{reduced-commutator-momentum}
\end{equation}
from which
\begin{equation}
    \partial_iC_{\sigma-\sigma}(1;v, \vec x)=-i\int \frac{d^dk}{(2\pi)^d}\,k_i\,\E^{i\sigma\vec k\cdot(\vec x_1-\vec x)
-i\sigma e_k(u_1-v)}.
\end{equation}
Similarly,
\begin{equation}
F_{\sigma_2\sigma'}(2;v',\vec x)
=
\int\frac{d^dp}{(2\pi)^d}\,
\mathcal F_{\sigma_2\sigma'}(p)\,
\E^{i\sigma_2\vec p\cdot(\vec x_2-\vec x)
-ie_p(\sigma_2u_2+\sigma'v')},
\end{equation}
where
\begin{equation}
\mathcal F_{\sigma\sigma'}(p)
=
\begin{pmatrix}
K_p & N_p+\frac12\\
N_p+\frac12 & K_p^*
\end{pmatrix},
\qquad
\sigma,\sigma'\in\{+,-\}.
\label{symmetric-free-state-data}
\end{equation}
Differentiating with respect to the internal spatial
coordinate gives
\begin{equation}
\partial_{j}F_{\sigma_2\sigma'}(2;v',\vec x)
=
-i\sigma_2
\int\frac{d^dp}{(2\pi)^d}\,
p_j\,\mathcal F_{\sigma_2\sigma'}(p)\,
\E^{i\sigma_2\vec p\cdot(\vec x_2-\vec x)
-ie_p(\sigma_2u_2+\sigma'v')}.
\label{Hadamard-spatial-derivative}
\end{equation}
For the spatial Fourier transform of the geometric kernel, we use
\begin{equation}
\mathbb H_{ij}^{\sigma\sigma'}(v,v';\vec x)
=
\int\frac{d^dq}{(2\pi)^d}\,
\E^{i\vec q\cdot\vec x}\,
\mathbb H_{ij}^{\sigma\sigma'}(v,v';\vec q).
\end{equation}
After substituting all these Fourier representations into
Eq.~\eqref{TT-reduced-response}, we perform first the integration over the spatial coordinate $\vec x$, which gives
a $\delta$-function that we can use to get rid of the $\vec q$-integral. 
Then, we introduce center-of-mass and separation coordinates $\vec X$ and $\vec r$, together with the momenta $\vec Q$ and $\vec L$, as follows:
\begin{equation}
\vec x_1=\vec X-\frac{\vec r}{2},
\qquad
\vec x_2=\vec X+\frac{\vec r}{2},
\qquad
\vec Q=\sigma_1\vec k+\sigma_2\vec p,
\qquad
\vec L=\frac{\sigma_2\vec p-\sigma_1\vec k}{2}.
\label{response-center-relative-variables}
\end{equation}
Using transversality and symmetry of the geometric kernel, 
and writing
\begin{equation}
\vec p_\pm:=\frac{\vec Q}{2}\pm\vec L,
\qquad
e_\pm:=\frac{|\vec p_\pm|^2}{2M},
\end{equation}
we obtain the following expression in terms of the variables $\vec X$ and $\vec r$, as defined in \eqref{response-center-relative-variables}:
\begin{equation}
\delta G_{\sigma_1\sigma_2}
(\vec X,\vec r;u_1,u_2)
=
\mathcal I_{\sigma_1\sigma_2}
(\vec X,\vec r;u_1,u_2)
+
\mathcal I_{\sigma_2\sigma_1}
(\vec X,-\vec r;u_2,u_1),
\label{response-two-leg-decomposition}
\end{equation}
where
\begin{multline}
\mathcal I_{\sigma_1\sigma_2}
=i\sigma_1\,
\sum_{\sigma'=\pm}
\int dv\,dv'
\int\frac{d^dQ}{(2\pi)^d}
\frac{d^d L}{(2\pi)^d}\,L^i L^j
\mathbb H_{ij}^{-\sigma_1,\sigma'}
(v,v';\vec Q)
\\
\times
\mathcal F_{\sigma_2\sigma'}(|\vec p_+|)
\E^{-i\sigma_1e_-(u_1-v)}
\E^{-ie_+(\sigma_2u_2+\sigma'v')}\E^{i\vec Q\cdot\vec X+i\vec L\cdot\vec r}.
\label{response-center-relative-momentum}
\end{multline}
Notice that the spatial phase in these coordinates becomes $\E^{i\vec Q\cdot\vec X+i\vec L\cdot\vec r}$. This phase identifies $\vec Q$ and $\vec L$
as the Fourier variables conjugate to $\vec X$ and $\vec r$, respectively. 

\subsection{The Wigner Representation}
\label{sec:equal-time-wigner-response}

In the free theory, given the spatial homogeneity, we saw that the spatial dependence of the reduced Wightman
two-point functions at equal $u$-time is carried only through
$\vec r\equiv \vec x_2-\vec x_1$, as stated by \eqref{free-fourier-correlation-matrix}. Here, the spatially inhomogeneous perturbation $h_{\mu\nu}$ introduces a
dependence on the center coordinate $\vec X$. Indeed, taking the Fourier transform of $\delta G$ with respect to $\vec r$ yields
\begin{equation}
\delta n_{\sigma\sigma'}(\vec X,\vec\ell;u)
:=
\int d^dr\,\E^{-i\vec\ell\cdot\vec r}\,
\delta G_{\sigma\sigma'}
\left(
u,\vec X-\frac{\vec r}{2};
u,\vec X+\frac{\vec r}{2}
\right).
\label{Wigner-equal-time}
\end{equation}
This is precisely the equal-time spatial Wigner
transform \cite{Wigner:1932eb}, which expresses the information contained in two-point correlation functions
as a function of the phase-space coordinates $(\vec X, \vec \ell)$.

Substituting Eq.~\eqref{response-two-leg-decomposition}
into Eq.~\eqref{Wigner-equal-time} gives two contributions.
The integration over $\vec r$ fixes $\vec L=\pm \vec\ell$ in the first and second term, respectively. In the normal sector ($\sigma=-\sigma'$), up to an overall
sign, 
\begin{equation}
\vec Q=\vec p-\vec k,
\qquad
\vec\ell=\frac{\vec p+\vec k}{2},
\end{equation}
so that $\vec Q$ is the momentum transfer supplied by
the perturbation, while $\vec\ell$ is the average
momentum.
In the anomalous sector $(\sigma=\sigma')$, describing pair
coherence, one instead has, up to an overall sign,
\begin{equation}
\vec Q=\vec k+\vec p,
\qquad
\vec\ell=\frac{\vec p-\vec k}{2}.
\end{equation}
Here $\vec Q$ is the total pair momentum and
$\vec\ell$ is the relative momentum in the
center-of-mass parametrization.

We now evaluate the Wigner transform
\eqref{Wigner-equal-time}. Collecting the $v$-time integrals, leads us to introduce the \textit{transfer kernel}
\begin{multline}
\mathcal T_{ij}^{\sigma \sigma'}(\vec Q,\vec\ell):= \int dv\,dv'\,
\mathbb H_{ij}^{\sigma\sigma'}(v,v';\vec Q)\,
\E^{-i\sigma e_-v-i\sigma'e_+v'}\\=
\int_0^\infty d\tau\,
h_{ij}^{\mathrm{TT}}(\tau,\vec Q)\,
f_{|\vec p_-|}^{\,\sigma}(\tau)
f_{|\vec p_+|}^{\,\sigma'}(\tau),\qquad \vec p_\pm:=\frac{\vec Q}{2}\pm\vec\ell,
\label{transfer kernel}
\end{multline}
where $f_p^+=f_p^{\mathrm{out}}$ and
$f_p^-=(f_p^{\mathrm{out}})^*$.
The second equality follows from the exact reconstruction
formula. These kernels contain the dependence on the
metric perturbation and the exact bulk temporal dynamics.
We also abbreviate
\begin{equation}
N_\pm\equiv N_{|\vec p_\pm|},
\qquad
K_\pm\equiv K_{|\vec p_\pm|},
\qquad
\int_{\vec Q}\equiv
\int\frac{d^dQ}{(2\pi)^d}.
\end{equation}

Using the exchange symmetry
\eqref{geometric-kernel-symmetry}, the general equal-time
response becomes
\begin{equation}
\delta n_{\sigma_1\sigma_2}(\vec X,\vec\ell;u)
=
i\ell^i\ell^j\int_{\vec Q}\sum_{\sigma=\pm}
\Big[
\sigma_1
\mathcal T_{ij}^{-\sigma_1,\sigma}
\mathcal F_{\sigma_2\sigma}(|\vec p_+|)
+
\sigma_2
\mathcal T_{ij}^{\sigma,-\sigma_2}
\mathcal F_{\sigma_1\sigma}(|\vec p_-|)
\Big]\E^{i\vec Q\cdot\vec X
-iu(\sigma_1e_-+\sigma_2e_+)}.
\label{general-equal-time-wigner-response}
\end{equation}
where all $\mathcal T_{ij}^{\sigma \sigma'}\equiv \mathcal T_{ij}^{\sigma \sigma'}(\vec Q,\vec\ell)$. The dependence on the time $u$ enters
only through the exponential phase. The conjugate
variable can be written as
\begin{equation}
\sigma_1e_-+\sigma_2e_+
=
\frac{\sigma_1+\sigma_2}{2M}
\left(
\frac{|\vec Q|^2}{4}+|\vec\ell|^2
\right)
+
\frac{\sigma_2-\sigma_1}{2M}\,
\vec Q\cdot\vec\ell.
\label{equal-time-response-phase}
\end{equation}
Two qualitatively different structures appear:
\begin{itemize}
\item In the normal sectors, $\sigma_1=-\sigma_2$,
the variable conjugate to $u$ is linear in $\vec Q$.
Up to an overall sign in the temporal phase,
\begin{equation}
\E^{i\vec Q\cdot\vec X}
\E^{-i(\vec v_\ell\cdot\vec Q)u}
=
\E^{i\vec Q\cdot(\vec X-\vec v_\ell u)},
\qquad
\vec v_\ell:=\frac{\vec\ell}{M}.
\end{equation}
This describes free transport with velocity
$\vec v_\ell$.

\item In the anomalous sectors, $\sigma_1=\sigma_2$,
the temporal phase instead reads, up to an overall sign,
\begin{equation}
\E^{-iu\left(
|\vec\ell|^2/M+|\vec Q|^2/(4M)
\right)}.
\end{equation}
The quadratic dependence on $\vec Q$ describes
Schr\"odinger dispersion in the center coordinate,
with effective mass $2M$.
\end{itemize}
\subsection{First-order corrections from metric perturbations}
Consider, for example, 
\begin{equation}
\delta n_{-+}
=
\delta n_{N_+}
+
\delta n_{N_-}
+
\delta n_{K_+}
+
\delta n_{K_-^*},
\label{normal-response-four-contributions}
\end{equation}
where the four terms are
\begin{align}
\delta n_{N_+}
&=
-i\ell^i\ell^j
\int\frac{d^dQ}{(2\pi)^d}\,
\E^{i\vec Q\cdot(\vec X-\vec v_\ell u)}
\left(N_++\frac12\right)
\mathcal T_{ij}^{+-},
\\
\delta n_{N_-}
&=
+i\ell^i\ell^j
\int\frac{d^dQ}{(2\pi)^d}\,
\E^{i\vec Q\cdot(\vec X-\vec v_\ell u)}
\left(N_-+\frac12\right)
\mathcal T_{ij}^{+-},
\\
\delta n_{K_+}
&=
-i\ell^i\ell^j
\int\frac{d^dQ}{(2\pi)^d}\,
\E^{i\vec Q\cdot(\vec X-\vec v_\ell u)}
K_+\mathcal T_{ij}^{++},
\\
\delta n_{K^*_-}
&=
+i\ell^i\ell^j
\int\frac{d^dQ}{(2\pi)^d}\,
\E^{i\vec Q\cdot(\vec X-\vec v_\ell u)}
K_-^*\mathcal T_{ij}^{--}.
\label{normal-response-components}
\end{align}
All contributions share the dependence
$\vec X-\vec v_\ell u$, characteristic of free non-relativistic transport. Collecting the terms gives
\begin{equation}
\delta n_{-+}(\vec X,\vec\ell;u)
=
i\ell^i\ell^j\int_{\vec Q} \left[
(N_--N_+)\mathcal T_{ij}^{+-}
+
K_-^*\mathcal T_{ij}^{--}
-
K_+\mathcal T_{ij}^{++}
\right]\,\E^{i\vec Q\cdot(\vec X-\vec v_\ell u)}.
\label{final-normal-wigner-response}
\end{equation}
For the component $\delta n_{++}$, Eq.
\eqref{general-equal-time-wigner-response} instead yields
\begin{equation}
\delta n_{++}(\vec X,\vec\ell;u)=
i\ell^i\ell^j\int_{\vec Q}\left[
K_+\mathcal T_{ij}^{-+}
+
K_-\mathcal T_{ij}^{+-}
+
(1+N_-+N_+)\mathcal T_{ij}^{--}
\right]\E^{i\vec Q\cdot\vec X-iu(e_-+e_+)}.
\label{final-anomalous-wigner-response}
\end{equation}
The external phase is
\begin{equation}
\E^{-iu(e_-+e_+)}
=
\exp\left[
-iu\left(
\frac{|\vec\ell|^2}{M}
+
\frac{|\vec Q|^2}{4M}
\right)
\right],
\end{equation}
showing the quadratic Schr\"odinger dispersion. The remaining components satisfy
\begin{align}
\delta n_{+-}(\vec X,\vec\ell;u)
&=
\delta n_{-+}(\vec X,-\vec\ell;u),
\\
\delta n_{--}(\vec X,\vec\ell;u)
&=
\left[
\delta n_{++}(\vec X,-\vec\ell;u)
\right]^*.
\end{align}
\subsection{Factorized form of the metric perturbation}
\label{sec:radiation-geometric-kernels}
Throughout this subsection, we consider the factorized form
\begin{equation}
h_{ij}^{\mathrm{TT}}(\tau,\vec x)
=
\epsilon\,g(\tau)\,\gamma_{ij}(\vec x),
\qquad
\gamma_{ij}=\gamma_{ji},
\qquad
\partial_i\gamma_{ij}=0,
\qquad
\delta^{ij}\gamma_{ij}=0,
\label{factorized-radiation-perturbation}
\end{equation}
where $g$ and $\gamma_{ij}$ are real and $\epsilon$
controls the perturbation amplitude.
The transfer kernels become
\begin{equation}
\mathcal T_{ij}^{\sigma\sigma'}(\vec Q,\vec\ell)
=
\epsilon\,\gamma_{ij}(\vec Q)\,
\mathcal J_{\sigma\sigma'}(p_-,p_+),
\qquad
p_\pm:=\left|\frac{\vec Q}{2}\pm\vec\ell\right|,
\label{radiation-factorized-kernels}
\end{equation}
with
\begin{equation}
\mathcal J_{\sigma\sigma'}(p_-,p_+)
:=
\int_0^\infty d\tau\,
g(\tau)f_{p_-}^{\,\sigma}(\tau)f_{p_+}^{\,\sigma'}(\tau).
\label{radiation-temporal-integrals}
\end{equation}
Reality of $g$ and symmetry under exchange of the
two factors imply
\begin{equation}
\mathcal J_{--}=\mathcal J_{++}^*,
\qquad
\mathcal J_{-+}=\mathcal J_{+-}^*,
\qquad
\mathcal J_{\sigma\sigma'}(p_-,p_+)
=
\mathcal J_{\sigma'\sigma}(p_+,p_-).
\label{reality conditions}
\end{equation}
Thus, the whole temporal calculation is included in $\mathcal J_{++}$ and $\mathcal J_{+-}$. To evaluate these kernels analytically, the closed-form expression of the bulk temporal modes $f^s_p$ is needed. We will carry out specific calculations for the radiation-domination era in $D=4$ in Section \ref{sec:radiation-example}. In what follows, we will provide examples for the spatial part, which, as we keep the factorized form \eqref{factorized-radiation-perturbation} of the metric perturbation, does not depend on the explicit form of the temporal modes.

\paragraph{Spatially homogeneous deformation.}

As a first example, take
\begin{equation}
\gamma_{ij}(\vec x)=e_{ij},
\qquad
e_{ij}=e_{ji},
\qquad
\delta^{ij}e_{ij}=0,
\end{equation}
where $e_{ij}$ is constant. This describes a homogeneous
anisotropic deformation, whose Fourier transform is
\begin{equation}
\gamma_{ij}(\vec Q)
=
(2\pi)^d\delta^{(d)}(\vec Q)\,e_{ij}.
\end{equation}
The momentum integral therefore selects $\vec Q=\vec 0$,
so that $p_-=p_+=\ell:=|\vec\ell|$.
In particular, $N_--N_+=0$, and
Eq.~\eqref{final-normal-wigner-response} reduces to
\begin{equation}
\delta N(\vec\ell)
=
2\epsilon\,\ell^i\ell^je_{ij}\,
\operatorname{Im}
\left[
K_\ell\mathcal J_{++}(\ell,\ell)
\right].
\label{homogeneous-radiation-occupation-response}
\end{equation}
Similarly,
\begin{equation}
\delta n_{++}(\vec\ell;u)
=
e^{-2ie_\ell u}\,\delta K(\vec\ell),
\end{equation}
with
\begin{equation}
\delta K(\vec\ell)
=
2i\epsilon\,\ell^i\ell^je_{ij}
\left[
K_\ell\mathcal J_{+-}(\ell,\ell)
+
\left(N_\ell+\frac12\right)
\mathcal J_{--}(\ell,\ell)
\right].
\label{homogeneous-pair-coherence-response}
\end{equation}
\paragraph{Monochromatic spatial deformation.}

As an explicit inhomogeneous example, consider a single
spatial Fourier component,
\begin{equation}
q_{ij}(\vec x)
=
\tilde{e}_{ij}e^{i\vec Q_0\cdot\vec x},
\qquad\tilde{e}_{ij}=e_{ij}\E^{i\varphi},
\qquad
Q_0^i e_{ij}=0,
\qquad
\delta^{ij}e_{ij}=0,
\label{monochromatic-spatial-profile}
\end{equation}
where ${e}_{ij}$ is constant and real. The corresponding real perturbation
\begin{equation}
\gamma_{ij}(\vec x)
=
e_{ij}\cos(\vec Q_0\cdot\vec x+\varphi),
\qquad
e_{ij}=e_{ji},
\qquad
Q_0^i e_{ij}=0,
\qquad
\delta^{ij}e_{ij}=0,
\label{monochromatic-spatial-profile-real}
\end{equation}
is then obtained by just taking the real part of $q_{ij}$.
The Fourier transform of $q_{ij}$ is
\begin{equation}
q_{ij}(\vec Q)
=
(2\pi)^d\,\tilde{e}_{ij}\delta^{(d)}(\vec Q-\vec Q_0).
\end{equation}
Consequently, the spatial integral reduces to the general form
\begin{equation}
\int\frac{d^dQ}{(2\pi)^d}\,
q_{ij}(\vec Q)
F(\vec Q,\vec\ell)e^{i\vec Q\cdot\vec X}
=
\tilde{e}_{ij}\,\E^{i\vec Q_0\cdot\vec X}
F(\vec Q_0,\vec\ell).
\label{monochromatic-spatial-integral}
\end{equation}
Unlike the homogeneous case, the two temporal momenta
\begin{equation}
p_\pm
=
\left|\frac{\vec Q_0}{2}\pm\vec\ell\right|
\end{equation}
are generally different. For the anomalous response, define
\begin{align}
B(\vec Q_0,\vec\ell)
:={}&
K_+\mathcal J_{-+}(p_-,p_+)
+
K_-\mathcal J_{+-}(p_-,p_+)+
(1+N_-+N_+)\mathcal J_{--}(p_-,p_+).
\label{monochromatic-anomalous-amplitude}
\end{align}
Substituting into
Eq.~\eqref{final-anomalous-wigner-response} yields
\begin{equation}
\begin{aligned}
\delta n_{++}(\vec X,\vec\ell;u)
={}&
i\epsilon\,\ell^i\ell^j\tilde{e}_{ij}\,
\E^{i\vec Q_0\cdot\vec X}
B(\vec Q_0,\vec\ell)\,
\exp\left[
-iu\left(
\frac{|\vec\ell|^2}{M}
+
\frac{|\vec Q_0|^2}{4M}
\right)
\right],
\end{aligned}
\label{monochromatic-anomalous-response}
\end{equation}
from which we define $\delta K$ as the $u$-independent part of $\delta n_{++}$:
\begin{equation}
\delta K(\vec X,\vec\ell)
:=
i\epsilon\,\ell^i\ell^j\tilde e_{ij}\,
\E^{i\vec Q_0\cdot\vec X}
B(\vec Q_0,\vec\ell),
\label{delta K inhomo}
\end{equation}
For the component $(-,+)$, define
\begin{align}
A(\vec Q_0,\vec\ell)
:={}&
(N_--N_+)\mathcal J_{+-}(p_-,p_+)
+
K_-^*\mathcal J_{--}(p_-,p_+)
-
K_+\mathcal J_{++}(p_-,p_+).
\label{monochromatic-normal-amplitude}
\end{align}
The corresponding response is
\begin{equation}
\delta n_{-+}(\vec X,\vec\ell;u)
=
i\epsilon\,\ell^i\ell^j\tilde e_{ij}\,
\E^{i\vec Q_0\cdot(\vec X-\vec v_\ell u)}
A(\vec Q_0,\vec\ell).
\label{monochromatic-normal-response}
\end{equation}
Factoring out the temporal phase defines the
$u$-independent amplitude
\begin{equation}
\delta N(\vec X,\vec\ell)
:=
i\epsilon\,\ell^i\ell^j\tilde e_{ij}\,
\E^{i\vec Q_0\cdot\vec X}
A(\vec Q_0,\vec\ell).
\label{delta N inhomo}
\end{equation}
Unlike the homogeneous metric perturbation, this $q_{ij}$ breaks spatial homogeneity. Consequently, both $\delta N$ and $\delta K$ depend on the center coordinate $\vec X$. 

\subsection{Phase-space dynamics}
\label{sec:phase-space-dynamics}

The Wigner representation $\delta n_{\sigma\sigma'}$ makes the $u$-time dependence manifest and leads to a direct dynamical interpretation. In the normal sector,
Eq.~\eqref{final-normal-wigner-response} depends on
$\vec X$ and $u$ only through the combination
$\vec X-\vec\ell u/M$. Consequently,
\begin{equation}
\left(
\partial_u+\frac{\vec\ell}{M}\cdot\nabla_{\vec X}
\right)
\delta n_{-+}(\vec X,\vec\ell;u)=0.
\label{normal-phase-space-transport}
\end{equation}
This is a collisionless transport equation. Its
velocity is the group velocity associated with the
reduced dispersion relation,
\begin{equation}
\vec v_\ell
=
\nabla_{\vec\ell}\;e_\ell
=
\frac{\vec\ell}{M},
\qquad
e_\ell=\frac{|\vec\ell|^2}{2M}.
\end{equation}
For each fixed momentum $\vec\ell$, the response
therefore translates in $\vec X$ without changing
its profile:
\begin{equation}
\delta n_{-+}(\vec X,\vec\ell;u)
=
\delta n_{-+}
\left(
\vec X-\vec v_\ell(u-u_{\mathrm{ref}}),
\vec\ell;u_{\mathrm{ref}}
\right).
\end{equation}
Equivalently, it remains constant along the trajectories
\begin{equation}
\vec X(u)
=
\vec X(u_{\mathrm{ref}})
+
\vec v_\ell(u-u_{\mathrm{ref}}).
\end{equation}
The anomalous component of the response instead satisfies
\begin{equation}
i\partial_u\delta n_{++}
=
\left(
-\frac{\nabla_{\vec X}^2}{4M}
+\frac{|\vec\ell|^2}{M}
\right)\delta n_{++},
\label{anomalous-phase-space-evolution}
\end{equation}
while its conjugate obeys
\begin{equation}
i\partial_u\delta n_{--}
=
-\left(
-\frac{\nabla_{\vec X}^2}{4M}
+\frac{|\vec\ell|^2}{M}
\right)\delta n_{--}.
\end{equation}
The anomalous correlator describes coherence between
pairs of modes. In the $(+,+)$ sector, their momenta
are
\begin{equation}
\vec k=\frac{\vec Q}{2}-\vec\ell,
\qquad
\vec p=\frac{\vec Q}{2}+\vec\ell.
\end{equation}
Thus, $\vec Q=\vec k+\vec p$ is the total pair momentum,
while $\vec\ell=(\vec p-\vec k)/2$ is the relative
momentum. Since each mode has mass $M$, their total
kinetic energy is
\begin{equation}
\frac{|\vec k|^2}{2M}+\frac{|\vec p|^2}{2M}
=
\frac{|\vec Q|^2}{4M}+\frac{|\vec\ell|^2}{M}.
\end{equation}
This is the standard separation into center-of-mass
and relative motion. The center of mass has total
mass $2M$, whereas the relative motion has reduced
mass $M/2$.

In the Wigner representation, $\vec Q$ is Fourier
conjugate to $\vec X$, so the center-of-mass kinetic
energy becomes the differential operator
$-\nabla_{\vec X}^2/(4M)$.  Equation~
\eqref{anomalous-phase-space-evolution} therefore
describes the free center-of-mass propagation of
pair coherence at fixed relative momentum $\vec \ell$.
The quadratic dependence on $\vec Q$ allows a
spatially localized coherence profile to spread
in $\vec X$ as $u$ evolves.
\section{Radiation Domination in D=4}
\label{sec:radiation-example}

In this section, we will focus on $D=4$ and $\alpha=1$, which gives $a(\tau)=k_\star\tau$.
The corresponding four-dimensional FLRW metric describes an expanding, spatially flat universe whose expansion
is driven by a perfect radiation fluid with equation of state $P=\rho/3$ (see Table~\ref{tab:cosmological-eras}).
This is known as the radiation-dominated era. For this specific case, we will explicitly solve the temporal-mode equation
\begin{equation}
f_p''(\tau)
+
\left(p^2+\mu^2\tau^2\right)f_p(\tau)=0,
\qquad
\mu:=Mk_\star.
\label{radiation-mode-equation}
\end{equation}
This equation can be mapped into Weber's differential equation, whose exact solutions are linear combinations of parabolic cylinder functions $D_\nu(\tau)$. Knowing the closed-form expressions of the temporal modes
will allow us to first compute the free-theory data
$(N_p,K_p)$, matching known results in the literature \cite{Redi:2022myr}.
We will then consider a metric perturbation of the form
\eqref{factorized-radiation-perturbation}.
For specific profiles of $g(\tau)$, we will explicitly
compute the kernels \eqref{radiation-temporal-integrals}.
Together with the free-theory data, these kernels fully
determine the first-order responses $\delta N$ and
$\delta K$ in the perturbed theory, as shown
by \eqref{delta K inhomo} and \eqref{delta N inhomo}. In particular, for $g(\tau)$, we will first consider a rectangular pulse that switches on and off instantaneously. For this profile, the temporal kernels are determined
by the temporal modes and their derivatives evaluated
at the times when the perturbation switches on and off. Then, we will consider a smoothened version of this rectangular pulse, given by the Gaussian profile \eqref{gaussian-metric-profile}, representing a perturbation that smoothly turns on
and off in time. We will ultimately introduce an oscillating
factor (see \eqref{oscillating profile}), which,
combined with the spatial part $q_{ij}$, given by \eqref{monochromatic-spatial-profile}, produces
a perturbation $h_{\mu\nu}$ consisting of a single plane wave that smoothly turns on and off in time.
We will present analytic results mainly for these latter two examples.
Details on the computations are given in Appendix \ref{app:temporal-kernels-appell}. Here we will just show the main results. Although quite cumbersome, the results take the form
of finite and infinite linear combinations of Appell
$F_2$ functions for the Gaussian and Gaussian-oscillating profiles,
respectively. The calculation relies on the results of \cite{SaadHall2003} and their generalization.

\subsection{Exact outgoing modes and asymptotic matching}

Introducing
\begin{equation}
z=\E^{i\pi/4}\sqrt{2\mu}\,\tau,
\qquad
\eta_p:=\frac{p^2}{2\mu}=\frac{e_p}{k_\star},
\qquad
\nu_p:=-\frac12-i\eta_p,
\end{equation}
Eq.~\eqref{radiation-mode-equation} becomes Weber's equation,
\begin{equation}
\frac{d^2f_p}{dz^2}
+
\left(\nu_p+\frac12-\frac{z^2}{4}\right)f_p=0.
\end{equation}
Its general solution is a linear combination of two
independent parabolic cylinder functions,
\begin{equation}
f_p(\tau)
=
A_p D_{\nu_p}
\left(\E^{i\pi/4}\sqrt{2\mu}\,\tau\right)
+
B_p D_{\nu_p^*}
\left(\E^{-i\pi/4}\sqrt{2\mu}\,\tau\right).
\label{gensolution}
\end{equation}
Choices of $A_p,B_p$ satisfying the canonical Wronskian condition select a decomposition of the complexified solution space into conjugate subspaces and define
the associated annihilation and creation operators.
The choice $B_p=0$, in particular, selects the desired OUT decomposition, whose annihilation modes have positive adiabatic
frequency in the asymptotic future.

The outgoing solution reads
\begin{equation}
f_p^+(\tau)
=
A_p D_{\nu_p}
\left(\E^{i\pi/4}\sqrt{2\mu}\,\tau\right),
\qquad
f_p^-=(f_p^+)^*,
\label{radiation-exact-outgoing-mode}
\end{equation}
where $A_p$ is to be fixed by asymptotic matching.
Using the large-$z$ expansion
\begin{equation}
D_\nu(z)
=
z^\nu \E^{-z^2/4}
\left[
1-\frac{\nu(\nu-1)}{2z^2}
+O(z^{-4})
\right],
\end{equation}
one obtains, at fixed $p$,
\begin{equation}
\begin{aligned}
f_p^+(\tau)
={}&
A_p(2\mu)^{-1/4}\tau^{-1/2}
\E^{\pi\eta_p/4-i\pi/8}
\E^{-i\mu\tau^2/2}
\E^{-i\eta_p\log(\sqrt{2\mu}\,\tau)}
\left[1+O(\tau^{-2})\right].
\end{aligned}
\end{equation}

Matching to the normalized outgoing behavior (see \eqref{adiabatic-modes}) fixes
\begin{equation}
A_p
=
(2\mu)^{-1/4}
\exp\left[
-\frac{\pi\eta_p}{4}
+\frac{i\pi}{8}
+i\eta_p\log\left(\sqrt{2\mu}\,
\tau_{\mathrm{ref}}\right)
\right],\quad \tau_{\rm ref}>0.
\end{equation}
Given that $\eta_p=e_p/k_\star$, the reduced time is
\begin{equation}
u(\tau)=\frac1{k_\star}
\log\left(\frac{\tau}{\tau_{\mathrm{ref}}}\right),
\qquad
e_pu(\tau)=\eta_p
\log\left(\frac{\tau}{\tau_{\mathrm{ref}}}\right).
\end{equation} We choose $\tau_{\mathrm{ref}}=\tau_\star=1/k_\star$.
With this convention, the exact outgoing mode satisfies
\begin{equation}
f_p^+(\tau)
=
\frac{e^{-i\mu\tau^2/2}}{\sqrt{2\mu\tau}}\,
\E^{-ie_p u(\tau)}
\left[1+O(\tau^{-2})\right],\quad u(\tau)=\frac1{k_\star}\log(k_\star\tau),
\label{radiation-exact-asymptotics}
\end{equation}
\subsection{Free-data from reduced Wightman functions}
\label{sec:radiation-wightman-initial-data}

We now compute the free-theory  $(N_p,K_p)$ by spatial Fourier transform of reduced Wightman functions. This calculation is equivalent to the standard Bogoliubov method, and explicit results are already present in the literature \cite{Redi:2022myr}. We include this calculation for completeness, since
the free-theory data are required to evaluate the perturbative corrections, as shown in Eqs.~\eqref{delta K inhomo} and \eqref{delta N inhomo}.
Define
\begin{equation}
Q_{\vec p}:=\int d^dx\,\E^{-i\vec p\cdot\vec x}Q(\vec x),
\qquad
\Pi_{\vec p}:=\int d^dx\,\E^{-i\vec p\cdot\vec x}\Pi(\vec x),
\end{equation}
where $Q(\vec x)$ and $\Pi(\vec x)$ have been defined in \eqref{initial-data-mode-decomposition-1} and \eqref{initial-data-mode-decomposition-2}.
In terms of IN oscillators,
\begin{align}
Q_{\vec p}
&=
\frac{1}{\sqrt{2p}}
\left[
a_{\mathrm{in}}(\vec p)
+
a_{\mathrm{in}}^\dagger(-\vec p)
\right],
\\
\Pi_{\vec p}
&=
-i\sqrt{\frac p2}
\left[
a_{\mathrm{in}}(\vec p)
-
a_{\mathrm{in}}^\dagger(-\vec p)
\right],
\qquad p=|\vec p|>0,
\end{align}
which gives
\begin{align}
\langle Q_{\vec p}Q_{\vec q}\rangle_{\mathrm{in}}
&=
(2\pi)^3\delta^3(\vec p+\vec q)\frac1{2p},
\\
\langle\Pi_{\vec p}\Pi_{\vec q}\rangle_{\mathrm{in}}
&=
(2\pi)^3\delta^3(\vec p+\vec q)\frac p2,
\\
\langle Q_{\vec p}\Pi_{\vec q}\rangle_{\mathrm{in}}
&=
(2\pi)^3\delta^3(\vec p+\vec q)\frac i2,
\\
\langle\Pi_{\vec p}Q_{\vec q}\rangle_{\mathrm{in}}
&=
-(2\pi)^3\delta^3(\vec p+\vec q)\frac i2,
\qquad p=|\vec p|>0.
\label{radiation-initial-covariances}
\end{align}

The initial values of the temporal modes are
\begin{align}
f_p^+(0)
&=
A_p\,
\frac{2^{\nu_p/2}\sqrt{\pi}}
{\Gamma((1-\nu_p)/2)},
\label{radiation-outgoing-initial-data-1}
\\
f_p^{+\prime}(0)
&=
-A_p e^{i\pi/4}\sqrt{2\mu}\,
\frac{2^{(\nu_p+1)/2}\sqrt{\pi}}
{\Gamma(-\nu_p/2)}.
\label{radiation-outgoing-initial-data-2}
\end{align}
Evaluating the outgoing field expansion and its time
derivative at $\tau=0$ gives
\begin{align}
Q_{\vec p}
&=
f_p^+(0)a(\vec p)
+
f_p^+(0)^*a^\dagger(-\vec p),
\\
\Pi_{\vec p}
&=
f_p^{+\prime}(0)a(\vec p)
+
f_p^{+\prime}(0)^*a^\dagger(-\vec p).
\end{align}
The Wronskian condition \eqref{mode-wronskian} allows us to invert these relations:
\begin{equation}
a(\vec p)
=
i\left[
f_p^+(0)^*\Pi_{\vec p}
-
f_p^{+\prime}(0)^*Q_{\vec p}
\right].
\end{equation}
Consequently,
\begin{equation}
\Psi(u,\vec x)
=
i\int\frac{d^3p}{(2\pi)^3}\,
e^{i\vec p\cdot\vec x-ie_pu}
\left[
f_p^+(0)^*\Pi_{\vec p}
-
f_p^{+\prime}(0)^*Q_{\vec p}
\right].
\label{reduced-field-from-initial-data}
\end{equation}

The two-point Wightman functions are given by
\begin{align}
\left\langle
\Psi^\dagger(u,\vec r)\Psi(u,\vec0)
\right\rangle_{\mathrm{in}}
&=
\int\frac{d^3p}{(2\pi)^3}\,
e^{-i\vec p\cdot\vec r}
\left[
\frac p2|f_p^+(0)|^2
+\frac1{2p}|f_p^{+\prime}(0)|^2-\frac12
\right],
\\
\left\langle
\Psi(u,\vec r)\Psi(u,\vec0)
\right\rangle_{\mathrm{in}}
&=
-\int\frac{d^3p}{(2\pi)^3}\,
e^{i\vec p\cdot\vec r-2ie_pu}
\left[
\frac p2\left[f_p^+(0)^*\right]^2
+\frac1{2p}\left[f_p^{+\prime}(0)^*\right]^2
\right].
\label{radiation-reduced-wightman}
\end{align}
Fourier transforming and using \eqref{radiation-outgoing-initial-data-1} and \eqref{radiation-outgoing-initial-data-2} yields
\begin{equation}
N_p+\frac12
=
\pi e^{-\pi\eta_p/2}
\left[
\frac{p}
{4\sqrt{\mu}\,
|\Gamma(\frac34+\frac{i\eta_p}{2})|^2}
+
\frac{\sqrt{\mu}}
{p\,|\Gamma(\frac14+\frac{i\eta_p}{2})|^2}
\right].
\label{result for N}
\end{equation}
Upon identifying $k_\star=a_R^2H_R$ and using Euler's reflection formula, we recover
the result of  \cite{Redi:2022myr}. Similarly,
\begin{equation}
K_p
=
-\pi(A_p^*)^2\,2^{\nu_p^*}
\left[
\frac{p}
{2\,\Gamma(\frac{1-\nu_p^*}{2})^2}
-
\frac{2i\mu}
{p\,\Gamma(-\frac{\nu_p^*}{2})^2}
\right].
\label{radiation-pair-coherence-gamma}
\end{equation}
\subsection{Transfer kernels in radiation-domination era}
\label{sec:radiation-geometric-kernels}

For a perturbation of the FLRW metric of the form
\eqref{factorized-radiation-perturbation}, the two independent
transfer kernels are
\begin{align}
\mathcal J_{++}(p_-,p_+)
&=
A_{p_-}A_{p_+}
\int_0^\infty d\tau\,g(\tau)\,
D_{\nu_{p_-}}(z)D_{\nu_{p_+}}(z),
\\
\mathcal J_{+-}(p_-,p_+)
&=
A_{p_-}A_{p_+}^*
\int_0^\infty d\tau\,g(\tau)\,
D_{\nu_{p_-}}(z)D_{\nu_{p_+}^*}(\bar z),
\qquad
z=e^{i\pi/4}\sqrt{2\mu}\,\tau.
\label{radiation-cylinder-kernels}
\end{align}
The remaining components follow from
$\mathcal J_{--}=\mathcal J_{++}^*$ and
$\mathcal J_{-+}=\mathcal J_{+-}^*$.
We will evaluate these kernels considering
different profiles. Given the expressions \eqref{result for N} and \eqref{radiation-pair-coherence-gamma} for $N_p$ and $K_p$, together with the identities \eqref{reality conditions}, the results in this section are sufficient to determine $\delta n_{\sigma\sigma'}$ 
for metric perturbations of the form \eqref{factorized-radiation-perturbation} with the temporal profiles analysed below.

\paragraph{Finite-interval profile.}
Consider 
\begin{equation}
g(\tau)
=
\Theta(\tau-\tau_a)-\Theta(\tau-\tau_b),
\qquad
0<\tau_a<\tau_b,
\label{finite-interval-metric-profile}
\end{equation}
For the finite-interval profile
\eqref{finite-interval-metric-profile}, the temporal
kernels reduce to boundary terms. Indeed, the mode
equation implies
\begin{equation}
\frac{d}{d\tau}
\left[
f_p^\sigma(f_q^{\sigma'})'-(f_p^\sigma)'f_q^{\sigma'}
\right]
=
(p^2-q^2)f_p^\sigma f_q^{\sigma'},
\end{equation}
with $\sigma,\sigma'=\pm$. Consequently, for $p^2\neq q^2$,
\begin{equation}
\mathcal J_{\sigma\sigma'}(p,q)
=
\left[
\frac{
f_p^\sigma(f_q^{\sigma'})'-(f_p^\sigma)'f_q^{\sigma'}
}{
p^2-q^2
}
\right]_{\tau_a}^{\tau_b}.
\label{finite-interval-kernel-boundary}
\end{equation}
The coincident limit---relevant for the case $\gamma_{ij}(\vec x)=e_{ij}$, with $e_{ij}$ real constant---follows by setting
$q^2=p^2+\varepsilon$ and expanding
$f_q^+=f_p^++\varepsilon\partial_{p^2}f_p^+
+O(\varepsilon^2)$ in
Eq.~\eqref{finite-interval-kernel-boundary}. In the limit $\epsilon\to 0$, this gives
\begin{equation}
\mathcal J_{\sigma\sigma'}(p,p)
=
\left[
(f_p^\sigma)'\,\partial_{p^2}f_p^{\sigma'}
-
f_p^\sigma\,\partial_{p^2}(f_p^{\sigma'})'
\right]_{\tau_a}^{\tau_b}.
\label{finite-interval-coincident-kernel}
\end{equation}
This identity holds beyond radiation domination;
its explicit evaluation requires only the modes and
their time and momentum derivatives at the endpoints.

\paragraph{Smooth profile.} As a second example, consider
\begin{equation}
g(\tau)
=
\left(\frac{\tau}{T}\right)^2
\exp\left[1-\left(\frac{\tau}{T}\right)^2\right],
\qquad T>0,
\label{gaussian-metric-profile}
\end{equation}
satisfying $g(0)=g'(0)=0$, $g(T)=1$, and
$g(\tau)\to0$ as $\tau\to\infty$.
This profile describes a perturbation that smoothly turns on and off in time.

The detailed computation of the temporal kernels in this specific case is shown in Appendix~\ref{app:temporal-kernels-appell}. Using the confluent hypergeometric representation \eqref{eq:parabolic-cylinder-kummer}
of the parabolic cylinder functions, the temporal
integrals reduce to Laplace transforms of products
of ${}_1F_1$ functions. Leveraging \cite{SaadHall2003}, the resulting kernels are given by
\begin{align}
\mathcal J_{++}(p_-,p_+)
&=
\frac{
e\,T\,\pi\,2^{-a-b-1}A_{p_-}A_{p_+}
}{
(1+i\rho)^{3/2}
}
H_{++}(a,b;\rho),
\label{radiation-Jpp-result}
\\
\mathcal J_{+-}(p_-,p_+)
&=
e\,T\,\pi\,2^{-a-\bar b-1}
A_{p_-}A_{p_+}^*\,
H_{+-}(a,\bar b;\rho),
\label{radiation-Jpm-result}
\end{align}
where
\begin{equation}
a=-\frac{\nu_{p_-}}{2},
\qquad
b=-\frac{\nu_{p_+}}{2},
\qquad
\rho=\mu T^2.
\end{equation}
The functions $H_{++}$ and $H_{+-}$ are linear combinations of four Appell $F_2$ functions. Their expression is shown in \eqref{eq:Gpp-appell} and \eqref{eq:Gpm-appell}.

\paragraph{Oscillating temporal profile.} Finally, consider the following oscillating temporal profile
\begin{equation}
g_\sigma(\tau)
=
\left(\frac{\tau}{T}\right)^2
\exp\left[1-\left(\frac{\tau}{T}\right)^2\right]
e^{i\sigma\omega_0\tau},
\qquad
\sigma=\pm1,
\qquad
\omega_0\geq0.
\label{oscillating profile}
\end{equation}
The complete profile, obtained by combining \eqref{oscillating profile} with the spatial dependence
\eqref{monochromatic-spatial-profile},
 describes a plane wave
of frequency $\omega_0$ multiplied by a smooth function to localize it in time:
\begin{equation}
  q_{ij}(\tau,\vec x)=\tilde{e}_{ij}g(\tau)e^{i(\vec Q_0\cdot\vec x-\omega_0\tau)},
\end{equation}
with $\vec Q_0$ fixed and $\tilde{e}_{ij}$ constant. We can also interpret this profile as describing an oscillating perturbation
of characteristic duration $T$.
Its temporal Fourier spectrum is concentrated around
$\omega_0$, with characteristic width
$\Delta\omega\sim T^{-1}$, so it is approximately
monochromatic when $\omega_0T\gg1$.

Expanding the oscillating factor,
\begin{equation}
e^{i\sigma\omega_0\tau}
=
\sum_{k=0}^{\infty}
\frac{(i\sigma\omega_0)^k}{k!}\tau^k,
\end{equation}
we obtain a generalization of
Eqs.~\eqref{radiation-Jpp-result} and
\eqref{radiation-Jpm-result}.
These expressions retain their form, with
\eqref{eq:Gpp-appell} and \eqref{eq:Gpm-appell}
replaced by \eqref{eq:Hpp-appell} and
\eqref{eq:Hpm-appell}, respectively.
Further details are given in
Appendix~\ref{app:temporal-kernels-appell}. The results have the same structure as before, but
the Appell $F_2$ functions are replaced by new functions
defined through infinite series of $F_2$ functions.
These functions are introduced in
Appendix~\ref{app:temporal-kernels-appell}. We write their definition in terms of $F_2$ functions here, referring the reader to the appendix for further details:
\begin{equation}
\Phi_A^{(\sigma)}
\left(B,C;D,E;u,v;\frac{\omega_0}{\sqrt \lambda}\right):=
\frac{1}{\Gamma(A)}
\sum_{k=0}^{\infty}
\frac{\Gamma(A+k/2)}{k!}
\left(\frac{i\sigma\omega_0}{\sqrt{\lambda}}\right)^k
F_2\left(
A+\frac{k}{2};B,C;D,E;u,v
\right).
\end{equation}
For the values of the parameters in our problem these series converge
for every real $\omega_0$,
as specified in Appendix \ref{app:temporal-kernels-appell}, and reduce to the corresponding
$F_2$ functions when $\omega_0=0$.
Thus, although the resulting expressions are lengthy,
they are well-defined for real $\omega_0$.

\section{Outlook: Geometric and Operational Perspectives}

We would like to conclude by offering two complementary
perspectives on our construction, one motivated by
representation theory and its applications to holography,
the other by the operational significance of the
asymptotic theory.

\paragraph{Geometric perspective.}

Throughout this work, we have encountered three theories,
namely the bulk theory and the two asymptotic theories,
with respective symmetry groups $G_{\rm bulk}$, $G_{\rm IN}$
and $G_{\rm OUT}$. In particular, the isometry group
$G_{\rm bulk}$ of the FLRW background is a common subgroup
of the Poincaré and Bargmann groups, $G_{\rm IN}$ and
$G_{\rm OUT}$, respectively.

In Weinberg's approach to QFT, the UIRs carried by
one-particle states and the local representations carried
by quantum fields are related through suitable intertwining
kernels entering the mode expansion of the fields
\cite{Weinberg:1995mt}. For scalar fields in Minkowski
spacetime, these kernels are simply plane waves.
In our cosmological setting, covariance under FLRW isometries
fixes only their spatial dependence, leaving their temporal
dependence to be determined by the bulk equation of motion
and suitable asymptotic conditions.

The IN prescription \eqref{IN conditions} matches the Cauchy
data of the bulk modes to those of massless Minkowski plane
waves at $\tau=0$, thereby recovering the intertwining kernels
associated with the massless scalar UIR of the Poincaré group.
Similarly, for $\alpha>1/3$, the adiabatic OUT prescription
\eqref{adiabatic-modes} asymptotically reproduces, upon
removal of the universal dressing factor $\mathcal D_\alpha(\tau)$,
those associated with the scalar UIR of the Bargmann group
with central charge $M$ and internal energy $c=0$.

The IN and OUT prescriptions thus asymptotically promote
the bulk intertwiners to those of the respective enlarged
symmetry groups. In this sense, our framework may be viewed
as an extension of Weinberg's construction
\cite{Weinberg:1995mt} in which the same relativistic bulk
field interpolates between two asymptotic theories with
different symmetry groups.

From the point of view of representation theory, our
construction also shares some similarities with holography.
In AdS/CFT, the isomorphism between the bulk isometry group
and the boundary conformal group allows one to interpret
the bulk-to-boundary map, defined through a suitable limit,
and the boundary-to-bulk map, defined through an integral
transform, as intertwining operators establishing a partial
equivalence relation between representations of the same
group \cite{Dobrev:1998md}.

In our setting, the bulk isometry group is a proper subgroup
of the asymptotic symmetry group. Nevertheless, the maps
introduced in Section~\ref{subsec:reduced fields} and further
developed in Appendix~\ref{sec:Asymptotic Symm Group}
establish a one-to-one correspondence between the bulk and
reduced positive- and negative-frequency solution spaces,
equivariant under the subgroup $G_{\rm bulk}$.
Our construction thus suggests an extension of Dobrev's
perspective to theories with different symmetry groups
in the bulk and the asymptotic description.
A related perspective is provided by Carrollian holography.
For massless fields in Minkowski spacetime, the papers
\cite{Donnay:2022aba, Donnay:2022wvx} discuss a limiting prescription that defines boundary
fields on null infinity $\mathscr I$, together with
an integral reconstruction of the free bulk fields.
This provides a counterpart in flat-space holography
to the limiting prescription and reconstruction
map \eqref{reconstruction map} employed in this work.

Despite these similarities, there are important
differences between our construction and these
holographic frameworks.
As discussed in Appendix~\ref{sec:negative-power-laws}, the adiabatic approximation underlying our construction does not become asymptotically exact in de Sitter
spacetime.
Moreover, unlike in (A)dS holography, our asymptotic
theory lives on a manifold of the same dimension
as the bulk.
In this respect, a closer analogy is provided by
massive Carrollian holography.
Asymptotic data for massive fields at timelike infinity
in Minkowski spacetime have been formulated using
a hyperbolic foliation in the study of asymptotic
symmetries
\cite{Campiglia:2015qka,Campiglia:2015lxa,Campiglia:2015kxa}.
In massive Carrollian holography, these fields admit
an asymptotic description in terms of Carrollian
fields on the extended boundary $\mathrm{Ti}$
\cite{Figueroa-OFarrill:2021sxz,Compere:2023qoa,
Have:2024dff,Borthwick:2024skd}.
This extended boundary has the same dimension
as the bulk.
Both constructions involve the factorisation of
a universal oscillatory dressing and admit an integral
reconstruction of relativistic bulk fields from their
non-Lorentzian asymptotic counterparts.
The geometric approach to timelike infinity developed in
\cite{Borthwick:2024skd,Borthwick:2026erk} suggests a deeper
connection between our framework and projective geometry,
which deserves further investigation.

\paragraph{Operational perspective.}

An equally interesting question concerns the physical
significance of the asymptotic theory developed in
this work.
The relation between adiabatic notions of particles
and measurement in expanding spacetimes has long
been discussed in the literature \cite{Parker:2012at}.

Consider a mode of the form $f(x)=A(x)e^{-iS(x)}$.
Along the trajectory $x^\mu(s)$ of a classical observer with proper
time $s$, the instantaneous frequency associated with its
phase is
\begin{equation}
    \Omega_{\rm obs}(s)
    =\frac{dS(x(s))}{ds}.
\end{equation}
Assuming a slowly varying amplitude and
$\Omega_{\rm obs}>0$, a simple criterion for resolving
this frequency is the existence of a sampling interval
sufficiently long to encompass several oscillations,
yet sufficiently short for the frequency to remain
approximately constant,
\begin{equation}
    \frac{1}{\Omega_{\rm obs}}
    \ll \Delta s \ll
    \frac{\Omega_{\rm obs}}{|\dot\Omega_{\rm obs}|},
\end{equation}
where the dot denotes differentiation with respect
to proper time. The existence of such a window naturally
motivates an adiabaticity condition
\begin{equation}
    \frac{|\dot\Omega_{\rm obs}|}{\Omega_{\rm obs}^2}
    \ll 1.
\end{equation}

For a comoving observer in the FLRW backgrounds considered
in this work, proper time coincides with cosmic time $t$.
The physical frequency associated with a JWKB mode is
therefore
\begin{equation}
    \Omega_p(t)
    =\frac{\omega_p(\tau)}{a(\tau)}
    =\sqrt{M^2+\frac{p^2}{a^2(t)}}.
\end{equation}
The adiabaticity parameters associated with physical
and conformal frequencies are related through
\begin{equation}
    \frac{\omega_p'}{\omega_p^2}
    =
    \frac{H}{\Omega_p}
    +\frac{\dot\Omega_p}{\Omega_p^2},
    \qquad H=\frac{\dot a}{a},
\end{equation}
where primes and dots now denote conformal- and
cosmic-time derivatives, respectively.
For $\alpha>0$, both adiabaticity parameters vanish at
late times, although they need not do so in more general
cosmological backgrounds.

Furthermore, the phase accumulated along the observer's
trajectory admits the late-time expansion
\begin{equation}
    \int^t dt'\,\Omega_p(t')
    =
    Mt+e_pu(t)
    -\frac{p^4}{8M^3}\int^t\frac{dt'}{a^4(t')}
    +\cdots,
    \qquad
    u(t)=\int^t\frac{dt'}{a^2(t')}.
\end{equation}
Upon separating the universal rest-mass (dressing) contribution,
the reduced time $u$ therefore parametrizes the leading
kinetic contribution to the phase accumulated by a
comoving observer.

From this perspective, it is instructive to distinguish
the local resolution of an instantaneous frequency from
the validity of a non-relativistic description of the
phase accumulated over arbitrarily long times.
While the former is asymptotically allowed by the
adiabaticity condition for any $\alpha>0$, the latter
requires $\alpha>1/3$, so that the relativistic corrections
to the phase approach constants that can be absorbed
into the definition of the modes.

This reasoning provides a physical motivation for the
OUT prescription and its relation to the emergent
non-relativistic description. Indeed, after subtracting
the rest-mass contribution, the leading term in the
comoving frequency is the non-relativistic kinetic
energy at physical momentum $p/a$,
\begin{equation}
    \Omega_p-M \simeq \frac{p^2}{2Ma^2}
    =\frac{e_p}{a^2},
    \qquad
    (\Omega_p-M)\,dt \simeq e_p\,du,\qquad\text{since}\quad \frac{du}{dt}=\frac{1}{a^2(t)}.
\end{equation}
It remains to determine whether a physical detector
can access the corresponding asymptotic degrees of
freedom and measure the data $(N_p, K_p)$. The preceding discussion provides a motivation for this
possibility, but does not establish it.
This raises the question of whether the reduced theory,
beyond providing a reconstruction of bulk correlators,
also admits an operational interpretation as a description
of the physics accessible to an observer in the asymptotic
regime.

In particular, under which conditions can a local
observer access the occupation numbers $N_p$ and the
anomalous correlators $K_p$? Can such an observer
distinguish a cosmologically produced squeezed state ($K_p\neq 0$) from an incoherent ensemble of particles with the same occupation numbers?
Establishing such a connection would
clarify the extent to which the reduced theory describes
physically accessible asymptotic observables.

\appendix
\section{The Asymptotic Symmetry Group}
\label{sec:Asymptotic Symm Group}
In Sec.~\ref{sec:IN-IN}, we showed that the bulk
evolution for $\tau>0$ provides, through an asymptotic
correspondence, data on a (possibly asymptotic)
Cauchy surface of a non-relativistic theory.
Although this reduced theory emerges in the limit
$\tau\to+\infty$, its formulation is not restricted
to the hypersurface on which the bulk data are encoded.
Indeed, the Schr\"odinger equation defines a well-posed
Cauchy problem for the reduced fields $\Psi$, allowing
these data to be evolved to arbitrary $u\in\mathbb R$.
From the perspective of the reduced theory, the
asymptotic correspondence with the bulk thus singles
out a preferred hypersurface on which the physical
information inherited from the cosmological evolution
is encoded. In this section, we further develop the dictionary
between the two theories and provide a more detailed
characterization of the asymptotic framework as a
self-consistent, autonomous quantum field theory.
We establish a correspondence between bulk operators
and their asymptotic counterparts and use it to derive
the Schr\"odinger equation directly from the bulk
equation of motion. We then discuss the symmetry
group of the reduced theory. This latter thus emerges
as an autonomous dynamical system endowed with its own
fields, operators and symmetries.

\subsection{Reduced operators and the Schr\"odinger equation}

Introduce 
\begin{equation}
 E_\alpha
:=
-\frac{1}{2M}
\left[
\partial_\tau^2+M^2a^2(\tau)
\right], \qquad
a(\tau)=(k_\star\tau)^\alpha,
\label{bulk-spectral-operator}
\end{equation}
so that we can rewrite the Klein--Gordon operator as
\begin{equation}
{\mathcal K}_\alpha=-2M E_\alpha-\nabla^2.
\end{equation}
Its kernel is the vector space of the solutions of the equation of motion:
\begin{equation}
{\mathcal{K}}_\alpha\varphi
:=
\left[
\partial_\tau^2-\nabla^2
+M^2a^2(\tau)
\right]\varphi
=0,
\qquad
a(\tau)=(k_\star\tau)^\alpha.
\label{bulk-KG-equation}
\end{equation}
Once the positive- and negative-frequency modes have been selected by
the future asymptotic conditions, the solution space
decomposes as
\begin{equation}
    {\ker \,{\mathcal{K}}_\alpha}=\mathcal S_\alpha^+\oplus\mathcal S_\alpha^-,
\end{equation}
where
\begin{equation}
    \mathcal S_\alpha^\pm={{\rm Span}}\{f_p^\pm(\tau)\,\E^{\pm i\vec p\cdot \vec x}\}
\end{equation}
is the vector space spanned by positive/negative-frequency outgoing modes. For $\alpha>1/3$, the action of the map \eqref{bta} on the asymptotic
positive/negative-frequency basis is given by
\begin{equation}
\mathcal B_{\mathrm{asym}}:
\left[
f_p^\pm(\tau)\E^{\pm i\vec p\cdot\vec x}
\right]
\mapsto
\Psi_{\vec p}^\pm(u(\tau),\vec x),\qquad  \Psi_{\vec p}^\pm(u,\vec x)
    := \E^{\mp ie_pu\pm i\vec p\cdot\vec x}
\end{equation}
and extends linearly to $\mathcal S_\alpha^\pm$. Then, define
\begin{equation}
    \mathcal S_{\, \rm red}^\pm={{\rm Span}}\{\ \Psi_{\vec p}^\pm(u,\vec x)\}
\end{equation}
We say that a bulk operator $\mathcal O$ is \textit{asymptotically
reducible} in the positive-frequency sector if there exists an operator
\begin{equation}
    \operatorname{Red}(\mathcal O):
    \mathcal S_{\mathrm{red}}^+
    \longrightarrow
    \mathcal S_{\mathrm{red}}^+
\end{equation}
such that the following diagram commutes, with all compositions
well defined:
\[
\begin{tikzcd}[column sep=large, row sep=large]
    \mathcal S_\alpha^+
        \arrow[r, "\mathcal O"]
        \arrow[d, "\mathcal B_{\mathrm{asym}}"']
    & \mathcal S_\alpha^+
        \arrow[d, "\mathcal B_{\mathrm{asym}}"]
    \\
    \mathcal S_{\mathrm{red}}^+
        \arrow[r, dashed, "\operatorname{Red}(\mathcal O)"']
    & \mathcal S_{\mathrm{red}}^+
\end{tikzcd}
\]
Equivalently,
\begin{equation}
    \operatorname{Red}(\mathcal O)\circ\mathcal B_{\mathrm{asym}}
    =
    \mathcal B_{\mathrm{asym}}\circ\mathcal O .
    \label{formal def red op}
\end{equation}

On the positive-frequency solution spaces, the reconstruction map
$\mathcal A_{\mathrm{bulk}}$ and the asymptotic map
$\mathcal B_{\mathrm{asym}}$ satisfy
\begin{equation}
    \mathcal A_{\mathrm{bulk}}\circ\mathcal B_{\mathrm{asym}}
    = \operatorname{id}_{\mathcal S_\alpha^+},
    \qquad
    \mathcal B_{\mathrm{asym}}\circ\mathcal A_{\mathrm{bulk}}
    = \operatorname{id}_{\mathcal S_{\mathrm{red}}^+}.
\end{equation}
The same identities hold separately in the negative-frequency sector.
Composing \eqref{formal def red op} on the right with
$\mathcal A_{\mathrm{bulk}}$ gives
\begin{equation}
    \operatorname{Red}(\mathcal O)
    =
    \mathcal B_{\mathrm{asym}}\circ\mathcal O
    \circ\mathcal A_{\mathrm{bulk}} .
    \label{eq:exact-operator-reduction}
\end{equation}
Applying this relation to a reduced solution $\Psi^+$ and using the
asymptotic prescription for $\mathcal B_{\mathrm{asym}}$, we obtain
\begin{equation}
    \lim_{\tau\to+\infty}
    \left[
        D_\alpha^{-1}\mathcal O
        \bigl(\mathcal A_{\mathrm{bulk}}\Psi^+\bigr)
        -
        \operatorname{Red}(\mathcal O)\Psi^+
    \right]
    =0 .
    \label{eq:exact-dressed-operator-limit}
\end{equation}
Here and below, reduced fields appearing in bulk expressions are
evaluated at $u=u(\tau)$, and the limits are understood mode by mode.

At finite $\tau$, define $R_\Psi$ by
\begin{equation}
    \mathcal A_{\mathrm{bulk}}\Psi^+
    = D_\alpha\Psi^+ + R_\Psi .
\end{equation}
The identity
$\mathcal B_{\mathrm{asym}}\circ\mathcal A_{\mathrm{bulk}}
=\operatorname{id}_{\mathcal S_{\mathrm{red}}^+}$
then implies that $D_\alpha^{-1}R_\Psi\to 0$ as $\tau\to+\infty$.
Plugging this decomposition into
\eqref{eq:exact-dressed-operator-limit}, we find
\begin{equation}
    \lim_{\tau\to+\infty}
    \left[
        D_\alpha^{-1}\mathcal O(D_\alpha\Psi^+)
        - \operatorname{Red}(\mathcal O)\Psi^+
        + D_\alpha^{-1}\mathcal O R_\Psi
    \right]
    =0 ,
    \label{eq:dressed-operator-limit-with-remainder}
\end{equation}
provided that $\mathcal O$ is also defined on the \textit{bulk field} $\bar\varphi(\tau, \vec x)=(D_\alpha \Psi)(\tau, \vec x)$. If, in addition,
$D_\alpha^{-1}\mathcal O R_\Psi\to 0$ as $\tau\to+\infty$,
the reduced operator can be extracted as follows:
\begin{equation}
    \lim_{\tau\to+\infty}
    \left[
        D_\alpha^{-1}\mathcal O D_\alpha
        - \operatorname{Red}(\mathcal O)
    \right]\Psi^+
    =0 .
    \label{eq:leading-dressed-operator-limit}
\end{equation}
This allows us to state the following:
\begin{proposition}[Asymptotic reduction in the positive-frequency sector]
\label{prop:asymptotic-reduction}
Let $\mathcal O$ be a linear bulk operator whose restriction to
$\mathcal S_\alpha^+$ is an endomorphism. Then $\mathcal O$ is asymptotically reducible. If we also assume that the action of $\mathcal O$ is well defined on $\bar\varphi(\tau,\vec x)=D_\alpha(\tau)\Psi^+(u(\tau),\vec x)$ for all $\tau>\tau_0$, for some $\tau_0>0$, then its asymptotic
reduction $\operatorname{Red}(\mathcal O)$ satisfies
\begin{equation}
    \lim_{\tau\to+\infty}
    \left[
        D_\alpha^{-1}\mathcal O D_\alpha
        - \operatorname{Red}(\mathcal O)
    \right]\Psi^+
    = 0
\end{equation}
if and only if
\begin{equation}
    \lim_{\tau\to+\infty}
    D_\alpha^{-1}\mathcal O R_\Psi=0.
\end{equation}
\end{proposition}
The temporal operator $E_\alpha$ provides an example of such
asymptotically reducible operator. The positive-frequency outgoing temporal modes
satisfy
\begin{equation}
     E_\alpha f_p^+(\tau)
    = e_p f_p^+(\tau),
    \qquad
    e_p=\frac{|\vec p|^2}{2M}.
    \label{temporal eigenvalue problem}
\end{equation}
Since $ E_\alpha$ acts only on the temporal factor and is
diagonal on these modes,  it preserves $\mathcal S_\alpha^+$. Consider single positive-frequency reduced modes
\begin{equation}
    \Psi_{\vec p}^+(u,\vec x)
    := \E^{-ie_pu+i\vec p\cdot\vec x}. 
\end{equation}
Using \eqref{eq:exact-operator-reduction}, we immediately find
\begin{align}
    \operatorname{Red}( E_\alpha)\Psi_{\vec p}^+
    &=
    \mathcal B_{\mathrm{asym}} E_\alpha
    \mathcal A_{\mathrm{bulk}}\Psi_{\vec p}^+=
    \mathcal B_{\mathrm{asym}} E_\alpha
    \left[f_p^+(\tau)\E^{i\vec p\cdot\vec x}\right]
    \notag\\
    &=
    \mathcal B_{\mathrm{asym}}
    \left[e_p f_p^+(\tau)\E^{i\vec p\cdot\vec x}\right]= e_p\Psi_{\vec p}^+
     = i\partial_u\Psi_{\vec p}^+ .
\end{align}
Therefore, the reduced operator associated with $E_\alpha$ in the asymptotic non-relativistic theory is precisely the Hamiltonian operator $H_u=i\partial_u$. 

As a check for the Proposition A.1 given above, for $\alpha>1/3$, write
\begin{equation}
    f_p^+(\tau)
    = \mathcal D_\alpha(\tau)\E^{-ie_pu(\tau)} + R_p(\tau),
    \qquad
    \lim_{\tau\to+\infty}\mathcal D_\alpha^{-1}(\tau)R_p(\tau)=0 ,
\end{equation}
Using \eqref{temporal eigenvalue problem}, we obtain
\begin{equation}
    \mathcal D_\alpha^{-1} E_\alpha R_p
    =
    e_p\,\mathcal D_\alpha^{-1}R_p
    -
    \left(
        \mathcal D_\alpha^{-1} E_\alpha\mathcal D_\alpha-e_p
    \right)\E^{-ie_pu(\tau)} .
    \label{eq:dressed-energy-remainder}
\end{equation}
We already demonstrated that the first term on the RHS tends to zero. To evaluate the second term, we compute the dressed operator
explicitly:
\begin{equation}
    \mathcal D_\alpha^{-1} E_\alpha\mathcal D_\alpha
    =
    i a(\tau)\partial_\tau
    -\frac{1}{2M}\partial_\tau^2
    +\frac{\alpha}{2M\tau}\partial_\tau
    -\frac{\alpha(\alpha+2)}{8M\tau^2}.
    \label{exact-dressed-operator}
\end{equation}
Using $u'(\tau)=a^{-1}(\tau)$, its action on a single reduced temporal
mode is
\begin{equation}
    \left(
        \mathcal D_\alpha^{-1} E_\alpha\mathcal D_\alpha
    \right)\E^{-ie_pu(\tau)}
    =
    \left[
        e_p
        +\frac{e_p^2}{2Ma^2(\tau)}
        -\frac{i\alpha e_p}{M\tau a(\tau)}
        -\frac{\alpha(\alpha+2)}{8M\tau^2}
    \right]\E^{-ie_pu(\tau)} .
\end{equation}
The three correction terms vanish at fixed $\vec p$ as
$\tau\to+\infty$. Equation~\eqref{eq:dressed-energy-remainder}
therefore gives
\begin{equation}
    \lim_{\tau\to+\infty}
    \mathcal D_\alpha^{-1} E_\alpha R_p=0 .
\end{equation}
The prescription to extract the associated reduced operators becomes
\begin{equation}
    \lim_{\tau\to+\infty}
    \left[
        \left(
            \mathcal D_\alpha^{-1} E_\alpha
            \mathcal D_\alpha
        \right)\E^{-ie_pu(\tau)}
        -
        \left. H_u\,\E^{-ie_pu}
        \right|_{u=u(\tau)}
    \right]
    =0 .
    \label{dressed-to-reduced}
\end{equation}
Define the \textit{dressed} operator associate with a bulk operator $\mathcal{O}$ as follows:
\begin{equation}
    \mathcal{O}_{\rm dress}:=\mathcal{D}_\alpha^{-1} \mathcal{O} \mathcal{D}_\alpha.   
\end{equation}
Hence, we can equivalently state that
\begin{equation}
    E_{\alpha,{\rm dress}}\underset{\tau\to\infty}{\to}{\rm Red}(E_\alpha)=H_u.
\end{equation}
The negative-frequency sector follows by complex conjugation,
with $\mathcal D_\alpha$ replaced by $\mathcal D_\alpha^*$ and
$i\partial_u$ by $-i\partial_u$.

The same procedure can be applied to the Klein--Gordon operator
\eqref{bulk-KG-equation}. Since the bulk Klein--Gordon operator annihilates on-shell fields, we consider product functions $f_p(\tau)\chi(\vec x)$ without imposing the spatial eigenvalue equation $-\nabla^2\chi=p^2\chi$. The late-time limit of the dressed operator then yields
\begin{equation}
\mathcal K_{\alpha,\,\rm dress}:=-2M \widehat{E}_{\alpha,\,\rm dress}-\nabla^2\underset{\tau\to\infty}{\to} \mathcal K_{\,\rm red}=-2Mi\partial_{u}-\nabla^2\equiv{\mathrm{Sch}},
\end{equation}
where ${\mathrm{Sch}}$ is the Schr\"odinger operator. We identify $\mathcal{S}^\pm_{\rm red}$ with
\begin{equation}
     {\ker}\, {\mathrm{Sch}}=\mathcal{S}^+_{\rm red},\qquad{\ker}\, {\mathrm{Sch}}^*=\mathcal{S}^-_{\rm red},
\end{equation}
where ${\mathrm{Sch}}^*$ is the complex conjugate of ${\mathrm{Sch}}$. 

We have constructed a correspondence between bulk and {reduced operators}. Formally, this correspondence is characterized by the intertwining relation \eqref{formal def red op}. Operationally, reduced operators can be extracted from the asymptotic action of dressed bulk operators on the space of positive/negative-frequency solutions when the subleading terms remain negligible under the dressed action, as illustrated by Eq.~\eqref{dressed-to-reduced}. The construction might be extended to operators that mix the two frequency sectors by taking the direct sum of the reconstruction and asymptotic maps. In particular, $ E_\alpha$ and $\mathcal K_\alpha$ reduce,
respectively, to the nonrelativistic Hamiltonian and the Schr\"odinger operator in the asymptotic theory.

\subsection{Asymptotic kinematics and Bargmann symmetry}
In this subsection we study the asymptotic symmetry group, which turns out to be the Bargmann group. The Bargmann boosts provide an example of reduced operators which do not admit any local correspondent in the bulk. The bulk equation of
motion asymptotically becomes
\begin{equation}
\left(-\nabla^2-2M{H}_u\right)
\Psi(u, \vec x)
=
0.
\label{asymptotic eoms}
\end{equation}
Introducing the spatial momentum operators
\begin{equation}
P_i:=-i\partial_i,
\qquad
P^2:=-\nabla^2,
\end{equation}
we recognize in \eqref{asymptotic eoms} the action of the quadratic Casimir operator of the Bargmann group:
\begin{equation}
\mathcal C_2^{\mathrm{Barg}}
=
P^2-2M{H}_{u},
\label{Bargmann-Casimir}
\end{equation}
The abelian subgroup $A$ of the Bargmann group is generated by $\left\{ \vec P, H_{u}\right\}$. The outgoing reduced modes diagonalize all these generators,
\begin{align}
    P_i\,\E^{i\vec p\cdot\vec x}&=p_i\,\E^{i\vec p\cdot\vec x},\\
    H_{u}\,\E^{-ie\,u}&= e\,\E^{-ie\,u},
\end{align}
where here $e$ is a free spectral label. Acting with the Bargmann quadratic Casimir on a single positive-frequency mode function then yields the Bargmann on-shell equation
\begin{equation}
|\vec p|^2-2Me=0,
\label{parabolic-on-shell}
\end{equation}
corresponding to the eigenvalue $c=0$ of $\mathcal C_2^{\mathrm{Barg}}$. 

More generally, consider the family of parabolic shells
\begin{equation}
\mathcal O_{c}
:=
\left\{
\widetilde p=(e,\vec p)\,:\,
|\vec p|^2-2Me=c
\right\},
\qquad c\in\mathbb R.
\label{parabolic-orbits}
\end{equation}
For any $c\in\mathbb R$, to each point $\widetilde p\in\mathcal{O}_c$ corresponds an improper state
\begin{equation}
    |c, e_p, \vec p\rangle,\quad e_p=\frac{|\vec p|^2-c}{2M}.
\end{equation} 
The set of such improper states forms a $\delta$-orthogonal basis, 
\begin{equation}
    \langle c, e_{p'}, \vec p'|c, e_p, \vec p\rangle=(2\pi)^d\delta^{(d)}(\vec p -\vec p'),
\end{equation}
for the scalar one-particle
Hilbert space $\mathcal H^{(1)}_c\simeq L^2\left(\mathbb R^d,\frac{d^dp}{(2\pi)^d}\right)$ carrying the unitary irreducible representation of the Bargmann group associated to the eigenvalue $c$ of $\mathcal C_2^{\mathrm{Barg}}$. The generic element $|\psi\rangle\in\mathcal{H}_c$ is then given by
\begin{equation}
    |\psi\rangle=\int_{\mathbb R^d} \frac{d^dp}{(2\pi)^d}  \,\psi_c(\vec p)\, |e_p, \vec p\rangle,  \qquad \langle \psi|\psi\rangle<+\infty,
\end{equation}
where the inner product between proper states is defined as follows:
\begin{equation}
    \langle \psi|\psi'\rangle=\int_{\mathbb R^d}\frac{d^dp}{(2\pi)^d} \,\psi^\dagger_c(\vec p)\,\psi_c'(\vec p).
\end{equation}
The shells $\mathcal{O}_c$
are then momentum-space orbits associated with the massive scalar
representations of the Bargmann group. The asymptotic theory is therefore supported on the shell corresponding to $c=0$.

We briefly show how to define the action of Bargmann boosts on elements of $\mathcal{H}_c$. 
Pick the representative
\begin{equation}
    \widetilde{p}_0=(e_0, \vec 0) \in \mathcal{O}_c,\qquad e_0=-\frac{c}{2M}.
\end{equation}
The group SO$(d)$ is the little group or the stabilizer of the reference momentum $\widetilde{p}_0$. The Bargmann boosts $B(\vec v):=\exp\{i\vec v\cdot \vec G\}$, with $\vec v\in\mathbb{R}^d$ and $G_i$ boost generators, are defined as the set of transformations which are not in the little group of $\widetilde{p}_0$ and such that, for any other $\widetilde p\in\mathcal{O}_c$, there exists $\vec v\in\mathbb R^d$ such that
\begin{equation}
    B(\vec v)|c, e_0, \vec 0\rangle:=\E^{i\vec v\cdot \vec G}|c, e_0, \vec 0\rangle=|c, e_{p(\vec v)}, \widetilde{p}\,(\vec v)\rangle.
\end{equation}
 Therefore, rotations leave $\widetilde p_0$ fixed, while the boosts move it along the orbit. In this sense, the $G_i$ are naturally identified as the non-relativistic analogue of \textit{Poincar\'e-boost generators}.
We therefore look for first-order differential operators of the form
\begin{equation}
G_i=ia(e,\vec p)\,\partial_{p_i}
+
ib(e,\vec p)\,p_i\,\partial_e.
\end{equation}
Since a Bargmann orbit $\mathcal{O}_c$ is implicitly defined by the constraint
\begin{equation}
F(c,e,\vec p)=|\vec p|^2-2Me-c=0,
\end{equation}
then, an infinitesimal generator
\begin{equation}
X=i(X_e\partial_e+X_i\partial_{p_i})
\end{equation}
preserves the orbit if and only if
\begin{equation}
X[F]=0
\quad
\text{on}\quad \mathcal O_c.
\end{equation} The tangency condition therefore gives
\begin{equation}
G_i[F]=2ia\,p_i-2iMb\,p_i=2i(a-Mb)p_i\implies a-Mb=0
\end{equation}
Choosing the canonical representative $a=M$ and $b=1$, one finds
\begin{equation}
G_i=iM\partial_{p_i}+ip_i\partial_e.
\label{spectral-Bargmann-boost}
\end{equation}
Together with the multiplicative action
\begin{equation}
H_u=e,
\qquad
P_i=p_i,
\end{equation}
and the rotational generators $J_{ij}$ of SO$(d)$, 
\begin{equation}
J_{ij}\equiv L_{ij}=-i\left(p_i\partial_{p_j}-p_j\partial_{p_i}\right).
\end{equation}
the operators
$\{J_{ij},P_i,H,G_i,M\}$ close the Bargmann algebra.
The non-vanishing commutators are
\begin{align}
 [J_{ij},J_{kl}]
 &=i\bigl(
 \delta_{ik}J_{jl}-\delta_{il}J_{jk}
 -\delta_{jk}J_{il}+\delta_{jl}J_{ik}
 \bigr),\\
 [J_{ij},P_k]
 &=i(\delta_{ik}P_j-\delta_{jk}P_i),\\
 [J_{ij},G_k]
 &=i(\delta_{ik}G_j-\delta_{jk}G_i),\\
 [G_i,H]&=iP_i,\\
[G_i,P_j]&=iM\delta_{ij}.
\end{align}
In particular, $M$ commutes with all generators. The commutator 
\begin{equation}
[G_i,P_j]=iM\delta_{ij},
\label{central extension}
\end{equation}
shows that the Bargmann algebra is a \textit{central extension} of the Galileo algebra. Indeed, setting the \textit{central charge} $M=0$, we recover the algebra of the Galileo group. In the asymptotic theory, i.e. in position space $(u,\vec x)$, the same
boosts are represented as
\begin{equation}
G_i=Mx_i-uP_i,
\label{position-Bargmann-boost}
\end{equation}
which preserves the Schr\"odinger equation and realizes the central
extension \eqref{central extension}.

However, the Bargmann boosts do not admit a local representation in the FLRW bulk, i.e. in position space $(\tau, \vec x)$.
Instead, the generators of the spatial isometries of the FLRW metric are manifestly represented in the bulk through
\begin{equation}
P_i=-i\partial_i,
\qquad
J_{ij}=-i\left(x_i\partial_j-x_j\partial_i+\Sigma_{ij}\right).
\end{equation}
We thus identify the Bargmann group as the
symmetry group of the reduced theory for any $\alpha>1/3$. In conclusion, in the setting explored in this paper, the one-particle Hilbert space of the asymptotic states carries a UIR of the Bargmann group. Once fixed the scalar UIR of the little group SO$(d)$, the corresponding Bargmann UIR is determined by the eigenvalue $c=0$ of $\mathcal C_2^{\mathrm{Barg}}$ and the central charge $M$.  
\subsection{Conformal extension: the Schr\"odinger group}
\label{sec:schrodinger-symmetry}

The Bargmann group characterizes the kinematics of the reduced
one-particle sector. The free reduced dynamics possesses a larger symmetry, which becomes manifest at the level of the
action. Consider the action
\begin{equation}
S_{\mathrm{red}}
=
\int du\,d^d x\,
\left[
\frac{i}{2}
\left(
\Psi^\dagger\partial_u\Psi
-
(\partial_u\Psi^\dagger)\Psi
\right)
-
\frac{1}{2M}
\partial_i\Psi^\dagger\partial_i\Psi
\right].
\label{reduced-free-action}
\end{equation}
This action describes the scalar representation associated
with the Bargmann orbit $\mathcal O_{c=0}$.

In addition to Bargmann transformations, the action
\eqref{reduced-free-action} is invariant under
anisotropic dilatations,
\begin{equation}
u'=\lambda^2u,
\qquad
\vec x'=\lambda\vec x,
\qquad
\Psi'(u',\vec x')
=
\lambda^{-d/2}\Psi(u,\vec x),
\qquad \lambda>0.
\label{schrodinger-dilatations}
\end{equation}
The reduced field thus has scaling dimension
$\Delta_\Psi=d/2$.
The action is also invariant under expansions,
or non-relativistic special conformal transformations,
\begin{align}
u'&=\frac{u}{1+\kappa u},
\qquad
\vec x'=\frac{\vec x}{1+\kappa u},
\nonumber\\
\Psi'(u',\vec x')
&=
(1+\kappa u)^{d/2}
\exp\left[
-\frac{iM\kappa|\vec x|^2}{2(1+\kappa u)}
\right]
\Psi(u,\vec x).
\label{schrodinger-expansions}
\end{align}
Here $\kappa$ is a real parameter with dimensions
of inverse time. These transformations are understood
on coordinate patches where $1+\kappa u>0$.

With the conventions adopted above, the corresponding
differential generators may be chosen as
\begin{align}
D
&=
-i\left(
2u\partial_u+x^i\partial_i+\frac d2
\right),
\\
C
&=
i\left(
u^2\partial_u+ux^i\partial_i+\frac d2u
\right)
+\frac M2|\vec x|^2.
\label{schrodinger-conformal-generators}
\end{align}
Together with $H_u$, they generate an
$\mathfrak{sl}(2,\mathbb R)$ algebra,
\begin{equation}
[D,H_u]=2iH_u,
\qquad
[D,C]=-2iC,
\qquad
[H_u,C]=-iD.
\end{equation}
Their commutators with the Bargmann generators include
\begin{equation}
[D,P_i]=iP_i,
\qquad
[D,G_i]=-iG_i,
\qquad
[C,P_i]=iG_i,
\qquad
[C,G_i]=0,
\end{equation}
while $M$ remains central. The enlarged algebra is the
centrally extended Schr\"odinger algebra. In this sense, the
Schr\"odinger group is the conformal extension of the Bargmann group.

The standard realization of Schr\"odinger symmetry
singles out the orbit $\mathcal O_{c=0}$. Indeed,
under a dilatation,
\begin{equation}
\vec p\longmapsto\lambda^{-1}\vec p,
\qquad
e\longmapsto\lambda^{-2}e,
\qquad
M\longmapsto M,
\end{equation}
and hence
\begin{equation}
|\vec p|^2-2Me
\longmapsto
\lambda^{-2}\left(|\vec p|^2-2Me\right).
\end{equation}
Dilatations therefore map $\mathcal O_c$ onto
$\mathcal O_{\lambda^{-2}c}$, leaving only
$\mathcal O_0$ invariant. 

For a generic orbit $\mathcal O_c$, the corresponding
field equation reads
\begin{equation}
i\partial_u\Psi_c
=
\left(
-\frac{\nabla^2}{2M}-\frac{c}{2M}
\right)\Psi_c.
\end{equation}
A nonzero $c$ introduces a constant internal energy
$e_{\mathrm{int}}=-c/(2M)$, which is not preserved by the standard dilatations and can be removed by
the time-dependent phase redefinition
\begin{equation}
\Psi_0(u,\vec x)
=
\E^{-icu/(2M)}\Psi_c(u,\vec x).
\end{equation}
Geometrically, $\Psi_c$ is a section of a Hermitian line
bundle associated to a principal $U(1)$ bundle over
$\mathbb R_u\times\mathbb R^d$. In a unitary trivialization,
the induced connection reads
\begin{equation}
\nabla={\rm d}-iA,\qquad
A=\frac{c}{2M}\,du,
\end{equation}
so that the equation of motion becomes
\begin{equation}
iD_u\Psi_c=-\frac{\nabla_{\vec x}^2}{2M}\Psi_c,
\qquad
D_u=\partial_u-i\frac{c}{2M}.
\end{equation}
Since $A=d\chi$, with $\chi=cu/(2M)$, the connection is
globally pure gauge. The change of trivialization
\begin{equation}
\Psi_0=e^{-i\chi}\Psi_c,
\qquad
A_0=A-d\chi=0,
\end{equation}
therefore removes the constant internal energy.
Hence, although a nonzero internal energy is not preserved
by standard dilatations, it can always be removed
by a gauge transformation, since the corresponding
$U(1)$ connection is globally pure gauge.
In the gauge $A=0$, the enhancement of Bargmann
symmetry to Schr\"odinger symmetry becomes manifest.

\section{Comparison with dS Holography}
\label{sec:negative-power-laws}

In this appendix we want to explore the connection of our framework with dS holography. The effective time $u$ emerges from the first momentum-dependent
term in the JWKB phase and governs the free Schr\"odinger evolution
of the reduced field. This construction applies for every
$\alpha>1/3$. As $\tau\to+\infty$, one has $u\to+\infty$ for
$1/3<\alpha\leq1$, whereas $u\to0^-$ for $\alpha>1$. In the latter
case, the bulk asymptotic limit corresponds to a finite Cauchy slice
of the reduced theory. Of course, upon specifying data on the Cauchy surface at $u=0$, one can always use the Schr\"odinger equation to evolve them to any other slice $u=u_0$. From this point of view there is no substantial difference in our model between the case $1/3<\alpha\leq1$ and $\alpha>1$. Nevertheless, the latter case is somewhat reminiscent
of de Sitter holography, corresponding to the case $\alpha=-1$, where the asymptotic theory lives on a codimension-1 boundary. This raises the question of whether the Cauchy surface $u=0$ can be treated as an asymptotic boundary, and there exists a connection between our framework and de Sitter holography.

For this comparison, we extend the analysis to $\alpha<0$. The
endpoint $\tau=0$ is now singular in the rescaled mode equation,
with the mass term dominating there. We therefore have two asymptotic endpoints, corresponding to $\tau\to +\infty$ and $\tau\to 0$. We examine the
adiabaticity parameter \eqref{adiabaticity-parameter} near both the endpoints. As $\tau\to+\infty$, it
vanishes for every $\alpha<0$, and the JWKB approximation
applies. For $\alpha<-1/2$, in particular, the modes can be matched to ordinary
massless plane waves. For $\tau\to0^+$, the adiabaticity parameter
vanishes only for $\alpha<-1$. In this range, the analysis parallels that for $\alpha>1/3$: we can use zeroth-order adiabatic modes as $\tau\to0^+$
and ordinary massless modes as $\tau\to+\infty$.

The marginal case $\alpha=-1$ describes de Sitter spacetime.
In the expanding Poincar\'e patch, $\tau\to0^+$ is the future
endpoint. There the adiabaticity parameter does not vanish, and
the JWKB approximation cannot be applied. The exact de Sitter modes nevertheless admit an expansion
in terms of a time variable $u$, similar to what happens
in our framework for $\alpha>1/3$, allowing us to
extract reduced fields $\Psi_{\rm dS}$ also in de Sitter.
However, in general, the evolution near $u=0$ does not
yield a standard Schr\"odinger QFT: the reduced fields
$\Psi_{\rm dS}$ do not satisfy canonical commutation
relations at finite $u\neq 0$, and their dynamics is governed
by a non-standard Schr\"odinger equation with a complex
mass parameter. In the last
subsection we show that free boundary correlators evaluated
in the Bunch--Davies vacuum can be recovered from the boundary limit of
corresponding reduced correlators.

Interestingly, within our framework, the future boundary
$\mathscr{I}^+$ of de Sitter spacetime emerges as the
regular surface $u=0$ of the asymptotic theory on which
the reduced fields recover their canonical equal-time
commutation relations. 

\subsection{Extension to negative power laws}
We consider $\alpha=-\beta<0$ and take $\tau>0$. The scale factor is
$a(\tau)=(k_\star\tau)^{-\beta}$. To describe an expanding universe,
we take $\eta=-\tau$ as the future-directed conformal time.
For fixed $p>0$, the rescaled modes obey
\begin{equation}
 f_p''+\omega_p^2 f_p=0,
 \qquad
 \omega_p^2=p^2+\mu^2\tau^{-2\beta},
 \qquad
 \mu=Mk_\star^{-\beta}.
 \label{temporal mode diff eq for negative alpha}
\end{equation}
The momentum term dominates at $\tau\to+\infty$, while the
mass term dominates at $\tau\to0^+$. At each endpoint, we first
examine the adiabaticity parameter and then, where it vanishes,
use the JWKB approximation to determine IN and OUT modes. In contrast to the case
$\alpha>0$, we refer to the asymptotic modes associated
with $\tau\to+\infty$ as IN modes and those associated
with $\tau\to0^+$ as OUT modes.

\paragraph{Incoming modes.}
At $\tau\to+\infty$, the adiabaticity parameter behaves as
\begin{equation}
 \frac{|\omega_p'|}{\omega_p^2}
 =\frac{\beta\mu^2\tau^{-2\beta-1}}
        {(p^2+\mu^2\tau^{-2\beta})^{3/2}}
 \sim\frac{\beta\mu^2}{p^3}\tau^{-2\beta-1}.
 \label{negative alpha in}
\end{equation}
It vanishes for every $\beta>0$, so the positive-frequency IN
mode can be again selected by 
\begin{equation}
 f_p^{\mathrm{in},+}(\tau)\sim
 \frac{e^{-iS_p(\tau)}}{\sqrt{2\omega_p(\tau)}},
 \qquad
 S_p(\tau)=-\int_{\tau_{\rm ref}}^{\tau}ds\,\omega_p(s).
 \label{in modes}
\end{equation}
The large-$\tau$ expansion of the action is
\begin{equation}
 S_p(\tau)
 =-p(\tau-\tau_{\rm ref})
 -\frac{\mu^2}{2p}\int_{\tau_{\rm ref}}^{\tau}ds\,s^{-2\beta}
 +\frac{\mu^4}{8p^3}\int_{\tau_{\rm ref}}^{\tau}ds\,s^{-4\beta}
 +\cdots.
 \label{eq:negative-power-out-action}
\end{equation}
For $\beta>1/2$, the JWKB phase takes the form
\begin{equation}
 S_p(\tau)=-p\tau+C_p(\tau_{\rm ref})
 +\frac{\mu^2}{2p(2\beta-1)}\tau^{1-2\beta}
 +O(\tau^{1-4\beta}),
\end{equation}
where $C_p$ is a constant that can be absorbed in the definition of the oscillators without changing the canonical commutation rules, as for the case $\alpha >1/3$.
Notice that for $\beta>1/2$ the $p$-dependence already enters in the leading term, preventing the possibility of factorizing out a dressing factor. To find an asymptotic dynamics, in this range we can just retain the leading term, which coincides with the massless plane-wave condition
$f_p^{\mathrm{in},+}\sim e^{ip\tau}/\sqrt{2p}$. The asymptotic dynamics therefore coincides with the massless Minkowski ones.

At $\beta=1/2$, the first correction produces a logarithm,
\begin{equation}
 S_p(\tau)=-p\tau-\frac{\mu^2}{2p}\log(\tau/\tau_{\rm ref})
 +C_p+o(1).
\end{equation}
At this value of $\beta$, the time-dependent term in the differential equation \eqref{temporal mode diff eq for negative alpha} takes the form of
the Coulomb potential, with conformal time playing the
role of the radial variable. The logarithmic term precludes matching
the IN mode to a massless plane wave for early times, and its inclusion in the IN modes establishes an analogy with Dollard's prescription for
Coulomb scattering \cite{Dollard:1964cok}.

For $0<\beta<1/2$, the first correction grows as a power of
$\tau$. As $\beta$ decreases, successive terms in
\eqref{eq:negative-power-out-action} accumulate divergent phases,
each becoming logarithmic in correspondence of the value $\beta=1/(2n)$, $n\in\mathbb N$. This parallels the regime $0<\alpha<1/3$ of the
expanding backgrounds, where JWKB approximation remains valid and progressively
more terms in the action must be retained.

\paragraph{Outgoing modes.}
At $\tau\to0^+$, the adiabaticity parameter instead behaves as
\begin{equation}
 \frac{|\omega_p'|}{\omega_p^2}
 =\frac{\beta}{\mu}\,\tau^{\beta-1}
  \left(1+\frac{p^2}{\mu^2}\tau^{2\beta}\right)^{-3/2}
 \sim\frac{\beta}{\mu}\,\tau^{\beta-1}.
\end{equation}
It vanishes for $\beta>1$, approaches $1/\mu$ for $\beta=1$,
and diverges for $0<\beta<1$. Hence, the JWKB approximation can be applied only for $\beta>1$,
in this limiting case. Expanding
$\omega_p=Ma+e_p/a+O(a^{-3})$, with $e_p=p^2/(2M)$, gives
\begin{equation}
 \begin{split}
 S_p(\tau)&=S_M(\tau)+e_pu(\tau)+O(\tau^{3\beta+1}),\\
 S_M(\tau)&=\frac{\mu}{\beta-1}\tau^{1-\beta},
 \qquad
 u(\tau)=-\int_0^\tau\frac{ds}{a(s)}
 =-\frac{k_\star^\beta}{\beta+1}\tau^{\beta+1},
 \end{split}
 \label{eq:negative-power-in-action}
\end{equation}
up to a constant.
The mass phase $S_M$ defines the dressing factor, strongly oscillating at late times. The non-relativistic kinetic phase tends to zero, in analogy to the case $\alpha >1$.
The positive-frequency OUT mode is selected by
\begin{equation}
 f_p^{\mathrm{out},+}(\tau)
 \sim \frac{e^{-iS_M(\tau)-ie_p u(\tau)}}{\sqrt{2Ma(\tau)}}
 =\frac{\tau^{\beta/2}}{\sqrt{2\mu}}
   \exp\!\left[-\frac{i\mu}{\beta-1}\tau^{1-\beta}-ie_p u(\tau)\right].
   \label{IN mode negative alpha}
\end{equation}

The expansion \eqref{eq:negative-power-in-action} has the same
structure as in the positive-frequency OUT sector of the
expanding backgrounds ($\alpha>0$).
The momentum-independent mass phase factorizes out of the spatial
Fourier transform as a dressing, leaving $e_pu$ as the first
momentum-dependent term in the JWKB approximation.
In both cases $du/d\eta=1/a>0$, where $\eta=\tau$ for $\alpha>0$
and $\eta=-\tau$ for $\alpha<0$.

\paragraph{The case $\beta=1$: de Sitter spacetime.}
For $\beta=1$, the scale factor is that of de Sitter space.
We consider the expanding Poincar\'e patch and write
$\tau=-\eta>0$, where $\eta$ is the conformal time increasing
towards the future. Then $a=(\mathcal{H}_\star^{\mathrm{dS}}\,\tau)^{-1}$, with $\mathcal{H}_\star^{\mathrm{dS}}=k_\star$,
and the future conformal boundary $\mathscr I^+$ lies at $\tau\to0^+$.
At this endpoint, the adiabaticity parameter tends to the
nonzero constant $\mathcal{H}_\star^{\mathrm{dS}}/M$. In fact, for $\beta=1$, the leading zeroth-order JWKB mode leaves a
residual term when substituted into \eqref{temporal mode diff eq for negative alpha}. This residual has the same power of
$\tau$ as the mass term, so the zeroth-order JWKB phase is
insufficient to define the OUT modes at fixed $M/\mathcal{H}_\star^{\mathrm{dS}}$.

Following the standard approach, we therefore use the exact solutions. For $M>\mathcal{H}_\star^{\mathrm{dS}}/2$, the mode
equation and its general solution at fixed $p>0$ are
\begin{equation}
 f_p(\tau)=\sqrt{\tau}\,
 \bigl[A_pJ_{i\nu}(p\tau)+B_pJ_{-i\nu}(p\tau)\bigr],
 \qquad
 \nu=\sqrt{\frac{M^2}{(\mathcal{H}_\star^{\mathrm{dS}})^2}-\frac14}.
\end{equation}
The two branches behave as
$\sqrt{\tau}(\mathcal{H}_\star^{\mathrm{dS}}\,\tau)^{\pm i\nu}$, up to constant factors, for $\tau\to 0$. 
The $(+i\nu)$-branch 
selects positive frequency at the future endpoint. We thus
set $B_p=0$ and choose $A_p$ real and positive.
Klein--Gordon normalization with respect to $\eta=-\tau$ gives
\begin{equation}
 f_p^{\mathrm{out},+}(\tau)
 =A_\nu\sqrt{\tau}\,J_{i\nu}(p\tau),
 \qquad
 A_p\equiv A_\nu=\sqrt{\frac{\pi}{2\sinh(\pi\nu)}}.
\end{equation}
The negative-frequency mode is its complex conjugate.

Consider the Bessel series:
\begin{equation}
 J_{i\nu}(p\tau)
 :=\sum_{n=0}^{\infty}
 \frac{(-1)^n}{n!\,\Gamma(n+i\nu+1)}
 \left(\frac{p\tau}{2}\right)^{2n+i\nu}=\frac{(p\tau/2)^{i\nu}}{\Gamma(1+i\nu)}
   \sum_{n=0}^{\infty}
   \frac{(-p^2\tau^2/4)^n}{n!\,(1+i\nu)_n}.
\end{equation}
The effective time defined by $du=d\eta/a(\eta)$,
with $u=0$ at $\mathcal I^+$, is precisely
$u=-\mathcal{H}_\star^{\mathrm{dS}}\tau^2/2$. Introducing the hypergeometric function
\begin{equation}
\qquad
 {}_0F_1(;1+i\nu; u\,\mathcal E_{p} )
 =\sum_{n=0}^{\infty}
\frac{(u\,\mathcal{E}_{p})^n}{n!\,(1+i\nu)_n},\qquad \mathcal{E}_{p}\equiv\frac{p^2}{2\mathcal{H}_\star^{\mathrm{dS}}},
\end{equation}
we can therefore write the exact OUT mode as
\begin{equation}
 f_p^{\mathrm{out},+}(\tau)
=
\underbrace{ \frac{A_\nu {\tau}^{\frac12+i\nu}}{\Gamma(1+i\nu)}
\left({\frac{\mathcal{H}_\star^{\mathrm{dS}}}{2}}\right)^{\frac{i\nu}{2}}
}_{\text{momentum-independent factor}}
\,\mathcal{E}_{p}^{i\nu/2}{}_0F_1\left(;1+i\nu;u\, \mathcal{E}_{p}\right),
 \label{eq:ds-out-reduced-mode}
\end{equation}
The phase $\mathcal{E}_{p}^{i\nu/2}$ can be
absorbed into a redefinition of the OUT oscillators,
\begin{equation}
 b_{\rm out}(\vec p)
\equiv
\left(\frac{\mathcal{E}_{p}}{\mathcal{H}_\star^{\mathrm{dS}}}\right)^{i\nu/2}
 a_{\rm out}(\vec p),
\end{equation}
which preserves their canonical commutation relations.
The full scalar field in the OUT basis can then be written as
\begin{equation}
\phi(\tau,\vec x)
=
a(\tau)^{-\frac{d-1}{2}}
\left[
\mathcal D_{\rm dS}(\tau)\Phi(u,\vec x)
+\mathrm{h.c.}
\right],
\end{equation}
where we have introduced the momentum-independent dressing factor
\begin{equation}
\mathcal D_{\rm dS}(\tau)
\equiv
\frac{A_\nu\sqrt{\tau}}{\Gamma(1+i\nu)}
\left(
\frac{\mathcal{H}_\star^{\mathrm{dS}}\tau}{\sqrt{2}}
\right)^{i\nu},
\label{dS dressing factor}
\end{equation}
and the field
\begin{equation}
\Phi(u,\vec x)
\equiv
\int\frac{d^d p}{(2\pi)^d}
 b_{\rm out}(\vec p)\,
{}_0F_1\left(;1+i\nu;u\,\mathcal{E}_{p}\right)
e^{i\vec p\cdot\vec x},
\label{eq:ds-reduced-field}
\end{equation}
which does not satisfy a Schr\"odinger-like equation. Indeed, the hypergeometric function ${}_0F_1$ satisfies the
differential equation
\begin{equation}
\left[
u\partial_u^2+(1+i\nu)\partial_u-\mathcal{E}_{p}
\right]
{}_0F_1\left(;1+i\nu;u\,\mathcal{E}_{p}\right)=0.
\label{0F1 diff eq}
\end{equation}
We recognize $\mathcal{E}_{p}$ as the eigenvalue of the
second-order differential operator in \eqref{0F1 diff eq}
associated with the eigenfunction
${}_0F_1\left(;1+i\nu;u\,\mathcal{E}_{p}\right)$. 
The dynamics of the reduced field is governed by the second-order differential equation
\begin{equation}
\left[
u\partial_u^2+(1+i\nu)\partial_u
+\frac{\nabla^2}{2\mathcal{H}_\star^{\mathrm{dS}}}
\right]\Phi=0.
\label{eq:ds-exact-reduced-dynamics}
\end{equation}
As we approach $\mathcal I^+$, the hypergeometric function
admits the expansion
\begin{equation}
{}_0F_1\left(;1+i\nu;u\,\mathcal E_{p}\right)
=
1+\frac{u\,\mathcal E_{p}}{1+i\nu}
+O(u^2).
\end{equation}
Introducing
\begin{equation} e_{\rm dS}\equiv\frac{\mathcal{E}_{p}}{\nu-i},
\end{equation}
we can therefore write
\begin{equation}
{}_0F_1\left(;1+i\nu;u\,\mathcal E_p\right)
-\E^{-iu\,e_{\rm dS}}
=O(u^2),
\qquad u\to0^-.
\label{hypergeometric and exp}
\end{equation}
In this limit, the reduced field becomes asymptotic to
\begin{equation}
\Phi(u,\vec x)
\underset{u\to0^-}{\sim}
\Psi_{\rm dS}(u, \vec x)=\int\frac{d^d\vec p}{(2\pi)^d}
 b_{\rm out}(\vec p)\,
\E^{i\vec p\cdot\vec x-iu\,e_{\rm dS}}.
\end{equation}
We refer to the asymptotic fields $\Psi_{\rm dS}$ as \textit{dS reduced fields}. They satisfy
\begin{equation}
i\partial_u\Psi_{\rm dS}
=
-\frac{1}{2\mathcal{H}_\star^{\mathrm{dS}}(\nu-i)}
\nabla^2\Psi_{\rm dS},
\label{eq:ds-effective-schrodinger}
\end{equation}
in analogy to what we found in the main body of the paper. However, this equation differs from the standard Schr\"odinger equation 
in that the coefficient of the Laplacian is complex. The equal-time commutation relations of the asymptotic field are
\begin{align}
\label{weird comm rule}
[\Psi_{\rm dS}(u,\vec x),\Psi_{\rm dS}^\dagger(u,\vec y)]
&=\left(
\frac{\mathcal{H}_\star^{\mathrm{dS}}(1+\nu^2)}
{-4\pi u}
\right)^{d/2}
\exp\!\left[
\frac{\mathcal{H}_\star^{\mathrm{dS}}(1+\nu^2)}
{4u}|\vec x-\vec y|^2
\right],
\\
[\Psi_{\rm dS}(u,\vec x),\Psi_{\rm dS}(u,\vec y)]
&=
[\Psi_{\rm dS}^\dagger(u,\vec x),
\Psi_{\rm dS}^\dagger(u,\vec y)]
=0.
\end{align}
Thus, the standard canonical commutation relations are recovered only in the limit $u\to0^-$. For $u< 0$, the spatial
Dirac delta is replaced by a time-dependent Gaussian,
which reduces to $\delta^{(d)}(\vec x-\vec y)$ in the
limit $u\to0^-$. From this perspective, the future boundary $\mathscr{I}^+$
is singled out as the surface where the canonical
commutation relations of the reduced fields are recovered.
However, at finite mass, the spatial kinetic operator
remains non-Hermitian, and the reduced time evolution
is therefore non-unitary.
Nevertheless, for $M/\mathcal{H}_\star^{\mathrm{dS}}\gg1$, the phase coefficient
approaches $p^2/(2M)$. Indeed,
\begin{equation}
 \nu=\sqrt{\frac{M^2}{(\mathcal{H}_\star^{\mathrm{dS}})^2}-\frac14}
 =\frac{M}{\mathcal{H}_\star^{\mathrm{dS}}}\left[1-\frac18\left(\frac{\mathcal{H}_\star^{\mathrm{dS}}}{M}\right)^2
 +O\!\left(\left(\frac{\mathcal{H}_\star^{\mathrm{dS}}}{M}\right)^4\right)\right].
\end{equation}
The mass-like coefficient in \eqref{eq:ds-effective-schrodinger}
therefore becomes
\begin{equation}
 \frac{1}{2\mathcal{H}_\star^{\mathrm{dS}}(\nu-i)}
 =\frac{1}{2M}\left[
 1+i\frac{\mathcal{H}_\star^{\mathrm{dS}}}{M}
 +O\!\left(\left(\frac{\mathcal{H}_\star^{\mathrm{dS}}}{M}\right)^2\right)
 \right].
\end{equation}
Thus, in the regime $M\gg \mathcal{H}_\star^{\mathrm{dS}}$, we recover at leading order $e_p=p^2/(2M)$, and \eqref{weird comm rule} reduces to the standard commutation rules \eqref{reduced-equal-time-CCR}. In the same limit, the adiabatic parameter vanishes, so we recover our formalism only in the large mass limit. 

\subsection{Reduced IN-IN correlators and connection with de Sitter holography}
\label{sec:dS-correlators}

We showed that asymptotic reduced fields $\Psi_{\rm dS}$ do not satisfy standard commutation relations and satisfy a Schr\"odinger equation with a complex mass coefficient. Canonical commutators are recovered only on the future boundary $\mathscr{I}^+$ at $u=0$. In particular, boundary correlators are recovered by taking the boundary limit of reduced Wightman functions.
For completeness, having identified the reduced field in de Sitter spacetime,
we now revisit from our perspective the IN-IN correlation functions computation and their
relation to conformal correlators at future infinity in the free theory.

According to \eqref{in modes} for the case $\beta=1$, we identify the positive-frequency incoming
modes by requiring
\begin{equation}
    f_p^{\rm in,+}(\tau)
    \underset{\tau\to+\infty}{\sim}
    \frac{e^{ip\tau}}{\sqrt{2p}},
\end{equation}
where we recall that $\tau$ decreases towards the future.
The corresponding normalized solutions are given by
\begin{equation}
    f_p^{\rm in,+}(\tau)
    =
    \frac{\sqrt{\pi\tau}}{2}
    e^{-\frac{\pi\nu}{2}+\frac{i\pi}{4}}
    H_{i\nu}^{(1)}(p\tau).
    \label{dS-in-modes}
\end{equation}
The IN vacuum defined by these modes thus coincides with
the Bunch--Davies vacuum.

Making use of the identity
\begin{equation}
    H_{i\nu}^{(1)}(z)
    =
    \frac{
        e^{\pi\nu}J_{i\nu}(z)-J_{-i\nu}(z)
    }{\sinh(\pi\nu)},
\end{equation}
we can express the incoming modes in terms of the outgoing
ones through the Bogoliubov transformation
\begin{equation}
    f_p^{\rm in,+}(\tau)
    =
    \alpha_\nu f_p^{\rm out,+}(\tau)
    +
    \beta_\nu f_p^{\rm out,-}(\tau),
\end{equation}
where
\begin{equation}
    \alpha_\nu
    =
    \frac{
        \E^{\frac{\pi\nu}{2}+\frac{i\pi}{4}}
    }{\sqrt{2\sinh(\pi\nu)}},
    \qquad
    \beta_\nu
    =
    -\frac{
        \E^{-\frac{\pi\nu}{2}+\frac{i\pi}{4}}
    }{\sqrt{2\sinh(\pi\nu)}}.
    \label{dS-Bogoliubov-coefficients}
\end{equation}
Notice that, in the chosen basis of outgoing modes, the
Bogoliubov coefficients are independent of the spatial
momentum and, as usual, satisfy
\begin{equation}
    |\alpha_\nu|^2-|\beta_\nu|^2=1.
\end{equation}

Following the discussion in the main body of this work,
we introduce the occupation number $N_p$ and the anomalous
correlator $K_p$, now defined in terms of the redefined
outgoing oscillators,
\begin{subequations}
\begin{align}
    \left\langle
        b_{\rm out}^\dagger(\vec p)
        b_{\rm out}(\vec q)
    \right\rangle_{\rm in}
    &=
    (2\pi)^d\delta^{(d)}(\vec p-\vec q)N_p,
    \\
    \left\langle
        b_{\rm out}(\vec p)
        b_{\rm out}(\vec q)
    \right\rangle_{\rm in}
    &=
    (2\pi)^d\delta^{(d)}(\vec p+\vec q)K_p.
\end{align}
\end{subequations}
Recalling the redefinition
\begin{equation}
    b_{\rm out}(\vec p)
    =
    \left(
        \frac{\mathcal E_{p}}{\mathcal H_\star^{\rm dS}}
    \right)^{i\nu/2}
    a_{\rm out}(\vec p),
\end{equation}
we obtain
\begin{equation}
\label{dS-free-state-data}
    N=
    |\beta_\nu|^2
    =
    \frac{1}{\E^{2\pi\nu}-1},\qquad
    K_p=
    -\frac{1}{2\sinh(\pi\nu)}
    \left(
        \frac{p^2}{2(\mathcal H_\star^{\rm dS})^2}
    \right)^{i\nu}.
\end{equation}
Note that only $K_p$ carries a dependence on the momentum $p$.
As we shall see below, this momentum dependence is precisely
the one expected from conformal symmetry at future infinity.

\paragraph{Reduced Wightman functions.}

Let us now consider the two-point Wightman functions
\begin{equation}
    \mathcal G_{\sigma\sigma'}(1,2)
    :=
    \left\langle
        \Phi^{\sigma}(u_1,\vec x_1)
        \Phi^{\sigma'}(u_2,\vec x_2)
    \right\rangle_{\rm in}
\end{equation}
where $\sigma,\sigma'=\pm$, $\Phi^+=\Phi$, 
$\Phi^-=\Phi^\dagger$. Let us also introduce the shorthand notation
\begin{equation}
    {}_0F_1(; 1+i\nu; \mathcal{E}_{p}\, u)= F_p(u).
\end{equation}
Spatial homogeneity and isotropy imply that these correlators
depend on the spatial coordinates only through
$\vec r=\vec x_1-\vec x_2$, with their Fourier coefficients
depending only on $p=|\vec p|$. Making use of the
free-state data \eqref{dS-free-state-data}, we readily obtain
\begin{subequations}
\label{dS-exact-reduced-Wightman}
\begin{align}
    \mathcal G_{-+}(1,2)
    &=
    \int\frac{d^d\vec p}{(2\pi)^d}
    N_p F_p^*(u_1)F_p(u_2)
    e^{-i\vec p\cdot\vec r},
    \\
    \mathcal G_{+-}(1,2)
    &=
    \int\frac{d^d\vec p}{(2\pi)^d}
    (1+N_p)F_p(u_1)F_p^*(u_2)
    e^{i\vec p\cdot\vec r},
    \\
    \mathcal G_{++}(1,2)
    &=
    \int\frac{d^d\vec p}{(2\pi)^d}
    K_p F_p(u_1)F_p(u_2)
    e^{i\vec p\cdot\vec r},
    \\
    \mathcal G_{--}(1,2)
    &=
    \int\frac{d^d\vec p}{(2\pi)^d}
    K_p^* F_p^*(u_1)F_p^*(u_2)
    e^{-i\vec p\cdot\vec r}.
\end{align}
\end{subequations}
These expressions determine the bulk two-point Wightman
functions at arbitrary values of $u_1$ and $u_2$, up to product of dressing factors \eqref{dS dressing factor}. Near $\mathscr{I}^+$, the corresponding reduced Wightman
functions 
\begin{equation}
    G^{\rm dS}_{\sigma\sigma'}=\left\langle
        \Psi_{\rm dS}^{\sigma}(u_1,\vec x_1)
        \Psi_{\rm dS}^{\sigma'}(u_2,\vec x_2)
    \right\rangle_{\rm in}
\end{equation}
are obtained by replacing
$F_p(u)$ with $\E^{-iu e_{\rm dS}}$ and $F_p^*(u)$ with
$\E^{iu e_{\rm dS}^*}$, as follows from
\eqref{hypergeometric and exp}. Since the IN vacuum is
Gaussian, all higher-point correlation functions can be
obtained from them by means of Wick's theorem.

\paragraph{Boundary correlators.}

We now investigate the behaviour of the reduced Wightman
functions at future infinity, corresponding to $u\to0^-$.
Since
\begin{equation}
    \lim_{u\to0^-}F_p(u)=1,
\end{equation}
we can identify the boundary fields
\begin{equation}
    \mathcal O_+(\vec x)
    :=
    \lim_{u\to0^-}\Phi(u,\vec x),
    \qquad
    \mathcal O_-(\vec x)
    :=
    \lim_{u\to0^-}\Phi^\dagger(u,\vec x),
    \label{dS-boundary-fields}
\end{equation}
where the limits are understood in the distributional sense.
Their two-point functions are then directly determined by
the free-state data,
\begin{subequations}
\label{dS-boundary-correlators}
\begin{align}
    \left\langle
        \mathcal O_-(\vec x_1)
        \mathcal O_+(\vec x_2)
    \right\rangle_{\rm in}
    &=
    \int\frac{d^d\vec p}{(2\pi)^d}
    N_p \,\E^{-i\vec p\cdot\vec r},
    \\
    \left\langle
        \mathcal O_+(\vec x_1)
        \mathcal O_-(\vec x_2)
    \right\rangle_{\rm in}
    &=
    \int\frac{d^d\vec p}{(2\pi)^d}
    (1+N_p)\,\E^{i\vec p\cdot\vec r},
    \\
    \left\langle
        \mathcal O_+(\vec x_1)
        \mathcal O_+(\vec x_2)
    \right\rangle_{\rm in}
    &=
    \int\frac{d^d\vec p}{(2\pi)^d}
    K_p e^{i\vec p\cdot\vec r},
    \\
    \left\langle
        \mathcal O_-(\vec x_1)
        \mathcal O_-(\vec x_2)
    \right\rangle_{\rm in}
    &=
    \int\frac{d^d\vec p}{(2\pi)^d}
    K_p^* e^{-i\vec p\cdot\vec r}.
\end{align}
\end{subequations}
Consequently, boundary correlators can be recovered by taking
the limit $u_1,u_2\to 0^-$ of the reduced Wightman functions. In turn, the latter are computed by spatial Fourier transform of free-data $(N_p, K_p)$, as in the case $\alpha>1/3$ analyzed in the main body of the paper. 

Since in this specific case the occupation number is independent of $p$, as shown in
\eqref{dS-free-state-data}, we immediately derive
\begin{subequations}
\begin{align}
    \left\langle
        \mathcal O_-(\vec x_1)
        \mathcal O_+(\vec x_2)
    \right\rangle_{\rm in}
    &=
    \frac{1}{\E^{2\pi\nu}-1}
    \delta^{(d)}(\vec x_2-\vec x_1),
    \\
    \left\langle
        \mathcal O_+(\vec x_1)
        \mathcal O_-(\vec x_2)
    \right\rangle_{\rm in}
    &=
    \frac{\E^{2\pi\nu}}{\E^{2\pi\nu}-1}
    \delta^{(d)}(\vec x_2-\vec x_1).
\end{align}
\end{subequations}
On the other hand, using the expression of $K_p$, we find
\begin{equation}
    \left\langle
        \mathcal O_+(\vec x_1)
        \mathcal O_+(\vec x_2)
    \right\rangle_{\rm in}
    =
    -\frac{1}{2\sinh(\pi\nu)}
    \int\frac{d^d\vec p}{(2\pi)^d}
    \left(
        \frac{p^2}{2(\mathcal H_\star^{\rm dS})^2}
    \right)^{i\nu}
    e^{i\vec p\cdot(\vec x_2-\vec x_1)}.
\end{equation}
Evaluating the Fourier transform, we find
\begin{equation}
    \left\langle
        \mathcal O_+(\vec x_1)
        \mathcal O_+(\vec x_2)
    \right\rangle_{\rm in}
    =
    -\frac{1}{2\sinh(\pi\nu)}
    \left(
        \frac{2}{(\mathcal H_\star^{\rm dS})^2}
    \right)^{i\nu}
    \frac{\Gamma\left(\frac d2+i\nu\right)}
         {\pi^{d/2}\Gamma(-i\nu)}
    \frac{1}{| \vec x_2-\vec x_1|^{d+2i\nu}}.
    \label{dS-conformal-correlator}
\end{equation}
The corresponding correlator of $\mathcal O_-$ is obtained
by complex conjugation.

Introducing the conformal dimensions
\begin{equation}
    \Delta_\pm=\frac d2\pm i\nu,
\end{equation}
we thus recognize the characteristic form of the two-point
functions of scalar conformal primary operators belonging
to the principal continuous series of $SO(1,d+1)$,
\begin{equation}
    \left\langle
        \mathcal O_\pm(\vec x_1)
        \mathcal O_\pm(\vec x_2)
    \right\rangle_{\rm in}
    \propto
    \frac{1}{|\vec x_1-\vec x_2|^{2\Delta_\pm}}.
\end{equation}
The contact-term structure of the opposite-sign correlators ($\sigma=-\sigma'=\pm$) 
is likewise consistent with conformal symmetry, since
$\Delta_++\Delta_-=d$.

\section{Transfer kernels from confluent hypergeometric functions}
\label{app:temporal-kernels-appell}

In this appendix we show how to compute the two independent transfer
kernels
\begin{align}
\mathcal J_{++}(p_-,p_+)
&=
A_{p_-}A_{p_+}
\int_0^\infty d\tau\,
g(\tau)D_{\nu_-}(z)D_{\nu_+}(z),
\\
\mathcal J_{+-}(p_-,p_+)
&=
A_{p_-}A_{p_+}^*
\int_0^\infty d\tau\,
g(\tau)D_{\nu_-}(z)D_{\nu_+^*}(\bar z),
\end{align}
for the profile \eqref{gaussian-metric-profile} and \eqref{oscillating profile}.
\paragraph{Gaussian profile.}
We start from the smooth profile \eqref{gaussian-metric-profile}, that we rewrite for clarity,
\begin{equation}
g(\tau)
=
\left(\frac{\tau}{T}\right)^2
\exp\left[1-\left(\frac{\tau}{T}\right)^2\right],
\qquad T>0.
\end{equation}
Our conventions are
\begin{equation}
z=e^{i\pi/4}\sqrt{2\mu}\,\tau,
\qquad
\nu_\pm=-\frac12-i\eta_{p_\pm},
\qquad
\eta_p=\frac{p^2}{2\mu},
\qquad
p_\pm=\left|\frac{\vec Q}{2}\pm\vec\ell\right|,
\qquad \mu>0.
\end{equation}
We introduce
\begin{equation}
a=-\frac{\nu_-}{2},
\qquad
b=-\frac{\nu_+}{2},
\qquad
\rho=\mu T^2,
\qquad
\alpha=T^{-2}+i\mu=\frac{1+i\rho}{T^2}.
\label{eq:appell-kernel-parameters}
\end{equation}
The calculation follows from the representation
\begin{equation}
D_{-2a}(z)
=
2^{-a}\sqrt{\pi}\,e^{-z^2/4}
\left[
\frac{{}_1F_1\left(a;\frac12;\frac{z^2}{2}\right)}
{\Gamma\left(a+\frac12\right)}
-
\frac{
\sqrt2\,z\,
{}_1F_1\left(a+\frac12;\frac32;\frac{z^2}{2}\right)
}{
\Gamma(a)
}
\right].
\label{eq:parabolic-cylinder-kummer}
\end{equation}
We obtain four integrals of the following type:
\begin{multline}
\int_0^\infty d\tau\,
\tau^{2A-1}e^{-\lambda\tau^2}
{}_1F_1(B;D;\kappa\tau^2)
{}_1F_1(C;E;\kappa'\tau^2)
\\
=
\sum_{m,n=0}^\infty
\frac{(B)_m(C)_n}{(D)_m(E)_n}
\frac{\kappa^m(\kappa')^n}{m!\,n!}
\int_0^\infty d\tau\,
\tau^{2A+2m+2n-1}e^{-\lambda\tau^2}
\\
=
\sum_{m,n=0}^\infty
\frac{(B)_m(C)_n}{(D)_m(E)_n}
\frac{\kappa^m(\kappa')^n}{m!\,n!}
\frac{\Gamma(A+m+n)}{2\lambda^{A+m+n}}.
\end{multline}
This is the Laplace transform of a product of two
confluent hypergeometric functions.
The term-by-term integration is justified initially
for $\Re A>0$ and
$\Re\lambda>|\kappa|+|\kappa'|$, which ensure absolute
integrability of the double series.
Using $\Gamma(A+m+n)=\Gamma(A)(A)_{m+n}$,
we recognise the defining series
\begin{equation}
F_2(A;B,C;D,E;u,v)
=
\sum_{m,n=0}^{\infty}
\frac{(A)_{m+n}(B)_m(C)_n}
{(D)_m(E)_n}
\frac{u^m v^n}{m!\,n!}.
\label{eq:appell-F2-definition}
\end{equation}
We, therefore, obtain the solution (see
Lemma~1, equation~(2.2), of~\cite{SaadHall2003}) 
\begin{equation}
\int_0^\infty d\tau\,
\tau^{2A-1}e^{-\lambda\tau^2}
{}_1F_1(B;D;\kappa\tau^2)
{}_1F_1(C;E;\kappa'\tau^2)=
\frac{\Gamma(A)}{2\lambda^A}
F_2\left(
A;B,C;D,E;
\frac{\kappa}{\lambda},
\frac{\kappa'}{\lambda}
\right).
\label{eq:kummer-product-laplace}
\end{equation}
Fixing $A$ such that $\Re A>0$, $\kappa$ and $\kappa'$ pure imaginary numbers, and $D,E$ not non-positive integers, as in our specific case, the original integral converges for all
$\lambda$ such that $\Re\lambda>0$. Indeed, the confluent hypergeometric functions ${}_1F_1$
have at most polynomial growth for large values of their argument \cite{Paris2017} and the presence of the Gaussian factor provides exponential decay. On the other hand, the series \eqref{eq:appell-F2-definition} converges for $|\kappa|+|\kappa'|<|\lambda|$. The integral function in the LHS of \eqref{eq:kummer-product-laplace} extends therefore $F_2$ by analytic
continuation, and hence \eqref{eq:kummer-product-laplace} can be elevated to an alternative definition for $F_2$. The Appell functions below are therefore understood in this sense, 
by analytical continuation to the whole $\Re\lambda>0$ domain.

\subsection{The equal-sign kernel $\mathcal J_{++}$}

For the $++$ kernel, the Gaussian factors in
\eqref{eq:parabolic-cylinder-kummer} combine to give
\begin{equation}
e^{-z^2/4}e^{-z^2/4}=e^{-i\mu\tau^2}.
\end{equation}
The total Gaussian weight is therefore
$e^{-\alpha\tau^2}$, and both confluent functions have
argument $i\mu\tau^2$. Applying~\eqref{eq:kummer-product-laplace} to the four
terms in the product gives
\begin{equation}
\mathcal J_{++}(p_-,p_+)
=
\frac{
e\,T\,\pi\,2^{-a-b-1}A_{p_-}A_{p_+}
}{
(1+i\rho)^{3/2}
}
\,H_{++}(a,b;\rho),
\label{eq:Jpp-appell-result}
\end{equation}
where
\begin{align}
H_{++}(a,b;\rho)
={}&
\frac{\Gamma\left(\frac32\right)}
{\Gamma\left(a+\frac12\right)
 \Gamma\left(b+\frac12\right)}
F_2\left(
\frac32;a,b;\frac12,\frac12;
\frac{i\rho}{1+i\rho},
\frac{i\rho}{1+i\rho}
\right)
\nonumber\\
&-
\frac{2\Gamma(2)}
{\Gamma(a)\Gamma\left(b+\frac12\right)}
\left(\frac{i\rho}{1+i\rho}\right)^{1/2}
F_2\left(
2;a+\frac12,b;\frac32,\frac12;
\frac{i\rho}{1+i\rho},
\frac{i\rho}{1+i\rho}
\right)
\nonumber\\
&-
\frac{2\Gamma(2)}
{\Gamma\left(a+\frac12\right)\Gamma(b)}
\left(\frac{i\rho}{1+i\rho}\right)^{1/2}
F_2\left(
2;a,b+\frac12;\frac12,\frac32;
\frac{i\rho}{1+i\rho},
\frac{i\rho}{1+i\rho}
\right)
\nonumber\\
&+
\frac{4i\rho\,\Gamma\left(\frac52\right)}
{(1+i\rho)\Gamma(a)\Gamma(b)}
F_2\left(
\frac52;a+\frac12,b+\frac12;
\frac32,\frac32;
\frac{i\rho}{1+i\rho},
\frac{i\rho}{1+i\rho}
\right).
\label{eq:Gpp-appell}
\end{align}
The expression is manifestly symmetric under
$a\leftrightarrow b$, together with
$p_-\leftrightarrow p_+$.

\subsection{The opposite-sign kernel $\mathcal J_{+-}$}

For the $+-$ kernel, the Gaussian factors instead cancel:
\begin{equation}
e^{-z^2/4}e^{-\bar z^2/4}=1.
\end{equation}
The total Gaussian weight is now $e^{-\tau^2/T^2}$.
The two confluent functions have opposite arguments,
$i\mu\tau^2$ and $-i\mu\tau^2$, and the order of the
second parabolic cylinder function is described by
$\bar b=-\nu_+^*/2$. The same calculation yields
\begin{equation}
\mathcal J_{+-}(p_-,p_+)
=
e\,\pi T\,2^{-a-\bar b-1}
A_{p_-}A_{p_+}^*\,
H_{+-}(a,\bar b;\rho),
\label{eq:Jpm-appell-result}
\end{equation}
with
\begin{multline}
H_{+-}(a,\bar b;\rho)
={}
\frac{\Gamma\left(\frac32\right)}
{\Gamma\left(a+\frac12\right)
 \Gamma\left(\bar b+\frac12\right)}
F_2\left(
\frac32;a,\bar b;\frac12,\frac12;
i\rho,-i\rho
\right)
\\-
\frac{2\sqrt{\rho}\,e^{i\pi/4}\Gamma(2)}
{\Gamma(a)\Gamma\left(\bar b+\frac12\right)}
F_2\left(
2;a+\frac12,\bar b;\frac32,\frac12;
i\rho,-i\rho
\right)
-
\frac{2\sqrt{\rho}\,e^{-i\pi/4}\Gamma(2)}
{\Gamma\left(a+\frac12\right)\Gamma(\bar b)}
F_2\left(
2;a,\bar b+\frac12;\frac12,\frac32;
i\rho,-i\rho
\right)
\\+
\frac{4\rho\Gamma\left(\frac52\right)}
{\Gamma(a)\Gamma(\bar b)}
F_2\left(
\frac52;a+\frac12,\bar b+\frac12;
\frac32,\frac32;i\rho,-i\rho
\right).
\label{eq:Gpm-appell}
\end{multline}
\paragraph{Generalisation to the oscillating profile}
Now, let us consider 
\begin{equation}
g_\sigma(\tau)
=
\left(\frac{\tau}{T}\right)^2
\exp\left[1-\left(\frac{\tau}{T}\right)^2\right]
e^{i\sigma\omega_0\tau},
\qquad
\sigma=\pm1,
\qquad
\omega_0\geq0.
\end{equation}
Expanding the oscillating factor,
\begin{equation}
e^{i\sigma\omega_0\tau}
=
\sum_{k=0}^{\infty}
\frac{(i\sigma\omega_0)^k}{k!}\tau^k,
\end{equation}
we can interchange this summation and the $\tau$-integration for every $\omega_0\in\mathbb{C}$. This leads to a generalisation of the identity
\eqref{eq:kummer-product-laplace} to
\begin{multline}
\int_0^\infty d\tau\,
\tau^{2A-1}e^{-\lambda\tau^2+i\sigma\omega_0\tau}
{}_1F_1(B;D;\kappa\tau^2)
{}_1F_1(C;E;\kappa'\tau^2)
\\
=
\frac{1}{2\lambda^A}
\sum_{k=0}^\infty
\frac{\Gamma(A+k/2)}{k!}
\left(\frac{i\sigma\omega_0}{\sqrt{\lambda}}\right)^k
F_2\left(
A+\frac{k}{2};B,C;D,E;
\frac{\kappa}{\lambda},\frac{\kappa'}{\lambda}
\right),
\label{eq:oscillating-kummer-product-laplace}
\end{multline}
which holds under the same sufficient conditions as~\eqref{eq:kummer-product-laplace}. Define then
\begin{equation}
\Phi_A^{(\sigma)}
(B,C;D,E;u,v;z):=
\frac{1}{\Gamma(A)}
\sum_{k=0}^{\infty}
\frac{\Gamma(A+k/2)}{k!}
(i\sigma z)^k
F_2\left(
A+\frac{k}{2};B,C;D,E;u,v
\right).
\label{eq:oscillating-Phi-definition}
\end{equation}
Under the same assumptions on the parameters as in the
previous paragraph, the series converges for every $z\in\mathbb{C}$. Further, at $z=0$,
\begin{equation}
\Phi_A^{(\sigma)}
(B,C;D,E;u,v;0)
=
F_2(A;B,C;D,E;u,v).
\end{equation}
Therefore, the identity 
\begin{multline}
\int_0^\infty d\tau\,
\tau^{2A-1}e^{-\lambda\tau^2+i\sigma\omega_0\tau}
{}_1F_1(B;D;\kappa\tau^2)
{}_1F_1(C;E;\kappa'\tau^2)
\\
= \frac{\Gamma(A)}{2\lambda^A}\Phi_A^{(\sigma)}
\left(B,C;D,E;\frac{\kappa}{\lambda},\frac{\kappa'}{\lambda};
\frac{\omega_0}{\sqrt{\lambda}}\right)
\end{multline}
analytically extends the definition \eqref{eq:oscillating-Phi-definition}.
Introducing the dimensionless frequency $\Omega:=\omega_0T$, we have
\begin{equation}
z_{++}=\frac{\Omega}{\sqrt{1+i\rho}},
\qquad
z_{+-}=\Omega.
\end{equation}
To get the expression of the two temporal kernels in this specific case, we just replace $F_2$ with $\Phi$ in the previous equations, obtaining
\begin{align}
\mathcal J^{(\sigma)}_{++}(p_-,p_+)
&=
\frac{
e\,T\,\pi\,2^{-a-b-1}A_{p_-}A_{p_+}
}{
(1+i\rho)^{3/2}
}
\,H^{(\sigma)}_{++}(a,b;\rho;\Omega),
\\
\mathcal J_{+-}^{(\sigma)}(p_-,p_+)
&=
e\,\pi T\,2^{-a-\bar b-1}
A_{p_-}A_{p_+}^*\,
H^{(\sigma)}_{+-}(a,\bar b;\rho;\Omega),
\end{align}
with 
\begin{multline}
H^{(\sigma)}_{++}(a,b;\rho;\Omega)
={}
\frac{\Gamma\left(\frac32\right)}
{\Gamma\left(a+\frac12\right)
 \Gamma\left(b+\frac12\right)}
\Phi^{(\sigma)}_{\frac 32}\left(a,b;\frac12,\frac12;
\frac{i\rho}{1+i\rho},
\frac{i\rho}{1+i\rho};z_{++}
\right)
\\
-
\frac{2\Gamma(2)}
{\Gamma(a)\Gamma\left(b+\frac12\right)}
\left(\frac{i\rho}{1+i\rho}\right)^{1/2}
\Phi^{(\sigma)}_{2}\left(a+\frac12,b;\frac32,\frac12;
\frac{i\rho}{1+i\rho},
\frac{i\rho}{1+i\rho};z_{++}
\right)\\-
\frac{2\Gamma(2)}
{\Gamma\left(a+\frac12\right)\Gamma(b)}
\left(\frac{i\rho}{1+i\rho}\right)^{1/2}
\Phi^{(\sigma)}_{2}\left(a,b+\frac12;\frac12,\frac32;
\frac{i\rho}{1+i\rho},
\frac{i\rho}{1+i\rho};z_{++}
\right)\\
+
\frac{4i\rho\,\Gamma\left(\frac52\right)}
{(1+i\rho)\Gamma(a)\Gamma(b)}
\Phi^{(\sigma)}_{\frac 52}\left(a+\frac12,b+\frac12;
\frac32,\frac32;
\frac{i\rho}{1+i\rho},
\frac{i\rho}{1+i\rho};z_{++}
\right).
\label{eq:Hpp-appell}
\end{multline}
and 
\begin{multline}
H^{(\sigma)}_{+-}(a,\bar b;\rho;\Omega)
={}
\frac{\Gamma\left(\frac32\right)}
{\Gamma\left(a+\frac12\right)
 \Gamma\left(\bar b+\frac12\right)}
\Phi^{(\sigma)}_{\frac 32}\left(a,\bar b;\frac12,\frac12;
i\rho,-i\rho;z_{+-}
\right)
\\-
\frac{2\sqrt{\rho}\,e^{i\pi/4}\Gamma(2)}
{\Gamma(a)\Gamma\left(\bar b+\frac12\right)}
\Phi^{(\sigma)}_{2}\left(a+\frac12,\bar b;\frac32,\frac12;
i\rho,-i\rho;z_{+-}
\right)
-
\frac{2\sqrt{\rho}\,e^{-i\pi/4}\Gamma(2)}
{\Gamma\left(a+\frac12\right)\Gamma(\bar b)}
\Phi^{(\sigma)}_{2}\left(a,\bar b+\frac12;\frac12,\frac32;
i\rho,-i\rho;z_{+-}
\right)
\\+
\frac{4\rho\Gamma\left(\frac52\right)}
{\Gamma(a)\Gamma(\bar b)}
\Phi^{(\sigma)}_{\frac52}\left(a+\frac12,\bar b+\frac12;
\frac32,\frac32;i\rho,-i\rho;z_{+-}
\right).
\label{eq:Hpm-appell}
\end{multline}
Here both kernels have arguments $(p_-,p_+)$.
Since $g_\sigma^*=g_{-\sigma}$, the remaining
components satisfy
\begin{equation}
\mathcal J_{--}^{(\sigma)}
=
\left(\mathcal J_{++}^{(-\sigma)}\right)^*,
\qquad
\mathcal J_{-+}^{(\sigma)}
=
\left(\mathcal J_{+-}^{(-\sigma)}\right)^*.
\end{equation}
The Gaussian kernels computed above are recovered
at $\omega_0=0$.


\acknowledgments

The author is particularly grateful to Michele Redi
and Andrea Tesi for introducing him to the subject
and for the stimulating discussions at the Galileo
Galilei Institute for Theoretical Physics (GGI)
from which this work originated.

The author also thanks Davide Iacobacci and Matteo
Califano for many interesting discussions throughout
the development of this work.

Finally, the author is grateful to his colleagues in
the Earth Observation Unit of DG DEFIS, European
Commission, for their support and encouragement during
the final stages of this work.








\bibliographystyle{JHEP}
\bibliography{re}

\end{document}